\documentclass[11pt]{article} 

\usepackage{fullpage}

\usepackage{graphicx}
\usepackage{upref}
\usepackage{enumerate}
\usepackage{latexsym}
\usepackage{pdfpages}
\usepackage{pdflscape}

\usepackage[bookmarks]{hyperref}
\usepackage{color,graphics}
\definecolor{purple}{rgb}{0.5,0,0.5}
\usepackage{graphicx}
\usepackage{comment} 
\usepackage{caption}
\usepackage{subcaption}
\usepackage{wrapfig}
\usepackage{braket}

\usepackage{amssymb}
\usepackage{amsmath}
\usepackage{bbm}

\usepackage{amsthm}
\usepackage{mathrsfs}
\usepackage{mathtools}

\usepackage{epsfig,graphicx}
\usepackage{algorithmic}
\usepackage[ruled,linesnumbered]{algorithm2e}
\usepackage{amsfonts}
\usepackage{tikz} 

\usepackage{varioref}
\usepackage[ansinew]{inputenc}
\usepackage{qcircuit}

\usepackage{authblk}
\usepackage{multirow}
\usepackage{lineno}
\usepackage[capitalise]{cleveref}
\usepackage{multirow}

\theoremstyle{plain}
\newtheorem{theorem}{Theorem}
\theoremstyle{plain}
\newtheorem{lemma}[theorem]{Lemma}
\theoremstyle{plain}

\theoremstyle{plain}

\theoremstyle{plain}

\theoremstyle{plain}

\theoremstyle{definition}

\newtheorem{definition}[theorem]{Definition}
\theoremstyle{definition}

\theoremstyle{remark}

\theoremstyle{definition}

\AtBeginDocument{}

\newcommand{\intg}{\mathbb{Z}}

\newcommand{\fld}{\mathbb{F}}

\newcommand{\X}{\text{X}}

\newcommand{\Z}{\text{Z}}
\newcommand{\had}{\text{H}}

\newcommand{\CNOT}{\text{CNOT}}

\newcommand{\tof}{\text{TOF}}
\newcommand{\swap}{\text{SWAP}}

\newcommand{\cswap}{\text{CSWAP}}

\newcommand{\vect}[1]{\mathbf{#1}}
\newcommand{\conj}[1]{\overline{#1}}
\newcommand{\legendre}[2]{\left( \frac{#1}{#2} \right)}
\newcommand{\cns}{\text{COMP-N-SUB}}
\newcommand{\tcount}{\mathcal{T}}
\newcommand{\tofcount}{\mathcal{T}^{of}}
\newcommand{\n}{\mathcal{N}^{cnot}}
\newcommand{\q}{\mathcal{Q}}
\newcommand{\sub}{\text{SUB}}
\newcommand{\cAddSub}{\text{ctrl-AddSub}}
\newcommand{\cAdd}{\text{c-ADD}}
\newcommand{\cSub}{\text{c-SUB}}
\newcommand{\add}{\text{ADD}}
\newcommand{\comp}{\text{COMP}}
\newcommand{\mult}{\text{MULT}}
\newcommand{\inv}{\text{INV}}
\newcommand{\divider}{\text{DIV}}

\begin{document}


\title{Improved quantum algorithm for factoring integers with Jacobi symbol}

\author[1]{Priyanka Mukhopadhyay \thanks{Corresponding author: mukhopadhyay.priyanka@gmail.com, Priyanka.Mukhopadhyay@ibm.com}}
\author[1]{Patrick Rall \thanks{patrickjrall@ibm.com} }
\author[2]{ Elisa B. Marty \thanks{EBA@zurich.ibm.com } }
\author[1]{Hari Krovi \thanks{Hari.Krovi@ibm.com} }

\affil[1]{IBM Research, Cambridge MA, USA }
\affil[2]{IBM Research, Zurich, Switzerland}

\date{}
 \maketitle
 
 \begin{abstract}

 Integer factorization is a central example of the computational advantage offered by quantum algorithms. This motivates the study of opportunities for resource reduction in structured factoring problems that retain a demanding classical computational task. One such problem is the square-free decomposition of integers, which has received much attention in computational number theory and cryptography literature. Building on earlier works by Li et al. (2012) and Kahanamoku-Meyer et al. (2025) we have designed an improved factoring algorithm with half as many qubits and half as many Toffoli gates. Central to these factoring algorithms is a Jacobi symbol computation procedure. In order to reduce the qubit and gate-count of the Jacobi symbol computing algorithm we have developed a pre-processing procedure using the recently developed non-restoring division algorithm of Mukhopadhyay et al. (2026). For the classical post-processing in the factoring algorithm, we give an explicit reconstruction algorithm using LLL lattice reduction based simultaneous Diophantine approximation, followed by gcd normalization. This reduces the qubit and gate-count per iteration of the quantum circuit.  Based on a simple analysis of fault-tolerant superconducting architectures, we expect quantum advantage for factoring numbers with about 960 bits and a square-free part of up to 320 bits: existing classical methods may take several years while quantum architectures need under an hour to under a day and about 1900 logical qubits. We have also probed heuristics that reduce the Toffoli and qubit count by about 40\% and 50\%, respectively.
 \end{abstract}

\section{Introduction}

Integer factorization is a central example of the computational advantage offered by quantum algorithms. Not only that, any practically solvable algorithm for this problem is expected to have a significant real-life implication, because most cryptographic systems employed in the world rely on the hardness of this or related problems.  Shor's algorithm solves the problem in polynomial time~\cite{1999_S}. Specifically, quantum circuits of size $\widetilde{O}(n^2)$ are required to factor $n$-bit integers. But implementing useful instances fault-tolerantly requires substantial resources for reversible arithmetic and error correction. Recently, Regev's algorithm \cite{2025_R} reduces the asymptotic gate count per run to $\widetilde{O}(n^{3/2})$, but it still requires $O(n^{0.5})$ runs and does not seem to yield practical advantage \cite{2024_EG2, 2026_FRRA, 2026_PMNC}. Significant amount of work has been done to reduce the circuit complexity of both Shor's \cite{1996_BCDP, 2001_S, 2002_B, 2002_C, 2006_TK, 2006_Z, 2017_EH, 2017_G, 2017_HRS, 2021_GE2, 2025_CFS, 2025_G} and Regev's algorithm \cite{2024_EG, 2024_RV, 2025_YYZetal, 2026_KG, 2026_KRV}. 

This motivates the study of structured factoring problems that retain a demanding classical computational task while admitting smaller quantum circuits. An important example is the following problem of square-free decomposition.
\begin{eqnarray}
 \mathcal{P}:  && \text{ Given an integer $N$, recover the unique integers $A$ and $B$,} \nonumber\\
   && \text{such that $N=A^2B$ and $B$ is square-free.}   \label{prob:P}
\end{eqnarray}
When $N=P^2Q$ for distinct primes $P$ and $Q$, recovering $B=Q$ gives the complete factorization. More generally, recovering $B$ provides a nontrivial divisor when $1<B<N$. In fact, the factorization of $N=P^2Q$ (where $P$, $Q$ are both primes) is almost as hard as the factorization of $N=PQ$ \cite{1994_BL, 1998_OU}. So this problem's hardness has been used as the basis of many cryptosystems \cite{1990_O, 1998_OU, 1998_T, 2000_PT, 2006_SS}. This problem is related to a large class of computational problems, for example, computing rings of integers and quadratic field discriminants \cite{1989_C, 1994_BL, 2025_M}, computing endomorphism rings of ordinary elliptic curves \cite{2011_BS}, exact symbolic computation with large radicals \cite{1976_CF}. It has been shown in \cite{2025_KRVK} that an algorithm for square-free decomposition suffices to completely factor a general class of integers of inverse-polynomial density, that is, any integer whose prime factorization has distinct exponents. 
So algorithms to find the square-free decomposition of an integer, have been widely studied in cryptography and computational number theory literature \cite{1987_L, 1993_LL, 1996_PO, 1999_BDH, 2005_CP, 2009_CJLN, 2009_CL, 2009_M, 2016_CFRZ, 2022_HH, 2025_M}.

Li, Peng, Du, and Suter~\cite{2012_LPDS} have developed the first quantum algorithm for square-free decomposition of integers based on Jacobi symbols and Gauss sums. Their work establishes the connection between coherent character evaluation and the Fourier structure of the square-free part. This connection also belongs to the broader use of quadratic characters in quantum algorithms, including algorithms for hidden shift problems~\cite{2000_vDH,2006_vDHI}. More recently, Kahanamoku-Meyer et al.~\cite{2025_KRVK}, with a more thorough analysis of the algorithm in \cite{2012_LPDS}, have shown that Fourier sampling can use a superposition of integers from a smaller range determined by a bound on $B$. Further, they design a pre-processing procedure to reduce the space complexity of computing the Jacobi symbol of two integers, when one of them is larger than the other. Using existing Jacobi symbol computation algorithm like \cite{2010_BZ} that has a near-linear asymptotic gate complexity, the factoring algorithm in \cite{2025_KRVK} achieves near-linear asymptotic gate complexity and, for suitably structured inputs the space and depth are sub-linear asymptotically.    

The Jacobi symbol encodes the arithmetic structure underlying the approaches taken in \cite{2012_LPDS} and \cite{2025_KRVK}. Although its definition involves the prime factorization of the denominator, it can be evaluated efficiently without knowing that factorization, using quadratic reciprocity and Euclidean-type algorithms. For $N=A^2B$ and $\gcd(x,N)=1$, we have $\legendre{x}{N}=\legendre{x}{B}$. Here, $\legendre{x}{N}$ is the Jacobi symbol. Thus, a function that can be evaluated using the known integer $N$ carries information about the unknown square-free part $B$. Computing this function coherently as a phase and applying a quantum Fourier transform gives that information through measurement outcomes close to rational numbers with denominator $B$. The challenge is to implement the phase computation and recover the denominator with sufficiently few logical qubits and non-Clifford gates.

\paragraph{Our contributions:} In this paper we introduce several modifications to the factoring procedure and Jacobi symbol computation algorithm in \cite{2012_LPDS} and \cite{2025_KRVK}. Our emphasis is on reducing the costs relevant to qubit-constrained fault-tolerant computation. We design the quantum circuits to implement our algorithms and do a detail resource estimate analysis for their implementation with Clifford+Toffoli and Clifford+T gate sets.  

\emph{Jacobi symbol computation algorithm:} Our first contribution is a new pre-processing procedure to reduce the complexity of computing the Jacobi symbol of two integers. We have $\legendre{x}{N} = (-1)^t\legendre{N}{x} = \legendre{N\mod x}{x}$, where $t$ depends on certain properties of $x$ and $N$. So in our pre-processing step we compute $N\mod x$, and then call a standard Jacobi symbol computation algorithm to compute $\legendre{N\mod x}{x}$. In this way the bit-length of both the input integers is at most $\lceil\log_2x\rceil$. As a result, the qubit-count and gate complexity of the Jacobi symbol computation algorithm scales as a function of $\lceil\log_2x\rceil$, and not $\lceil\log_2N\rceil$. If the bit-length of $x$ is much smaller than the bit-length of $N$, then we are able to get a computational advantage, provided the pre-processing division is efficient.

We have crucially used the recently developed division algorithms, especially the non-restoring division algorithm (NON-RES-DIV), in \cite{2026_MGK}, which enjoy an asymptotic improvement in gate complexity and a significant reduction in qubit-count, with respect to previous division algorithms \cite{2019_TMVH, 2022_YGWetal, 2024_OPF}. For \underline{\textbf{cl}}assical dividend, we construct a remainder-only variant (NON-RES-DIV-cl) that reduces workspace by uncomputing intermediate stages, at the cost of a marginal increase in gate complexity. For \underline{\textbf{cl}}assical dividend and \underline{\textbf{odd}} divisors we develop another variant (NON-RES-DIV-clodd), that has much less qubit-count and nearly the same gate-count, compared to NON-RES-DIV. Both these variants are well-suited for modular reduction when the dividend is classical.   

Here we also emphasize that though Jacobi symbol computation algorithms like \cite{2010_BZ} are asymptotically faster than quadratic complexity algorithms like those in \cite{2005_CP, 2012_LPDS, 2026_CFS, 2024_LC}, but in practice they become faster only for inputs with bit-length at least 35000. Since qubit-count is an important cost metric in this paper, so we have considered and developed quantum circuits for the quadratic complexity algorithms in \cite{2026_CFS} and \cite{2012_LPDS}.

\emph{Factoring algorithm:} Our second contribution concerns the sampling and reconstruction stages in the factoring algorithm. We prepare a uniform superposition of odd integers $2x+1$, so the arithmetic circuit does not need to remove powers of two from its input. For odd square-free $B$, the map $x\mapsto2x+1$ preserves the relevant Fourier structure, allowing denominator recovery from the resulting samples. We then give an explicit classical reconstruction algorithm using LLL lattice reduction based simultaneous Diophantine approximation (SDA), followed by gcd normalization \cite{1982_LLL, 2009_H, 2009_NS, 2010_NV}. 

Specifically, given $B\leq B_{\max}$ and a fixed $0<\epsilon<1$, we use an arithmetic input register of
\[
    m=\lceil(1+\epsilon)\log_2 B_{\max}\rceil+1
\]
qubits and $N_s=\lceil1/\epsilon\rceil+1$ independent quantum samples, followed by polynomial-time classical post-processing. The algorithm recovers $B$ with constant probability for fixed $\epsilon$. Hence, we are able to reduce the qubit-count and gate-complexity per quantum iteration. This implies that the time taken per iteration reduces, but the number of iterations increase. 


\emph{Comparison with previous classical and quantum algorithms:} With respect to an explicit implementation of~\cite{2025_KRVK}, we achieve more than 50\% savings in Toffoli count and logical qubit-count. These are comparisons between specified circuit realizations, including common arithmetic optimizations and post-processing choices. 

To place the estimates in context, we consider Mulder's specialized classical square-free decomposition algorithm~\cite{2025_M} as the fastest known classical method, to the best of our knowledge. We compare this method to our algorithm running on fault-tolerant superconducting architectures: we perform a simple serial-CCZ-consumption analysis of surface code and bicycle architectures and estimate architecture performance in terms of ms/CCZ. In this extrapolated model we achieve quantum advantage for factoring $N=A^2B$ with 960-bit $N$ and $B$ of at most 320 bits: classical methods may take several years while quantum methods require under an hour to under a day (Figure \ref{fig:cl_vs_quantum_runtime}).

\emph{Heuristics :} We probe iteration-reduction and register-sharing ideas, as conjectured in earlier works \cite{2026_CFS, 2026_S}. We simulate the Jacobi symbol computation on structured inputs $N=P^2Q$ with $m'\in\{64,128,192,256,320\}$ and $\epsilon\in\{1,1/2,1/4,1/8\}$. With the parameters $(c_{iter},c_{pad})=(2.4,2.3)$ of \cite{2026_S}, the heuristic estimates reduce the Toffoli-count by (roughly) 40\% and the qubit-count by 50\% compared to the more conservative rigorous estimates (Tables~\ref{tab:space_numerics} and \ref{tab:tof_numerics} ). At $m'=320$ and $\epsilon=1/8$ this is $3.26\times 10^6$ Toffoli gates per shot and 958 logical qubits.

\paragraph{Organization:} The remainder of the paper develops these ingredients in detail. Section~\ref{sec:prelim} introduces the arithmetic and circuit preliminaries. Section~\ref{sec:jacobi_symbol} constructs the Jacobi circuits and their modular-reduction variants. Section~\ref{sec:factor_alg} presents the square-free decomposition algorithm and its correctness analysis. We then compare quantum resource requirements and classical runtime estimates in Section \ref{sec:resource}. In Section \ref{sec:heuristic} we compute heuristic resource estimates.
Detailed circuit constructions, supporting proofs, and the resource accounting for the earlier factoring circuit appear in the appendices.

\section{Preliminaries}
\label{sec:prelim} 

In this section we give necessary preliminary definitions and results related to arithmetic symbols and quantum circuits.

\subsection{Jacobi symbol}
\label{prelim:jacobi}

We discuss the Jacobi symbol, that is a generalization of the Legendre symbol, as defined below. 

\begin{definition}[\textbf{Legendre symbol}]
Let $a$ and $p$ be an integer and an odd prime, respectively. The Legendre symbol $\legendre{a}{p}$ is defined as follows.
\begin{equation}
    \legendre{a}{p} = 
    \begin{cases}
    0, & \text{ if } p | a; \\
    1, & \text{ if } \exists b \text{ s.t. } a\equiv b^2\mod p; \\
    -1, & \text{ otherwise }.
    \end{cases}
\end{equation}
\label{defn:legendre}
\end{definition}

\begin{definition}[\textbf{Jacobi symbol}]
Let $a$ be an integer and $n$ be an odd positive integer with factorization $n = p_1^{e_1}\ldots p_k^{e_k}$. The Jacobi symbol $\legendre{a}{n}$ is defined as follows.
\begin{eqnarray}
\legendre{a}{n} = \legendre{a}{p_1}^{e_1} \legendre{a}{p_2}^{e_2} \cdots \legendre{a}{p_k}^{e_k}
\end{eqnarray}
    \label{defn:jacobi}
\end{definition}

In the following points we enumerate some properties of the Jacobi symbol that will aid in the comprehension of this paper. Let $m, n$ be positive odd integers.
\begin{enumerate}
    \item If $\gcd(a,n) > 1$, then $\legendre{a}{n} = 0$. Else, $\legendre{a}{n}\in \{-1,1\}$.

    \item $\legendre{ab}{n} = \legendre{a}{n}\legendre{b}{n}$.

    \item $\legendre{a}{mn} = \legendre{a}{m}\legendre{a}{n}$.

    \item $\legendre{a}{n} = \legendre{b}{n}$ if $a\equiv b\mod n$.

    \item $\legendre{-1}{n} = (-1)^{(n-1)/2}$.

    \item $\legendre{2a}{n} = (-1)^{(n^2-1)/8}\legendre{a}{n}$. This is equivalent to the following.
    \begin{equation}
    \legendre{2a}{n} = 
        \begin{cases}
        -\legendre{a}{n},  & \text{ if } n\equiv 3,5\mod 8;    \\
        \legendre{a}{n}, & \text{ if } n\equiv 1,7\mod 8.
        \end{cases} \label{eqn:jacobi_property_even}
    \end{equation}

    \item \textbf{Quadratic reciprocity: } If $\gcd(a,n) = 1$ and $a$ is odd and positive, then
    \begin{eqnarray}
        \legendre{a}{n}\legendre{n}{a} = (-1)^{(a-1)(n-1)/4}.   \nonumber
    \end{eqnarray}
    Consequently, whenever $a$ is odd and positive (perhaps having common factors with $n$), we will have
    \begin{eqnarray}
        \legendre{a}{n} = (-1)^{(a-1)(n-1)/4}\legendre{n}{a}.   \nonumber
    \end{eqnarray}
Equivalently, we can write the preceding equation as follows.
\begin{equation}
    \legendre{a}{n} = 
    \begin{cases}
    -\legendre{n}{a}, & \text{ if } a\equiv n \equiv 3\mod 4;   \\
    \legendre{n}{a}, & \text{ otherwise}.
    \end{cases} \label{eqn:quadratic_reciprocity}
\end{equation}
\end{enumerate}

We define the following symbol that approximates a Jacobi symbol, and will be used for the factoring algorithm in this paper.

\begin{definition}[\textbf{Approximate Jacobi symbol } $\mathbf{j_n(a)}$ \cite{2025_KRVK} ]
    Let $a$ be an integer and $n$ be an odd positive integer. Then the symbol $j_n(a)\in\{-1,1\}$ is such that $j_n(a) =\legendre{a}{n} $ when $\gcd(a,n)=1$ and can be arbitrary for other $a$ .
    \label{defn:j_n_a}
\end{definition}

In the following two lemmas we prove some properties of the function computing the Jacobi symbol of an odd integer with respect to an odd integer modulus.

\begin{lemma}

Let $B$ be an odd positive integer. For any integer $z$ we have
\begin{eqnarray}
    \legendre{2z+1}{B} = \legendre{2}{B}\legendre{z+a}{B},  \nonumber
\end{eqnarray}
where $a = 2^{-1}\mod B$.
    \label{lem:odd_jacobi}
\end{lemma}

\begin{proof}
    Since $B$ is odd, so $2$ has a multiplicative inverse modulo $B$. We choose $a=(B+1)/2$ such that
    \begin{eqnarray}
        2(z+a) = 2z+B+1 \equiv 2z+1\mod B.  \nonumber
    \end{eqnarray}
    Using property (4) and the multiplicative property (2) we have
    \begin{eqnarray}
        \legendre{2z+1}{B} = \legendre{2(z+a)}{B} = \legendre{2}{B}\legendre{z+a}{B}.   \nonumber
    \end{eqnarray}
\end{proof}

\begin{lemma}
Let $B>1$ be an odd square-free integer. For any integer $z$, 
\begin{eqnarray}
    \legendre{2z+1}{B} = \sum_{k=0}^{B-1} c_k e^{i\frac{2\pi kz}{B}}, \qquad |c_k|=\begin{cases}
        \frac{1}{\sqrt{B}}; & \quad\text{if }\quad\gcd(k,B)=1 \\
        0 ;& \quad\text{if }\quad\gcd(k,B)>1
    \end{cases} \nonumber
\end{eqnarray}

    \label{lem:odd_jacobi_fourier}
\end{lemma}
The proof of this lemma has been provided in Appendix \ref{app:proof}.

\subsection{Quantum gates and gadgets}
\label{prelim:qGate}

The circuits in this paper are constructed with the Clifford+T and Clifford+Toffoli gate sets. Both of these gates are universal, fault-tolerant, and have been widely used to implement quantum circuits. The Toffoli gate, can be implemented with either 7 T gates \cite{2010_NC} or 4 T gates \cite{2013_J}. The ancilla-and-fixup construction of \cite{2013_J} has been recast as the \emph{temporary logical AND} gadget in \cite{2018_G}. It uses 4 T gates and computes the AND of two bits on a third qubit, initialized to $\ket{0}$ state. The uncomputation that resets the third qubit to its initial state, can be done with measurement operations, using no T gate.

\paragraph{Notation:} Parenthesized subscripts are used to denote the qubits on which a gate acts. For multi-qubit-controlled gates, the control and target qubits are separated by a semi-colon. For example, $\tof_{(q_1,q_2;q_3)}$ denotes a Toffoli gate with control on qubits $q_1$, $q_2$, and target on qubit $q_3$. $C^kX_{(\mathcal{S};t)}$ denotes a multi-controlled-X gate with $\mathcal{S}$ being the set of control qubits, and $t$ being the target qubit. Also, $|\mathcal{S}|=k$.

\paragraph{Cost metrics:} As in many previous works, we use the following cost metrics to assess and compare the various quantum circuits described in this paper and other papers. 
\begin{itemize}
    \item \emph{T-count:} This is the number of T gates in a quantum circuit. Since the cost of fault-tolerantly implementing the T-gate is higher than the Clifford gates in most error correction schemes, so it is important to reduce the number of T gates used. We denote the T-count of a circuit or unitary by $\tcount(.)$.

    \item \emph{Toffoli-count:} This denotes the number of Toffoli gates in a quantum circuit. Again, the importance of optimizing the number of Toffoli gates stems from its more costly fault-tolerant implementation in most quantum error-correction schemes. The Toffoli-count of a circuit or unitary is denoted by $\tofcount(.)$.

    \item \emph{CNOT-count:} This is the number of CNOT gates used in a quantum circuit. Though a Clifford gate, recent progress in quantum error correction \cite{2024_GSJ} suggests that in certain error regimes, the cost of fault-tolerant implementation of a CNOT gate is comparable to that of a T gate. Further, it is a multi-qubit entangling gate and error-prone. So it is unwise to increase the CNOT-count by a massive extent. The CNOT-count of Clifford+Toffoli and Clifford+T circuits are denoted by $\n_{Tof}(.)$ and $\n_T(.)$, respectively. 

    \item \emph{Qubit-count:} This refers to the total number of (logical) qubits used to implement a quantum circuit. Existing and near-term fault-tolerant quantum computers are constrained by limited number of qubits, making this an important cost metric. The qubit-count of a circuit is denoted by $\q(.)$. A set of qubits, often with some specific functionality, is referred to as \emph{register}.

    The qubits storing input values or information that can be considered output and useful for further computation, are referred to as \emph{input} or \emph{output} qubits, respectively. At the end of an operation, if a qubit is not restored to its initial state, that is, the state at the beginning of the operation, nor does it store any useful information, then we refer to it as \emph{garbage} qubit. If a qubit is restored to its initial state at the end of an operation, then it is referred to as \emph{ancilla} qubit.
\end{itemize}

\subsection{Quantum arithmetic primitives}
\label{prelim:arith}

In this section we list some state-of-the-art arithmetic circuits that have been used for the implementation of the algorithms in this paper. Now, over the years numerous quantum circuits have been designed for a given arithmetic operation. Often, these constructions come with various design trade-offs. In this paper our focus is on (early) fault-tolerant implementation. So, we have preferred those circuits that optimize Toffoli-count, T-count and /or qubit-count, without increasing the CNOT-count by a massive margin. We do not prioritize optimizing Toffoli or T-depth in this paper. We mention alternative constructions optimizing depth at appropriate places.

\paragraph{ $\mathbf{\add_k}$ (Adder):} (a) The in-place quantum ripple-carry (QRC) adder in \cite{2010_TTK} uses $2k-1$ Toffoli and $5k-5$ CNOT gates, in order to add two $k$-bit integers. There are two $k$-bit registers that store the input integers. After computation, one of these registers is restored to its initial state, while the other stores $k$-bits of the sum. The most significant bit (MSB) of the sum, also called the \textbf{high-bit} is stored in an additional qubit. Thus the overall circuit has $2k+1$ qubits. Its Toffoli-depth is $2k-1$.

(b) The QRC adder in \cite{2018_G} uses $k$ logical AND gadgets and measurement operations, that reduce the T-count at the cost of extra ancilla. Thus, this adder uses $4k$ and $6k$ T and CNOT gates, respectively. It also uses $k$ extra ancilla, apart from the $2k+1$ qubits required to store input and output. The T-depth is $2k$.  

Here we mention that the quantum carry look-ahead adder (QCLA) in \cite{2006_DKRS} can be used if the aim is to optimize Toffoli/T-depth. Compared to the adders mentioned in the previous two paragraphs, the QCLA adder enjoys exponentially less circuit depth, while its gate and qubit-count increases by a constant times.

\paragraph{$\comp_k$ (Comparator):} Suppose we want to compare two $k$-bit integers - $b$ and $a$. This can be done at the cost of 1 adder circuit \cite{2004_CDKM}. At the end of comparison, both the input registers remain unchanged. The high-bit, stored in an additional ancilla, indicates the result of comparison.

\paragraph{$c-\add_k$ or $c-\sub_k$ (Conditional/Controlled adder or subtractor):} For our application, we always ensure that the difference of two number is positive. So we can use the COMP-N-SUB unitaries, developed in \cite{2026_MGK}, as conditional/controlled adders, and hence subtractors, as described in \cite{2026_MGK}.  The resource estimate for COMP-N-SUB-I is as follows.
\begin{eqnarray}
    \tcount(\cns-I) &\leq& 18k-4    \label{eqn:cns_I_T} \\
    \tcount^{of}(\cns-I) &\leq& 3k-1    \label{eqn:cns_I_Tof}   \\
    \n_{Tof}(\cns-I) &\leq& 4k-5  \label{eqn:cns_I_cnot_Tof}  \\
    \n_T(\cns-I) &\leq& 25k-12     \label{eqn:cns_I_cnot_T}
\end{eqnarray}
Apart from the $2k$ input qubits and 1 control qubit, we do not require any additional ancilla/garbage qubit. Here we comment that similar T-counts have also been obtained in \cite{2025_KJM} by optimization of previous controlled-adders \cite{2018_MT}. But this construction uses 1 extra qubit. 

The resource estimate for COMP-N-SUB-III is as follows.
\begin{eqnarray}
    \tcount(\cns-III) &\leq& 11k    \label{eqn:cns_III_T} \\
    \n_T(\cns-III) &\leq& 19k-7 \label{eqn:cns_III_cnot_T}
\end{eqnarray}
Apart from the input qubits and 1 control qubit, we require $k-1$ extra ancilla that are restored to their initial states. If we use Jones' \cite{2013_J} Toffoli construction, then we can reduce T-count further to $8k$, but at the cost of using more ancilla and measurement.

For optimizing circuit depth one can consider COMPN-N-SUB-II circuits in \cite{2026_MGK}.

\paragraph{$\mult_k$ (Multiplier):} We take the multiplier of \cite{2018_MT}, that has been designed to reduce the T-count. Suppose we want to multiply two $k$-bit integers. The Toffoli-count is at most
\begin{eqnarray}
    3k^2-2, \label{eqn:mult_tof}
\end{eqnarray}
and the T-count is at most
\begin{eqnarray}
    18k^2+3k-14. \qquad  [\text{shown in } \cite{2025_KJM}]  \label{eqn:mult_t}
\end{eqnarray}
There are $2k$ qubits to store the input and $2k+1$ qubits to store the output. So, total number of qubits required is $4k+1$.

\paragraph{ $\inv_k$ (Modular inversion in $\fld_{2^k}$):} We take estimates from the GCD based inversion algorithm analysed in \cite{2020_BBHL}. The Toffoli-count is at most
\begin{eqnarray}
    12k^2+(88k-44)\lfloor\log k\rfloor+116k-62, \label{eqn:bbhl_tof}
\end{eqnarray}
and the CNOT-count is at most
\begin{eqnarray}
    24k^2+8k\lfloor\log k\rfloor+O(k).  \label{eqn:bbhl_cnot}
\end{eqnarray}
Apart from $3k$ qubits required to store the input and output qubits, it requires $4k+\lfloor\log k\rfloor+8$ ancillary qubits. Here we mention that there is another Fermat's Little Theorem based inversion algorithm in \cite{2020_BBHL}. But it requires nearly twice the number of qubits. So in spite of its higher Toffoli-count, we consider the GCD based inversion algorithm.

\paragraph{$\divider_{k,\ell}$ (Divider):} We use the NON-RES-DIV circuit of \cite{2026_MGK}, with $m'=1$. Suppose we want to divide a $k$-bit dividend by an $\ell$-bit divisor. The resource estimates for NON-RES-DIV circuit-1 are as follows.
\begin{eqnarray}
    \tcount^{of}(NRes_1) &=& 2k\ell+3(k+\ell)-1 \label{eqn:NRes_1_tof} \\
    \tcount(NRes_1) &=& 14k\ell + 3(7k+6\ell)-4  \label{eqn:NRes_1_t} \\
    \n_{Tof}(NRes_1) &=& 5k\ell+5k+4\ell-5   \label{eqn:NRes_1_cnot_tof} \\
    \n_T(NRes_1) &=& 19k\ell+26k+25\ell-12      \label{eqn:NRes_1_cnot_t}
\end{eqnarray}
We require $k+2\ell+3$ qubits, out of which 2 are ancilla qubits, that are restored to their initial $\ket{0}$ state. Also, $\ell$ of the qubits store the divisor before and after the computation. 

The resource estimates for NON-RES-DIV circuit-3 are as follows.
\begin{eqnarray}
    \tcount(NRes_3) &=& 4k\ell+4k+11\ell  \label{eqn:NRes_3_t} \\
    \n_T(NRes_3) &=& 16k\ell+17k+19\ell-7   \label{eqn:NRes_3_cnot_t}
 \end{eqnarray}
We require $k+3\ell+4$ qubits, out of which $\ell+1$ are ancilla.

For optimizing circuit depth one can consider NON-RES-DIV circuit-2 in \cite{2026_MGK}.

\subsection{Modifications of NON-RES-DIV algorithm for classical dividend}
\label{prelim:modNonResDiv}

\begin{table}[h]
\scriptsize
    \centering
    \begin{tabular}{|c|c|c|c|c|c|}
    \hline
      \multicolumn{2}{|c|}{}   &  \multicolumn{2}{|c|}{\bf NON-RES-DIV-cl circuit} & \multicolumn{2}{|c|}{\bf NON-RES-DIV-clodd circuit} \\
      \cline{3-6}
       \multicolumn{2}{|c|}{}  & {\bf 1} & {\bf 3} & {\bf 1}  & {\bf 3} \\ 
    \hline\hline
         \multicolumn{2}{|c|}{\bf Toffoli-count}  & $\ell(3k-\ell)$ & - & $2k\ell$ & - \\
      \hline
      \multicolumn{2}{|c|}{\bf T-count} & $7\ell(3k-\ell)$ & $2\ell(3k-\ell)$ & $14k\ell$ & $4k\ell$ \\
      \hline\hline
      \multirow{2}{*}{\bf Qubit-count} & Total & $0.5(k+5\ell+11)$ & $0.5(k+7\ell+13)$ & $2\ell+5$ & $3\ell+7$  \\
      \cline{2-6}
       & Ancilla & $2$  & $\ell+3$ & $5$ & $\ell+7$  \\
      \hline\hline
      \multirow{2}{*}{\bf CNOT-count} & Clifford+Toffoli & $3.5\ell(3k-\ell)$ & - & $8k\ell$ & -  \\
      \cline{2-6}
      & Clifford+T & $10.5\ell(3k-\ell)$ & $9\ell(3k-\ell)$ & - & $19k\ell$ \\
      \hline
    \end{tabular}
    \caption{Resource requirements of quantum circuits for the NON-RES-DIV-cl and NON-RES-DIV-clodd algorithms. Only leading-order terms are shown. Here, $k$ and $\ell$ are the numbers of bits in the binary representations of the dividend and divisor, respectively.}
    \label{tab:nonRestore}
\end{table}

If we are required to compute only the remainder and the dividend is classical, then it is possible to modify the NON-RES-DIV algorithm in \cite{2026_MGK}, in order to reduce the qubit requirement, compared to the circuit in \cite{2026_MGK}. But this comes at the cost of an increase in the gate-count. A classical dividend implies that we can have it as input by applying X gates on qubits in $\ket{0}$ state. In short, our idea is to implement some fraction of the NON-RES-DIV algorithm iterations using some extra ancilla. Then we copy the residue, uncompute such that all other qubits are returned to their initial $\ket{0}$ states. The qubits storing the residue, as well as the uncomputed ones, are then used to implement the remaining iterations. We refer to this modified algorithm as NON-RES-DIV-cl algorithm ("cl" for classical dividend). A description of this modified algorithm, along with its implementing circuit and resource estimates, have been provided in Appendix \ref{app:non_res_div_less_qubit}. 

\paragraph{Odd divisors only :} Additionally, if the divisor is odd then we can have reduction in the qubit-count of NON-RES-DIV algorithm by resetting and reusing the qubits that store the quotient. We do not require to store the complete dividend, since it is classical. The remainder gets computed in the register storing parts of the dividend, the divisor register remains unchanged. And the rest of the qubits are reset to their initial states.  We refer to this modified algorithm as NON-RES-DIV-clodd algorithm ("cl" for classical dividend, and "odd" for odd divisor). A description of this modified algorithm, along with its implementing circuit and resource estimates, have been provided in Appendix \ref{app:non_res_div_odd_divisor}. 

We have discussed two variants of circuit for each NON-RES-DIV-cl and NON-RES-DIV-clodd algorithm. The first variant, that we call circuit 1, has been implemented with the QRC adder in \cite{2010_TTK} and COMP-N-SUB circuit-I \cite{2026_MGK}. The aim of this design is to optimize the Toffoli-count and qubit count. The second variant, that we call circuit 3, has been implemented with the modified QRC adder in \cite{2018_G} and COMP-N-SUB circuit-III \cite{2026_MGK}. The aim of this design is to optimize the T-count, at the cost of an increase in the qubit-count.  In Table \ref{tab:nonRestore} we have summarized the resource estimates of NON-RES-DIV-cl and NON-RES-DIV-clodd circuits 1 and 3.

For optimizing circuit depth one can follow similar procedure using the QCLA adder in \cite{2006_DKRS} and COMP-N-SUB circuit-II \cite{2026_MGK}. Since in this paper we do not aim to optimize the circuit depth, so we do not delve into it. Here, we remark that similar modifications are possible for the other division algorithms described in \cite{2026_MGK}. We have selected NON-RES-DIV algorithm because of its lower gate complexity.

\section{Quantum algorithm for computing the Jacobi symbol}
\label{sec:jacobi_symbol} 

\begin{algorithm}
    \scriptsize
    \caption{JACOBI-SYMBOL-I }
    \label{alg:jacobi_CFS26}

    \KwIn{(i) $u\in\intg_{>0}$; (ii) $v\in 2\intg_{>0}+1$. $u,v<2^n$ }

    \KwOut{Jacobi symbol $\legendre{u}{v}$}

    $t\leftarrow 1$ \;
    \While{$u\neq 0$}
    {
        $b\leftarrow u\mod 2$   \;
        \If{$b==1$}
        {
            \If{$u<v$}
            {
                $\swap(u,v)$    \;
                \If{$u\mod 4\equiv 3$ and $v\mod 4\equiv 3$}
                {
                    $t\leftarrow -t$    \;
                }
            }
            $u\leftarrow u-v$   \;
        }
        $u\leftarrow u/2$   \;
        \If{ $v\mod 8\equiv 3$ or $v\mod 8\equiv 5$ }
        {
            $t\leftarrow -t$    \;
        }
    }
    \If{$v\neq 1$}
    {
        \textbf{return} $0$  \;
    }
    \textbf{return} $t$ \;
    
\end{algorithm}

Several algorithms have been developed to compute the Jacobi symbol. Many of them have complexity that scales quadratically with the bit-size of the input integers \cite{2005_CP, 2012_LPDS, 2013_C, 2024_LC, 2026_CFS}. There exist asymptotically faster algorithms, for example, \cite{2010_BZ}, but for smaller inputs, their complexity does not translate to real-world efficiency gains. So, these have not found widespread practical use. For example, the algorithm in \cite{2010_BZ} is faster than a quadratic complexity algorithm for numbers with a bit-size of at least 35000. That is why in this paper we focus on the quadratic complexity algorithms.   
In this section, we first develop a quantum circuit for a classical algorithm, the pseudocode of which has been given in Algorithm \ref{alg:jacobi_CFS26}. This has been taken from \cite{2026_CFS}. Next, we assume that one of the input integers is classical. We describe a procedure to modify Algorithm \ref{alg:jacobi_CFS26}, such that the qubit usage and gate complexity are reduced. In Appendix \ref{app:LPDS12} we have discussed the quantum implementation of another classical algorithm (\cite{2012_LPDS}) for comparison. Since it has higher qubit-count and gate-count, so in this section we explain in detail the quantum implementation of the algorithm described in \cite{2026_CFS}.

\subsection{A quantum circuit for computing Jacobi symbol  }
\label{subsec:CFS26}

\begin{figure}[h]
    \centering
    \Qcircuit @C=1em @R=1em{
    \lstick{\ket{0}_c} &\qw &\multigate{10}{COMP} &\ctrl{11} &\qw &\qw &\multigate{10}{COMP} &\qw &\qw &\qw &\qw &\qw &\qw &\qw &\qw &\qw &\qw &\qw &\qw &\qw &\qw &\qw  \\
    \lstick{u_{n-1}} &\qw &\ghost{COMP} &\qw &\qw &\qw &\ghost{COMP} &\qswap &\qw &\qw &\qw &\qw &\qw &\qw &\qw &\qw &\multigate{9}{c-SUB} &\qw &\qw &\multigate{4}{U_{/2}} &\qw &\qw   \\
    \lstick{\vdots} & &\ghost{COMP} & &\vdots & &\ghost{COMP} & &\ddots & & & & & &\vdots & &\ghost{c-SUB} &\vdots & &\ghost{U_{/2}} &\vdots &  \\
    \lstick{u_2} &\qw &\ghost{COMP} &\qw &\qw &\qw &\ghost{COMP} &\qw &\qw &\qswap &\qw &\qw &\qw &\qw &\qw &\qw &\ghost{c-SUB} &\qw &\qw &\ghost{U_{/2}} &\qw &\qw    \\
    \lstick{u_1} &\qw &\ghost{COMP} &\qw &\qw &\qw &\ghost{COMP} &\qw &\qw &\qw &\qswap &\ctrl{5} &\qw &\ctrl{5} &\qw &\qw &\ghost{c-SUB} &\qw &\qw &\ghost{U_{/2}} &\qw &\qw     \\
    \lstick{u_0} &\ctrl{6} &\ghost{COMP} &\qw &\qw &\qw &\ghost{COMP} &\qw &\qw &\qw &\qw &\qw &\qw &\qw &\qw &\qw &\ghost{c-SUB} &\qw &\qw &\ghost{U_{/2}} &\qw &\qw     \\
    \lstick{v_{n-1}} &\qw &\ghost{COMP} &\qw &\qw &\qw &\ghost{COMP} &\qswap\qwx &\qw &\qw &\qw &\qw &\qw &\qw &\qw &\qw &\ghost{c-SUB} &\qw &\qw &\qw &\qw &\qw     \\
    \lstick{\vdots} & &\ghost{COMP} & &\vdots & &\ghost{COMP} & &\ddots & & & & & &\vdots & &\ghost{c-SUB} &\vdots & &\vdots & &  \\
    \lstick{v_2} &\qw &\ghost{COMP} &\qw &\qw &\qw &\ghost{COMP} &\qw &\qw &\qswap\qwx &\qw &\qw &\qw &\qw &\qw &\qw &\ghost{c-SUB} &\ctrl{1} &\qw &\ctrl{1} &\qw &\qw     \\
    \lstick{v_1} &\qw &\ghost{COMP} &\qw &\qw &\qw &\ghost{COMP} &\qw &\qw &\qw &\qswap\qwx &\ctrl{4} &\qw &\ctrl{4} &\qw &\qw &\ghost{c-SUB} &\targ &\ctrl{5} &\targ &\qw &\qw     \\
    \lstick{v_0} &\qw &\ghost{COMP} &\qw &\qw &\qw &\ghost{COMP} &\qw &\qw &\qw &\qw &\qw &\qw &\qw &\qw &\qw &\ghost{c-SUB} &\qw &\qw &\qw &\qw &\qw     \\
    \lstick{\ket{0}_p} &\targ &\qw &\ctrl{1} &\qw &\qw &\qw &\qw &\qw &\qw &\qw &\qw &\qw &\qw &\qw &\qw &\ctrl{-1} &\qw &\qw &\qw &\qw &\qw   \\
    \lstick{\ket{0}_a} &\qw &\qw &\targ &\qw &\qw &\qw &\ctrl{-11} &\qw &\ctrl{-9} &\ctrl{-8} &\qw &\ctrl{1} &\qw &\qw &\qw &\qw &\qw &\qw &\qw &\qw &\qw     \\
    \lstick{\ket{0}_b} &\qw &\qw &\qw &\qw &\qw &\qw &\qw &\qw &\qw &\qw &\targ &\ctrl{1} &\targ &\qw &\qw &\qw &\qw &\qw &\qw &\qw &\qw     \\
    \lstick{\ket{0}_r} &\qw &\qw &\qw &\qw &\qw &\qw &\qw &\qw &\qw &\qw &\qw &\targ &\qw &\qw &\qw &\qw &\qw &\targ &\qw &\qw &\qw 
     }
    \caption{ $\mathcal{C}_1$: A quantum circuit for one iteration (steps 2-17) of Algorithm \ref{alg:jacobi_CFS26}, on $n$-bit integers.}
    \label{fig:jacobi_CFS26_compress}
\end{figure}
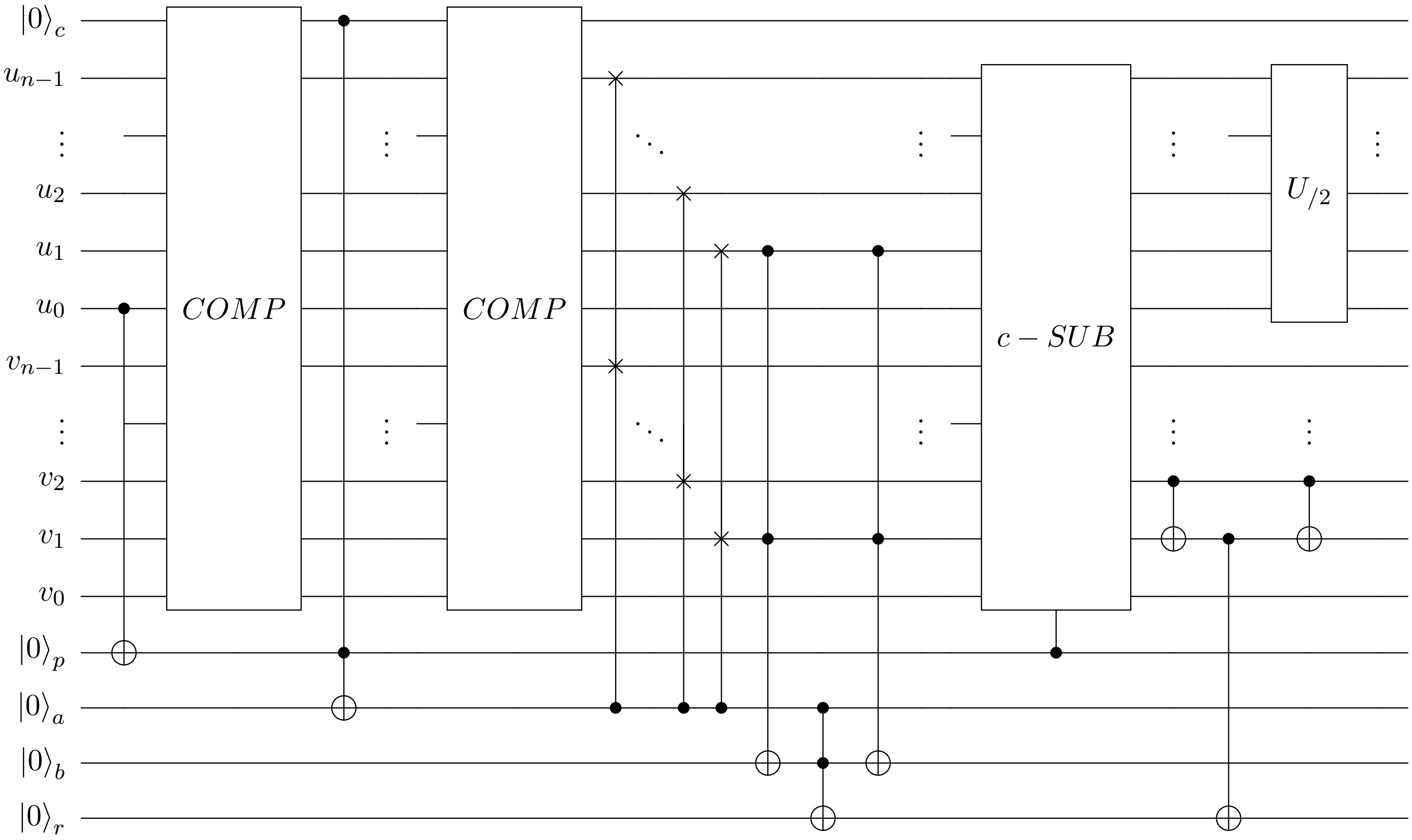

We first briefly describe the classical Algorithm \ref{alg:jacobi_CFS26} (JACOBI-SYMBOL-I). Repeated subtractions are performed until the lower integer is $1$. These subtractions are performed only if both integers are odd. It is ensured that the lower integer is always odd. Whenever the upper integer is even, we remove one trailing zero. The sign of the Jacobi symbol is adjusted according to the properties listed in Section \ref{prelim:jacobi}.

In Figure \ref{fig:jacobi_CFS26_compress} we have drawn a quantum circuit that implements one iteration (steps 2-17) of Algorithm \ref{alg:jacobi_CFS26}. We refer to this circuit as $\mathcal{C}_1$. There are two $n$-qubit registers - $(u_{n-1},\ldots,u_0)$ and $(v_{n-1},\ldots,v_0)$, that store the $n$-bit input integers, $u$ and $v$, respectively. The qubit $r$, initialized to $\ket{0}$, is meant to store the approximate Jacobi symbol $j_v(u)$ (Definition \ref{defn:j_n_a}). More specifically, values of $j_v(u)$ are encoded in the states of qubit $r$. At the end of all iterations, it remains in state $\ket{0}$ if $ j_v(u) = \legendre{u}{v}=1 $; and it flips to $\ket{1}$ state if $ j_v(u) = \legendre{u}{v}=-1 $. Later we will discuss the modifications required to compute the Jacobi symbol $\legendre{u}{v}$ (Definition \ref{defn:jacobi}).   

The unitaries $\comp$ and $\cSub$ are comparator and conditional/controlled subtractor, respectively. The unitary $U_{/2}$ divides an integer by $2$, that is, it shifts the bits cyclically by 1 position such that the least significant bit becomes the most significant one. This can be implemented by a series of SWAP gates on register $u$. The result of comparator is stored in qubit $c$, initialized to $\ket{0}$. We start by testing if $u$ is odd i.e. $u_0 = \ket{1}$. If so, then the qubit $p$, initialized to $\ket{0}$, flips to $\ket{1}$. Using a Toffoli gate, we compute the product $pc$ in qubit $a$. Then we uncompute $c$ by applying another comparator. 

The variables $p$ and $a=pc$ can take values - (0,0), (1,0) or (1,1). So for 3 iterations there are $3^3<2^5$ distinct combinations. It is possible to encode this information in 5 qubits. This implies that it is possible to uncompute 1 qubit after every 3 iterations. This observation has been made in \cite{2026_S}, and a quantum circuit to do this has been given in Figure 1 of \cite{2026_S}. For completeness, a proof of the correctness of this circuit, called the "compression circuit", is provided in Appendix \ref{app:compress_ckt}, with an illustration in Figure \ref{fig:compress_ckt}.

The portion of the circuit before $U_{/2}$ in Figure \ref{fig:jacobi_CFS26_compress}, implements steps 4-12 of Algorithm \ref{alg:jacobi_CFS26}. Qubit $b$, initialized to $\ket{0}$ state, stores an intermediate value in order to test the conditions in step 7. This qubit is reset again to its initial state. The remaining part of the circuit implements steps 13-16. 

Suppose  Algorithm \ref{alg:jacobi_CFS26} requires $N_{I,n}$ iterations of steps 2-17 when working with $n$-bit integers. So we need to implement the circuit in Figure \ref{fig:jacobi_CFS26_compress} a total $N_{I,n}$ number of times. We implement the compression circuit after every 3 iterations, that is $\left\lfloor\frac{N_{I,n} }{3}\right\rfloor$ number of times. We refer to this concatenated quantum circuit as $\mathcal{C}_J$.

\paragraph{Computing the Jacobi symbol:} For our algorithm in this paper we need to compute the approximate Jacobi symbol $j_v(u)$ (Definition \ref{defn:j_n_a}), and not the complete Jacobi symbol $\legendre{u}{v}$ (Definition \ref{defn:jacobi}). So we do not need to implement steps 18-20. A quantum circuit for computing $\legendre{u}{v}$ can be obtained by allotting another qubit $r'$, initialized to state $\ket{0}$, and appending a MCX gate at the end of $\mathcal{C}_J$. At the end of all $N_{I,n}$ iterations if $\ket{v} = \ket{0,\ldots,1}$, which can be tested with a $C^nX_{( \{\conj{v_{n-1}},\ldots,\conj{v_1},v_0 \} ;r')}$ gate, then $r'$ flips to $\ket{1}$ state. This last MCX gate implements steps 18-20.So if $\ket{r'} = \ket{0}$ then $\legendre{u}{v}=0$. If $\ket{r'r} = \ket{10}$ then $\legendre{u}{v}=1$; while $\ket{r'r} = \ket{11}$ implies $\legendre{u}{v} = -1.$

\paragraph{Number of iterations:} The number of iterations, $N_{I,n}$, can be upper bounded by $2n$ since in each iteration we reduce the bit-length of one of the integers by at least 1. We experimented with random integers such that $v < 10^{29}$ and $u\leq v$. We can always assume $u\leq v$. If not, then we discard the trailing zeros from $u$ to obtain an odd integer $u'$. We swap the numerator and denominator if $u'>v$ and adjust the sign of the Jacobi symbol according to Equations \ref{eqn:jacobi_property_even} and \ref{eqn:quadratic_reciprocity}.  In Appendix \ref{app:iterations} we have provided more detail of our experiments. From Figure \ref{fig:iterations} we conclude that for arbitrary $n$ it is safe to take $N_{I,n}\leq 2n$ .

In the following paragraphs we give resource estimates for a Clifford+Toffoli and Clifford+T implementation of $\mathcal{C}_J$, since we need to compute only the approximate Jacobi symbol. 

\subsubsection*{Clifford+Toffoli implementation}

In this case our aim is to optimize the Toffoli-count.

\underline{\emph{Toffoli-count: }} First we consider $\mathcal{C}_1$. We require at most $2(2n-1)$ and $3n-1$ Toffolis for two comparators and controlled-subtractor (Equation \ref{eqn:cns_I_Tof}). There are an additional 4 Toffolis. There are $n-1$ CSWAPs, and these can be implemented with $n-1$ Toffolis. Note, we do not require CSWAP to swap $u_0$ and $v_0$, since if the control is $\ket{1}$ then it is ensured that both $u_0=v_0=\ket{1}$. So, for a Clifford+Toffoli implementation of $\mathcal{C}_1$, the number of Toffolis required is
\begin{eqnarray}
    \tcount^{of}\left(\mathcal{C}_1 \right) &\leq& 2(2n-1)+(3n-1)+(n-1)+4 = 8n.
\end{eqnarray}
Each compression circuit (Figure \ref{fig:compress_ckt} in Appendix \ref{app:compress_ckt}) has 5 Toffoli and 6 CNOT gates. Hence, for a Clifford+Toffoli implementation of $\mathcal{C}_J$, the number of Toffolis required is
\begin{eqnarray}
    \tcount^{of}\left(\mathcal{C}_J\right) \leq 8nN_{I,n}+5\left\lfloor\frac{N_{I,n} }{3}\right\rfloor.  
    \label{eqn:tof_CFS26_compress}
\end{eqnarray}

\underline{\emph{CNOT-count: }} We require $5n-5$ and $4n-5$ CNOTs for Clifford+Toffoli implementation of each comparator and c-SUB (Equation \ref{eqn:cns_I_cnot_Tof}). We require a pair of CNOT gates conjugating a Toffoli, to implement each CSWAP. We also require 4 more CNOT gates. So the number of CNOT gates required for a Clifford+Toffoli implementation of $\mathcal{C}_1$ is
\begin{eqnarray}
    \n_{Tof}\left(\mathcal{C}_1 \right) &\leq& 2(5n-5)+(4n-5)+2(n-1)+4 = 16n-13.
\end{eqnarray}
So, including the compression circuits, the number of CNOT gates required for a Clifford+Toffoli implementation of $\mathcal{C}_J$ is
\begin{eqnarray}
    \n_{Tof}\left(\mathcal{C}_J\right) \leq (16n-13)N_{I,n}+6\left\lfloor\frac{N_{I,n} }{3}\right\rfloor.  
    \label{eqn:cnot_tof_CFS26_compress}
\end{eqnarray}

\underline{\emph{Qubit-count:}} There are $2n$ input qubits and 1 qubit to store the approximate Jacobi symbol. There are 2 ancilla qubits, $c$ and $b$, that are restored to their initial states after each iteration, and hence are re-used in every iteration. Each iteration requires 2 garbage qubits, $a$ and $p$. But due to the compression circuit one of the 6 garbage qubits are reset after every 3 iterations. So, total number of garbage qubits is $5\left\lfloor\frac{N_{I,n} }{3}\right\rfloor+2(N_{I,n} \%3) \approx 1.667N_{I,n} $. 

\subsubsection*{Clifford+T implementation }

In this case our primary goal is to optimize the T-count. So for each unitary we pick the implementation that optimizes the T-count. For example, we implement each Toffoli using the construction in \cite{2013_J}, that has 4 T, 8 CNOT, measurement operators and 1 ancilla. A compute-uncompute Toffoli pair can be implemented with 4 T gates, measurement operator and 6 CNOT gates \cite{2018_G}.   

\underline{\emph{T-count:}} Using logical AND gadgets and type-III COMP-N-SUB, we require at most $2\cdot 4n=8n$ and $11n$ (Equation \ref{eqn:cns_III_T}) T gates for the two comparators and controlled-subtractor, respectively, in $\mathcal{C}_1$. There is one compute-uncompute Toffoli pairs, and these require $4$ T gates. The remaining two Toffolis can be implemented with $2\cdot 4=8$ T gates. The $n-1$ CSWAPs can be implemented with $4(n-1)$ T gates using 1 extra ancilla. Thus, the number of T gates required per iteration is
\begin{eqnarray}
    \tcount\left(\mathcal{C}_1 \right) &\leq& 8n+11n+8+4+4(n-1) = 23n+8.
\end{eqnarray}
Including the compression circuits, the number of T gates required to implement the complete circuit $\mathcal{C}_J$, is
\begin{eqnarray}
    \tcount\left( \mathcal{C}_J \right) &\leq& N_{I,n} (23n+8)+20\left\lfloor\frac{N_{I,n} }{3}\right\rfloor.  
    \label{eqn:t_CFS26_compress}
\end{eqnarray}

\underline{\emph{CNOT-count:}}  We require $6n$ and $19n-7$ CNOTs for Clifford+T implementation of each comparator and c-SUB (Equation \ref{eqn:cns_III_cnot_T}). Each CSWAP can be implemented with at most 10 CNOT gates. We also require 4 more CNOT gates in $\mathcal{C}_1$. So the number of CNOT gates required for a Clifford+T implementation of $\mathcal{C}_1$ is
\begin{eqnarray}
    \n_{T}\left(\mathcal{C}_1 \right) &\leq& 2\cdot 6n+(19n-7)+10(n-1)+4 = 41n-13.
\end{eqnarray}
Including the CNOT gates to implement each Toffoli, the number of CNOT gates required to implement a compression circuit is at most $6+5\cdot 8=46$. So, the number of CNOT gates required for a Clifford+T implementation of the complete circuit $\mathcal{C}_J$ is
\begin{eqnarray}
    \n_{T}\left(\mathcal{C}_J\right) \leq (41n-13)N_{I,n} +46\left\lfloor\frac{N_{I,n} }{3}\right\rfloor.  
    \label{eqn:cnot_t_CFS26_compress}
\end{eqnarray}

\underline{\emph{Qubit-count:}} Apart from the $2n$ input qubits and 1 qubit to store the approximate Jacobi symbol, there are 2 ancilla qubits, $c$ and $b$, that are restored to their initial states after implementing $\mathcal{C}_1$. Each comparator uses $n$ more ancilla, that are reset to their initial states after its operation. So these can be reused at later stages. Overall, at most $n+2$ ancilla qubits suffice. Using the compression circuit, we accumulate 5 garbage qubits every 3 iterations. So, there are $5\left\lfloor\frac{N_{I,n} }{3}\right\rfloor+2(N_{I,n} \%3) \approx 1.667N_{I,n}$ garbage qubits.

\subsection{ Modular reduction to reduce quantum computational cost }
\label{subsec:CFS26_div}

\begin{algorithm}
    \scriptsize
    \caption{JACOBI-SYMBOL-B }
    \label{alg:jacobi_div}

    \KwIn{(i) $x\in \intg_{>0}$ and $x<2^m$; (ii) $N\in 2\intg_{>0}+1$ and $N<2^n$}

    \KwOut{Jacobi symbol $\legendre{x}{N}$   }

    $t \leftarrow 1$; $\quad s\leftarrow 0$    \;
    \While{$x\mod 2\equiv 0$}
    {
        $x\leftarrow x/2$; $\quad s++$  \;
    }

    \If{($s$ is odd) and ($N\mod 8\equiv 3$ or $5$)}
    {   
        $t\leftarrow -t$    \;
    }

    \If{$(N\mod 4\equiv 3)$ and $(x\mod 4\equiv 3)$}
    {
        $t\leftarrow -t$    \;
    }

    $u\leftarrow N\mod x$;  $\quad v\leftarrow x$   \;

    Apply Jacobi symbol computation algorithm to compute $t'=\legendre{u}{v}$ \;

    Return $t\cdot t'$  \;
    
\end{algorithm}

Suppose that we want to compute $\legendre{x}{N}$, where $N<2^n$, $x<2^m$, and $n>m$. To reduce computational resources, we first reduce $N$ to $N\mod x$ and then swap the numerator and the denominator. We adjust the sign of the Jacobi symbol accordingly. This ensures that after this step both integers are at most $m$-bits long. In the remaining steps, we invoke any Jacobi symbol computation algorithm with input integers of bit-length at most $m$. Without modular reduction as a pre-processing step, all steps involve operations with $n$-bit integers, and thus have a higher computational cost. A pseudocode for this modified Jacobi symbol computation algorithm, that we call JACOBI-SYMBOL-B, has been provided in Algorithm \ref{alg:jacobi_div}. 

Here we note that there exists classical Jacobi symbol computation algorithm, for example \cite{2024_LC}, that does repeated modular reduction. In our case, we perform the modular reduction once, sort of like a pre-processing. This has been done to reduce the quantum computational cost. Specifically, the quantum resource requirement of repeated modular reduction is more than repeated subtraction. We have observed that the decrease in the number of iterations obtained by performing repeated modular reduction (Figure \ref{fig:iterations} in Appendix \ref{app:iterations} ) is not enough to compensate for the cost of modular reduction itself. Thus, for a quantum implementation, it is less expensive to follow algorithms that perform repeated subtractions. Algorithm \ref{alg:jacobi_div} is a sort of hybrid, where we perform one modular reduction and more iterations of subtractions. 

Now, we discuss about the unitaries that will help in the following description about the implementation of JACOBI-SYMBOL-B algorithm.
\begin{itemize}
    \item \emph{$U_{odd}$:} Given an integer $x$, this unitary returns $s$ and $x/2^s$, where $s$ is the number of trailing zeros of $x$. A description of this unitary and an implementing circuit has been provided in Appendix \ref{app:Uodd}.

    \item \emph{$U_{mod}$:} Given integers $N$ and $x$, the unitary $U_{mod}$ is used to compute $N\mod x$. A quantum division algorithm, with an input dividend $N$ and a divisor $x$, can be used to compute the remainder $N\mod x$. These algorithms allow for superposition of both the dividend and divisor, but not all can be applied in every scenario. For example, a long division cannot be applied if the divisors in superposition have a different "effective bit-length" (length between the most significant 1 and the least significant bit) \cite{2026_MGK}. In such scenarios, the non-restoring division algorithm (NON-RES-DIV) developed in \cite{2026_MGK} has the minimum gate and qubit complexity.
    
    In this paper we consider three ways to implement $U_{mod}$. The divisor $x$ is stored in an $m$-qubit register and for the applications in this paper the dividend $N$ is classical. First, we use the NON-RES-DIV algorithm in \cite{2026_MGK}.  We allocate a register of $(n+m+1)$-qubits, initialized to state $\ket{0}^{\otimes (n+m+1)}$. We use $\X$ gates to store $N$ (dividend) in the least significant $n$ bits of this register, since $N$ is known classically. We pre-pend 2 qubits, both in $\ket{0}$ state to the $m$-qubit register storing $x$. After the application of the circuit for the NON-RES-DIV algorithm, the remainder is stored in the last $m$-qubits of the first $(n+m+1)$-qubit long register. The state of the register storing the divisor $x$, remains unchanged at the end of operations. 
    
    Second, we use the modified NON-RES-DIV-cl algorithm, described in Section \ref{prelim:modNonResDiv} and Appendix \ref{app:non_res_div_less_qubit}. Again, at the end of operations $N\mod x$ gets computed on specified qubits, and state of the register storing $x$ remains unchanged. This algorithm reduces the qubit requirement at the cost of a slight increase in gate count. We will show later that for the implementation of the factoring algorithm, there are certain parameter regimes where this qubit-count reduction may be useful. 

    Third, for the specific case when $x$ is odd we use the NON-RES-DIV-clodd algorithm, described in Section \ref{prelim:modNonResDiv} and Appendix \ref{app:non_res_div_odd_divisor}. This algorithm has the minimum qubit requirement of the three and the gate-count is nearly the same as NON-RES-DIV. As in the previous cases, $N\mod x$ gets computed on specified qubits and register storing $x$ remains unchanged. It is possible to implement it with $O(1)$ ancilla qubits (Table \ref{tab:nonRestore}).

    \item \emph{$U_J$:} Given two integers $x$ and $y$, this unitary computes the approximate Jacobi symbol $j_y(x)$. We have discussed about one implementation of $U_J$ in Section \ref{subsec:CFS26}. 
\end{itemize}

\begin{figure}[h]
    \centering
    \hspace{2cm}
    \Qcircuit @C=1em @R=1em{
    \lstick{\ket{0}_{u_{m-1}}} &\qw &\qw &\multigate{9}{U_{mod}} &\qw &\qw &\multigate{10}{U_J} &\qw &\qw     \\
    \lstick{\vdots} & & &\ghost{U_{mod}} &\vdots & &\ghost{U_J} &\vdots &   \\
    \lstick{\ket{0}_{u_0}} &\qw &\qw &\ghost{U_{mod}} &\qw &\qw &\ghost{U_J} &\qw &\qw     \\
    \lstick{\ket{x_{m-1}}_{v_{m-1}}} &\qw &\qw &\ghost{U_{mod}} &\qw &\qw &\ghost{U_J} &\qw &\qw    \\
    \lstick{\vdots} & & &\ghost{U_{mod}} &\vdots & &\ghost{U_J} &\vdots &     \\
    \lstick{\ket{x_1 }_{v_1}} &\ctrl{5} &\qw &\ghost{U_{mod}} &\qw &\qw &\ghost{U_J} &\qw &\qw    \\
    \lstick{\ket{x_0 }_{v_0 }} &\qw &\qw &\ghost{U_{mod}} &\qw &\qw &\ghost{U_J} &\qw &\qw    \\
    \lstick{\ket{0}_{a_{k-1}}} &\qw &\qw &\ghost{U_{mod}} &\qw &\qw &\ghost{U_J} &\qw &\qw   \\
    \lstick{\vdots} & & &\ghost{U_{mod}} &\vdots & &\ghost{U_J} &\vdots &     \\
    \lstick{\ket{0}_{a_0}} &\qw &\qw &\ghost{U_{mod}} &\qw &\qw &\ghost{U_J} &\qw &\qw   \\
    \lstick{\ket{0}_r} &\gate{X^c} &\qw &\qw &\qw &\qw &\ghost{U_J} &\qw &\qw
     }
    \caption{ A quantum circuit for implementing JACOBI-SYMBOL-B algorithm, for odd $x$. The qubit $r$ stores approximate Jacobi symbol. Modification to compute the complete Jacobi symbol has been explained in main text. $c=1$ if $N\mod 4\equiv 3$; else it is $0$. $U_{mod}$ is implemented using NON-RES-DIV-clodd algorithm.    }
    \label{fig:jacobi_symbol_B_odd}
\end{figure}
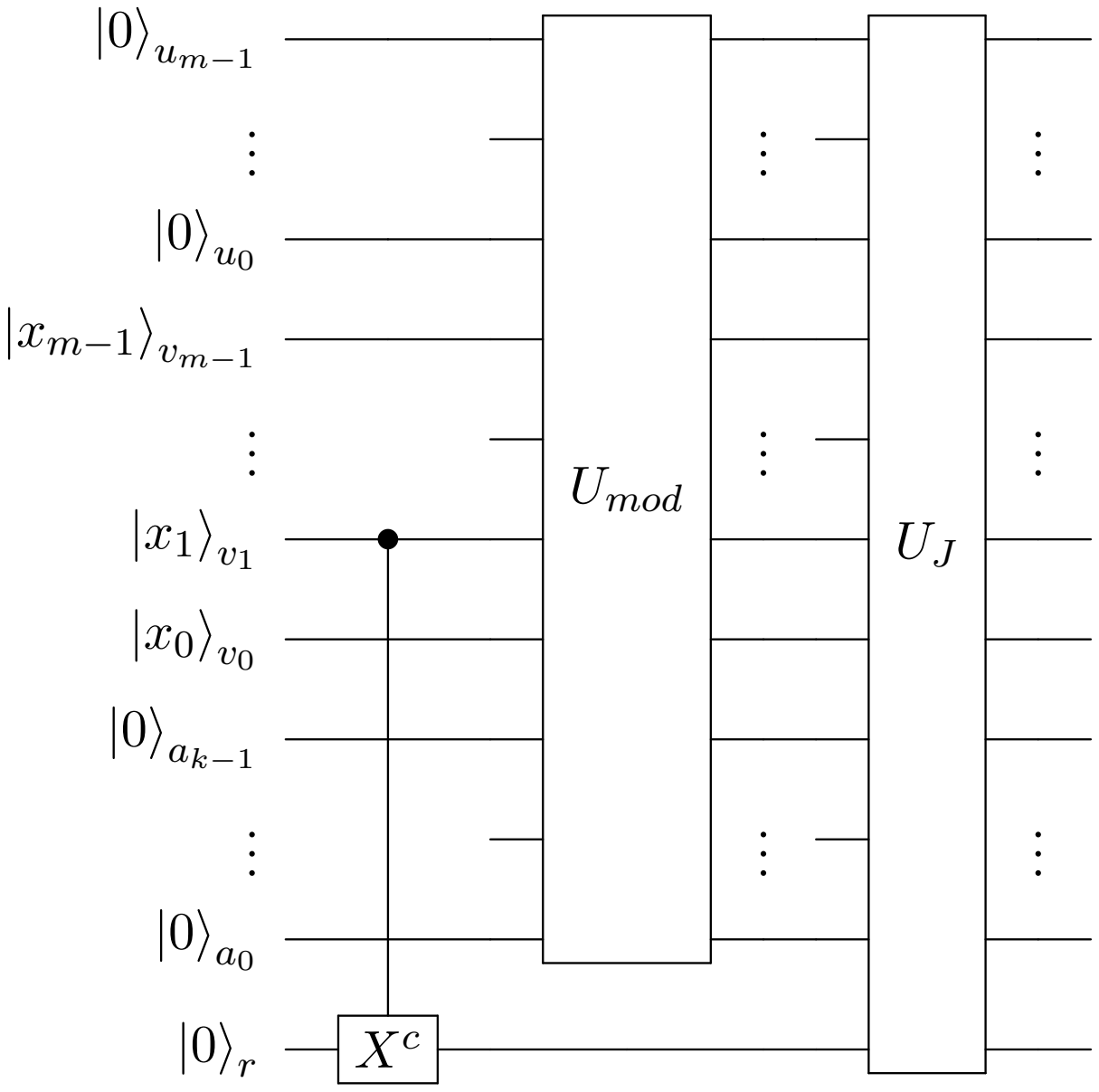

To implement JACOBI-SYMBOL-B (Algorithm \ref{alg:jacobi_div} ) with a quantum circuit, we allocate two $m$-qubit registers - $u = (u_{m-1},\ldots,u_0)$ and $v = (v_{m-1},\ldots,v_0)$. We store the $m$-bit integer $x = (x_{m-1},\ldots,x_0)$ in register $v$. Register $u$, initialized to $\ket{0}^{\otimes m}$ state, is meant to store $N\mod x$. A qubit $r$, initialized in state $\ket{0}$, is assigned to store the approximate Jacobi symbol. As explained in the previous section, for our purpose we need to compute $j_x(N)$, that is equal to $\legendre{x}{N}$ only when $\gcd(x,N)=1$. So, one qubit suffices for us.

For our factoring algorithm we need to compute the Jacobi symbol of two odd integers, that is, the input $x$ is odd. So we skip implementing steps 2-7 of Algorithm \ref{alg:jacobi_div}. Unitary $U_{mod}$, for the modular reduction in step 11, is implemented with NON-RES-DIV-clodd algorithm. After applying $U_{mod}$ the remainder $N\mod x$ is stored in $u$ register.  

The complete circuit, $\widetilde{\mathcal{C}_J }$, that implements JACOBI-SYMBOL-B algorithm in order to compute $j_x(N)$ when \textbf{$x$ is odd}, can be described as follows. For completeness, in Appendix \ref{app:jacobi_B_general} we have described a quantum circuit implementing JACOBI-SYMBOL-B algorithm for general $x$.
\begin{enumerate}
    \item If $N\mod 4\equiv 3$ then apply $\CNOT_{x_1;r}$. 

    \item Apply $U_{mod}$ on register $u$ and $v$, where the latter stores $x$. Use amount of extra ancilla qubits. 

    \item Apply $U_J$ on registers $u$, $v$, qubit $r$, and required amount of additional qubits (including the ancilla from the previous steps).
\end{enumerate}
$N\mod 4$ is known classically. So the first CNOT is applied to flip the state of qubit $r$, conditioned on this value. Then $U_{mod}$ is applied on register $v$, storing $x$, register $u$ and few other ancilla qubits, initialized to $\ket{0}$ state. So at step 2, $N\mod x$ gets computed in the register $u$. State of register $v$ remains unchanged. Finally, at step 3  $U_J$ is applied to compute $j_x(N\mod x)$. An illustration of the complete circuit, $\widetilde{\mathcal{C}_J}$  has been given in Figure \ref{fig:jacobi_symbol_B_odd}.

Hence, the resource estimates for circuit $\widetilde{\mathcal{C}_J}$ is approximately the sum of the estimates for $\mathcal{C}_J$ (from Section \ref{subsec:CFS26}, but applied for $m$-bit integers) and a circuit for NON-RES-DIV-clodd algorithm (see Section \ref{prelim:modNonResDiv} and Appendix \ref{app:non_res_div_odd_divisor}) when the bit-lengths of the dividend and divisor are $n$ and $m$, respectively.

\subsubsection*{Clifford+Toffoli implementation}

In this case, we prefer those constructions that optimize Toffoli-count. Specifically, we consider NON-RES-DIV-clodd circuit-1. $N_{I,m}$ is the number of iterations of steps 2-17 of Algorithm \ref{alg:jacobi_CFS26}, when working with $m$-bit integers. As discussed in Section \ref{subsec:CFS26}, we have $N_{I,m}\leq 2m$.

\underline{\emph{Toffoli-count:}} From Equation \ref{eqn:tof_nrd_clodd_I} and Equation \ref{eqn:tof_CFS26_compress}, we obtain the following Toffoli-count.
\begin{eqnarray}
    \tcount^{of}\left( \widetilde{\mathcal{C}_J} \right) &\leq& \tcount^{of}(NRes_1^{clodd})+\tcount^{of}(\mathcal{C}_J)   \nonumber   \\
    &\leq& 2nm + 8mN_{I,m} + 3n+3m+5\left\lfloor\frac{N_{I,m} }{3}\right\rfloor+5    \label{eqn:tof_CFS26_div_clodd}
\end{eqnarray}

\underline{\emph{CNOT-count:}} From Equation \ref{eqn:cnot_tof_nrd_clodd} and Equation \ref{eqn:cnot_tof_CFS26_compress}, the CNOT-count is as follows.
\begin{eqnarray}
    \n_{Tof}\left( \widetilde{\mathcal{C}_J} \right) &\leq& \n_{Tof}(NRes_1^{clodd})+\n_{Tof}(\mathcal{C}_J)   \nonumber\\
    &\leq& 8nm+(16m-13)N_{I,m}+13n+m+6\left\lfloor\frac{N_{I,m} }{3}\right\rfloor-3   \label{eqn:cnot_tof_CFS26_div_clodd}
\end{eqnarray} 

\underline{\emph{Qubit-count:}} To implement NON-RES-DIV-clodd we require $(2m+5)$ qubits, out of which $m$-qubits are for each of register $u$ and $v$; and 5 are ancilla qubits that are reset to their initial states. For implementing $U_J$ we require the $u$, $v$ registers, qubit $r$, 2 ancilla qubits and $5\left\lfloor\frac{N_{I,m} }{3}\right\rfloor+2(N_{I,m} \%3)$ garbage qubits. Clearly, the garbage and ancilla qubit requirement of $U_J$ is much higher than $U_{mod}$. So, total number of qubits required is
\begin{eqnarray}
  \q_{Tof}(\widetilde{\mathcal{C}_J}) \leq  2m+1+5\left\lfloor\frac{N_{I,m} }{3}\right\rfloor+2(N_{I,m}\%3).   \label{eqn:qubit_tof_CFS26_div_clodd}
\end{eqnarray}

\subsubsection*{Clifford+T implementation}

In this case, we prefer those constructions that optimize T-count. Specifically, we consider NON-RES-DIV-clodd circuit-3.

\underline{\emph{T-count:}} From Equation \ref{eqn:t_nrd_clodd_III} and Equation \ref{eqn:t_CFS26_compress}, we obtain the following T-count.
\begin{eqnarray}
    \tcount\left( \widetilde{\mathcal{C}_J} \right) &\leq& \tcount(NRes_3^{clodd})+\tcount(\mathcal{C}_J)  \nonumber\\
    &\leq& 4nm+N_{I,m}(23m+8)+4n+11m+20\left\lfloor\frac{N_{I,m} }{3}\right\rfloor +22  \label{eqn:t_CFS26_div_clodd}
\end{eqnarray}

\underline{\emph{CNOT-count:}} From Equation \ref{eqn:cnot_t_nrd_clodd_III} and Equation \ref{eqn:cnot_t_CFS26_compress}, the CNOT-count is as follows.
\begin{eqnarray}
    \n_{T}\left( \widetilde{\mathcal{C}_J} \right) &\leq& \n_{T}(NRes_3^{clodd})+\n_{T}(\mathcal{C}_J) \nonumber\\
    &\leq& 19nm+(41m-13)N_{I,m}+25n+16m+46\left\lfloor\frac{N_{I,m} }{3}\right\rfloor+25 \label{eqn:cnot_t_CFS26_div_clodd}
\end{eqnarray}

\underline{\emph{Qubit-count:}} NON-RES-DIV-clodd circuit-3 require $3m+7$ qubits, out of which $m+7$ are ancilla qubits, $2m$ qubits are for the two registers - $u$ and $v$. For a Clifford+T implementation of $\mathcal{C}_J$, in addition to the $5\left\lfloor\frac{N_{I,m} }{3}\right\rfloor-2(N_{I,m}\%3)$ garbage qubits, we require $m+2$ ancilla qubits. Again, the garbage and ancilla qubit requirement of $U_{mod}$ dominates. So, the total number of qubits required is
\begin{eqnarray}
    \q_T(\widetilde{\mathcal{C}_J}) \leq 3m+1+5\left\lfloor\frac{N_{I,m} }{3}\right\rfloor+2(N_{I,m}\%3).   \label{eqn:qubit_t_CFS26_div_clodd}
\end{eqnarray}

\section{Quantum factoring algorithm to find the square-free part }
\label{sec:factor_alg}

\begin{algorithm}
    \scriptsize
    \caption{FACTORING WITH JACOBI SYMBOL }
    \label{alg:factor_jacobi}

    \KwIn{ (i) Positive integer $N = A^2B$ such that $2^{n-1}\leq N<2^n$; (ii) A bound $B_{\max}\leq N$ such that $B\in [2,B_{max}]$ is square-free; (iii) $0<\epsilon\leq 1$ .   }

    \KwOut{ $B$ or a prime divisor $p$ of $N$, with probability $\Omega(1)$ .  }

    \If{$N$ has any prime divisor $\leq n^c$ }
    {\textbf{return} that prime \;   
    }

    Initialize $\mathcal{S}_{\epsilon}$ as an empty list  \;

    \eIf{$\epsilon==1$}
    {
        $N_{\epsilon} = 1$  \;
    }
    {
        $N_{\epsilon} = \left\lceil\frac{1}{\epsilon}\right\rceil+1$
    }

    \For{ $i=0,\ldots, N_{\epsilon}-1:$ }
    {
        $m\leftarrow \lceil (1+\epsilon)\log_2 B_{max}\rceil+1$; $\qquad S\leftarrow S(m,n)$; $\qquad M\leftarrow 2^{m-1}$     \;

        Initialize: $\frac{1}{\sqrt{M}} \sum_{x=0}^{M-1} \left(\ket{x}\otimes\ket{1}\right)_v\left(\ket{0}^{\otimes S}\right)_a\ket{0}_r  $   \;

        Compute $j_N(2x+1)$ in superposition to yield a state proportional to $ \sum_{x=0}^{M-1 } j_N(2x+1) \left(\ket{x}\otimes\ket{1}\right)_v\left(\ket{0}^{\otimes S}\right)_a\ket{0}_r $   \;

        Apply QFT $\mod M $ to first $m-1$ qubits of register $v$   \;
        
        Measure the first $m-1$ qubits of register $v$ to obtain an integer $y_i\in [0,M-1]$ \;

        $\mathcal{S}_{\epsilon}.\text{append}(y_i)$      \;
    }
    
    $B\leftarrow$ CLASSICAL POST-PROCESSING($\mathcal{S}_{\epsilon}$, $M$, $B_{max}$ ) \;
    
    \textbf{return} $B$. 
    
\end{algorithm}

\begin{algorithm}
    \scriptsize
    \caption{CLASSICAL POST-PROCESSING }
    \label{alg:post_process}

    \KwIn{(i)  $\mathcal{S}$; (ii) $M$;  (iii) $B_{max}$ .  }

    \KwOut{ $B$ }

    $N_{s}\leftarrow |\mathcal{S}|$; $\qquad\{ y_0,\dots,y_{ N_s-1 } \}\leftarrow$ Integers in $\mathcal{S}$  \;

    \eIf{$N_s==1$ }
    {
         Use the continued fraction expansion of $\frac{y_0}{M }$ \cite{1999_S} to find positive integers $X_0$ and $X_2$ such that $X_2\leq B_{max}$ and $\left| \frac{y_0}{M } -\frac{X_0}{X_2}  \right|$ is minimal \;

         \textbf{Return} $X_2$  \;
    }
    {
        Construct  a lattice $\mathcal{L}$ with basis   
        $\begin{bmatrix}
            1 & y_0 & y_1 &\ldots &y_{N_s-1}   \\
            0 & M & 0 &\ldots & 0   \\
            0 & 0 & M & \ldots & 0  \\
            \vdots & \vdots & \vdots &\ddots & \vdots \\
            0 & 0 & 0 &\ldots & M
        \end{bmatrix}            
        $  \;

        Use LLL basis reduction algorithm with parameter $3/4$ on $\mathcal{L}$. Let its first reduced vector be $v = (d,z_0,\ldots,z_{N_s-1})$ \;

        \eIf{$d==0$}
        {
            \textbf{Return} failure \;
        }
        {
            \For{ $i=0,\ldots,N_s-1$: }
            {
                $a_i = \frac{dy_i-z_i }{M} $  \;
            }

            \textbf{Return} $B = \frac{ |d| }{ \gcd ( |d|, |a_0|,\ldots, |a_{N_s-1}| ) }$   \;
        }
        
    }
    
\end{algorithm}

In this section we describe a quantum algorithm that returns the square-free part of a positive integer. We follow Algorithm 3.1 outlined in \cite{2025_KRVK}, that basically consists of two parts. The first part is quantum where we take a uniform superposition of integers, compute the approximate Jacobi symbol (Definition \ref{defn:j_n_a}) in phase, and then measure to obtain an integer. The second part is a classical post-processing with the measured output.

In the following points we outline some key differences between our algorithm and \cite{2025_KRVK}.
\begin{enumerate}
    \item We have a different algorithm for computing the Jacobi symbol or its approximation, as discussed in Section \ref{sec:jacobi_symbol}.

    \item We take an initial uniform superposition of odd integers only (step 13). So we compute $j_N(x')$ or $\legendre{x'}{N}$, where $x'$ is an odd integer. In \cite{2025_KRVK} the initial superposition is over both odd and even integers. This modification leads to some reduction in the qubit-count and gate-count, while computing the Jacobi symbol. 

    \item In \cite{2025_KRVK}, the authors have followed the continued fraction method of \cite{1999_S} for a classical post-processing involving the result of a single measurement. This implies the quantum circuit is implemented once. In our algorithm we keep the provision of having multiple measurements from several independent runs of the quantum circuit. We recover the square-free part by an LLL lattice reduction based simultaneous Diophantine approximation (SDA), followed by gcd normalization \cite{1982_LLL, 2009_H, 2009_NS, 2010_NV}. In this way we save on the qubit and gate counts, at the cost of an increase in the number of repetitions of the quantum circuit.
\end{enumerate}

The pseudocode of our factoring algorithm is given in Algorithm \ref{alg:factor_jacobi} (FACTORING WITH JACOBI SYMBOL). The input is an $n$-bit integer $N$, whose square-free part $B$ is at most $B_{max}$. The parameter $\epsilon$ determines the number of qubits and measurements, that is, the number of repetitions of the quantum circuit. If $\epsilon=1$ then we use Shor's continued fraction method for post-processing, and hence the number of measurements, $N_{\epsilon}$, is 1. If $\epsilon<1$ then we use SDA for post-processing and $$N_{\epsilon} = \lceil 1/\epsilon\rceil+1$$.       

First we search if $N$ has any prime factor at most $n^c$ (steps 1-3). We return that factor if there exists any. Else, we proceed to the next steps. So, henceforth we assume that every prime divisor of $N$ is at least $n^c$. We allocate an $m$-qubit register $v=(v_{m-1},\ldots,v_0)$ and an additional $S(m,n)$ number of ancilla qubits. We refer to these ancilla qubits as register $a$. Another qubit $r$ is allocated to store the approximate Jacobi symbol. $m$ is determined by $\epsilon$ (step 11). Specifically,
\begin{eqnarray}
    m = \lceil (1+\epsilon)\log_2B_{max} \rceil+1. \end{eqnarray}
The qubits in $a$ are used to compute the (approximate) Jacobi symbol, and so $S(m,n)$ depends on the Jacobi symbol computation algorithm. 

The register $v$ is initialized with a uniform superposition of odd integers. Then we compute the approximate Jacobi symbol in the phase (step 13). That is, we compute the approximate Jacobi symbol in qubit $r$ and apply a $\Z$ gate. Next, the ancilla qubits in register $a$, qubit $r$ are restored to their initial states by implementing the Jacobi symbol computation algorithm in reverse order. The qubit $v_0$ is in state $\ket{1}$. After this, we apply QFT on the first $m-1$ qubits of register $v$, that is, $(v_{m-1},\ldots,v_1)$. These qubits are measured and the resulting integer is stored in a set $\mathcal{S}_{\epsilon}$. This completes one iteration of the quantum part of our algorithm.

Next we apply a classical post-processing procedure, the pseudocode of which is given in Algorithm \ref{alg:post_process} (CLASSICAL POST-PROCESSING). The continued fraction method has been described in \cite{2025_KRVK}. So here we describe the LLL-based SDA procedure. We construct a lattice $\mathcal{L}$ with the following basis.
\begin{eqnarray}
    \mathcal{B}_{\mathcal{L}} = \begin{bmatrix}
            1 & x_0^* & x_1^* &\ldots &x_{N_s-1}^*   \\
            0 & M & 0 &\ldots & 0   \\
            0 & 0 & M & \ldots & 0  \\
            \vdots & \vdots & \vdots &\ddots & \vdots \\
            0 & 0 & 0 &\ldots & M
        \end{bmatrix}   \label{eqn:lat_basis}
\end{eqnarray}
Let $v = (d,z_0,\ldots,z_{N_s-1})$ is the first reduced vector returned by applying an LLL basis reduction algorithm with parameter 3/4. Here $N_s$ is the number of measurements. If $d=0$ the algorithm fails. Else, we return
\begin{eqnarray}
    B = \frac{ |d| }{ \gcd ( |d|, |a_0|,\ldots, |a_{N_s-1}| ) },
    \label{eqn:B_sda}
\end{eqnarray}
where $a_i = \frac{dy_i-z_i }{M} $, $y_i$ is the $i^{th}$ measurement outcome and $M = 2^{m-1}$. This classical post-processing part has polynomial time and space complexity \cite{1982_LLL, 2009_H, 2009_NS, 2010_NV}.

\subsection{Correctness of the factoring algorithm}
\label{subsec:correctness}

In this section we prove our main theorem that establishes the correctness of Algorithm \ref{alg:factor_jacobi}. Before that, we prove the following essential lemmas.

If the algorithm does not terminate at step 3, then we can assume that $N$ is odd and each prime divisor of $N$ is at least $n^c$. So in step 12 we take a superposition of odd integers. If $\gcd(2x+1, N)>1$ then $\legendre{2x+1}{N}=0 \neq j_N(2x+1)$. If $\gcd(2x+1,N)=1$ then $\legendre{2x+1}{N}=j_N(2x+1)$. In this case, $\legendre{2x+1}{N}=\legendre{2x+1}{A}^2\legendre{2x+1}{B}=\legendre{2x+1}{B}$ if and only if $\legendre{2x+1}{A}\in\{-1,1\}$, that is $\gcd(2x+1,A)=1$. So $j_N(2x+1)=\legendre{2x+1}{B}$ if $\gcd(2x+1,N) = \gcd(2x+1,A) = 1$. The following lemma implies that this happens with high probability and so we incur a small error by preparing the (unnomalized) state $\ket{\psi_2}$, instead of $\ket{\psi_1}$, where these two states are defined below.   

\begin{lemma}
Define the following unnormalized states, assuming $M\geq B^{1+\epsilon}>n^{c(1+\epsilon)}$, for $c>1$ .
\begin{eqnarray}
    \ket{\psi_1} = \sum_{x=0}^{M-1}\legendre{2x+1}{B}\ket{x};\qquad \ket{\psi_2} = \sum_{x=0}^{M-1}j_N(2x+1)\ket{x}
    \nonumber
\end{eqnarray}
Let each prime divisor of $N$ is greater than $n^c$.
Then the trace distance between the corresponding normalized states is $o(1)$. Moreover, we have $\|\ket{\psi_1}\|_2^2 $ is in $\frac{M\varphi(B)}{B}\left( 1+O(B/M) \right)$.
    \label{lem:replace_phase}
\end{lemma}
The proof of this lemma can be found in Appendix \ref{app:proof}. At step 14 of Algorithm \ref{alg:factor_jacobi} we apply a QFT, followed by a measurement. A measurement outcome $y_k$ such that there exists an integer $k\in\intg_B^{*}$ with $\gcd(k,B)=1$ and $\left|\frac{y_k}{M}-\frac{k}{B}\right|\leq\frac{1}{2M}$, is referred to as a \emph{nearest co-prime peak}. With the following two lemmas we bound the probability of obtaining such an outcome.  
 Let $c_j$ be the coefficients in the Fourier expansion of $\legendre{2z+1}{B}$, as defined in the statement of Lemma \ref{lem:odd_jacobi_fourier} and Equation \ref{eqn:ck}.

\begin{lemma}

Let $B$ be a square-free odd integer, integer $y\in [0,M-1]$ and integer $M>B$. Define:
\begin{eqnarray}
    S(y) = \sum_{x=0}^{M-1} \sum_{j=0}^{B-1} c_j e^{i2\pi x(j/B-y/M)}.  \nonumber
\end{eqnarray}
For every $k\in [0,B-1]$, let $y_k = \text{round}\left(\frac{Mk}{B} \right)$ such that $\left| \frac{y_k}{M}-\frac{k}{B} \right|\leq\frac{1}{2M}$. Then if $\gcd(k,B)=1$ we have,
\begin{eqnarray}
    \frac{2M}{\pi\sqrt{B}} - C\sqrt{B}\log(2B)\leq |S(y_k)| \leq\frac{M}{\sqrt{B}} + C\sqrt{B}\log(2B),   \nonumber
\end{eqnarray}
where $C$ is a constant and is equal to 2 for $B\geq 3$.

    \label{lem:odd_fourier}
\end{lemma}

\begin{lemma}
Let $M$, $B$, $B_{max}, N_s$ and $\epsilon$ be as described in Algorithm \ref{alg:factor_jacobi}. Assume any prime divisor of $B$ is greater than $n^c$, where $c$ is a constant. For each $k\in\intg_B^*$ such that $\gcd(k,B)=1$, suppose $y_k$ is an integer with $\left| \frac{y_k}{M}-\frac{k}{B} \right|\leq\frac{1}{2M}$. Let $E'$ be an event where we sample some integer, denoted by variable $Y$, such that,
\begin{eqnarray}
   \frac{4/\pi^2-o(1)}{\varphi(B)} \leq \Pr[Y=y_k] \leq \frac{1+o(1)}{\varphi(B)}.
   \nonumber
\end{eqnarray}
Let $E$ be the event that $Y = y_k$ for some $k\in\intg_B^*$ with $\gcd(k,B)=1$.

Let $|d| \leq RB_{max}$ be an integer such that $B\nmid d$, $\tau = RB_{max}/M$, where $R = 2^{N_s/2}\sqrt{1+N_s/4}$. Then,
\begin{eqnarray}
    \Pr\left[ \left\|\frac{dy_k}{M}\leq\tau\right\| | E \right] \leq B_{max}^{-\epsilon+o(1) },
    \nonumber
\end{eqnarray}
where $\|.\|$ means the distance from the nearest integer.

    \label{lem:false_denominator}
\end{lemma}

The proofs of the above two lemmas have been provided in Appendix \ref{app:proof}. The second probability in Lemma \ref{lem:false_denominator} is required in order to successfully recover $B$ with the SDA post-processing method in Algorithm \ref{alg:post_process}. Finally, we are in a position to prove the following correctness theorem.

\begin{theorem}

Let $N$ be an $n$-bit integer such that $N = A^2B$, where $A, B>1$ are distinct integers and $B$ is square-free. Let $0<\epsilon\leq 1$, $B\leq B_{max}\leq N$ and $m = \lceil (1+\epsilon)\log_2 B_{max}\rceil+1$. Suppose there exists a quantum circuit that implements the operation
\begin{eqnarray}
    \ket{x}\ket{1}\ket{0}^{S(m,n)+1} \mapsto j_N(2x+1)\ket{x}\ket{1}\ket{0}^{S(m,n)+1}
\end{eqnarray}
using $S(m,n)$ ancilla qubits with $G(m,n)$ gates and $D(m,n)$ depth, for any integer $0\leq x<2^{m-1}$. 

Then, there exists a quantum algroithm, that given as input $N$, $B_{max}$ and $\epsilon$, outputs either $B$ or a prime dividing $N$, with probability $\Omega(1)$. In each run quantum circuit uses $m+S(m,n)+1$ qubits, at most $G(m,n)+G_{QFT}(m-1)+m$ gates and has depth at most $1+D(m,n)+D_{QFT}(m-1)$. Here $G_{QFT}(m-1)$ and $D_{QFT}(m-1)$ are the gate-count and depth of an $(m-1)$-qubit QFT circuit. Any classical pre or post-processing has polynomial space and time complexity.

    \label{thm:correct}
\end{theorem}

\begin{proof}
    Consider Algorithm \ref{alg:factor_jacobi}. Due to the pre-processing steps 1-3, we can assume that $N$ is odd and all its prime divisors are greater than $n^c$, for a fixed $c>1$. Also, fix an $\epsilon>0$. After step 13, we have the following unnormalized state
    \begin{eqnarray}
        \ket{\psi_2} = \sum_{x=0}^{M-1} j_N(2x+1)\ket{x}    \nonumber
    \end{eqnarray}
on the first $m-1$ qubits of register $v$. Here, $M=2^{m-1}$. The other qubits are reset to their initial states. They do not take part in any computation in the following steps. So, we ignore these qubits henceforth. Using Lemma \ref{lem:replace_phase} we can change $\ket{\psi_2}$ to the following unnormalized state
\begin{eqnarray}
    \ket{\psi_1} = \sum_{x=0}^{M-1} \legendre{2x+1}{B} \ket{x},     \nonumber
\end{eqnarray}
incurring a trace distance loss of
\begin{eqnarray}
    \eta \in o(1). 
    \label{eqn:prob_state}
\end{eqnarray}    
Also, from the stated lemma we obtain the square of normalizing factor for $\ket{\psi_1}$ as
\begin{eqnarray}
    Z = \|\ket{\psi_1}\|_2^2 = \frac{M\varphi(B)}{B}\left( 1+O(B/M) \right).    
    \label{eqn:correct_Z}
\end{eqnarray}
After the QFT at step 14 of Algorithm \ref{alg:factor_jacobi}, we obtain the following state.
\begin{eqnarray}
    \frac{1}{\sqrt{MZ}} \sum_{y=0}^{M-1} \left( \sum_{x=0}^{M-1} \legendre{2x+1}{B} e^{-i2\pi xy/M} \right)\ket{y}  \nonumber
\end{eqnarray}
So, the unnormalized QFT amplitude at $y$ is
\begin{eqnarray}
    S(y) =  \sum_{x=0}^{M-1} \legendre{2x+1}{B} e^{-i2\pi xy/M}. \nonumber
\end{eqnarray}
Using Lemma \ref{lem:odd_jacobi_fourier} we obtain
\begin{eqnarray}
    S(y) &=& \sum_{x=0}^{M-1}\sum_{j=0}^{B-1}c_je^{i2\pi x(j/B-y/M)}.   \nonumber
\end{eqnarray}
For each $k\in \intg_B^*$ such that $\gcd(k,B)=1$, let $y_k = \text{round}\left(\frac{Mk}{B}\right)$ such that $\left|\frac{y_k}{M}-\frac{k}{B}\right|\leq \frac{1}{2M}$. Let us denote the measurement outcome at step 15 of Algorithm \ref{alg:factor_jacobi} by the variable $Y$. Then the probability of obtaining such $y_k$ after measurement is
\begin{eqnarray}
    \Pr[Y = y_k] = \frac{ |S(y_k)|^2 }{MZ}. \nonumber
\end{eqnarray}
A measurement outcome $y_k$ such that there exists a co-prime integer $k\in\intg_B^*$ ($\gcd(k,B)=1$) and $\left|\frac{y_k}{M}-\frac{k}{B}\right|\leq \frac{1}{2M}$, is referred to as a nearest co-prime peak.
Using Lemma \ref{lem:odd_fourier} and Equation \ref{eqn:correct_Z}, we have
\begin{eqnarray}
    \frac{4/\pi^2-o(1)}{\varphi(B)} \leq \Pr[Y=y_k]\leq \frac{1+o(1)}{\varphi(B)},   
    \label{eqn:Pr_y_k}
\end{eqnarray}
A measurement yielding a nearest co-prime peak is referred to as a \emph{good measurement}. The above probability bounds the probability of a good measurement, given a co-prime integer $k\in\intg_B^*$. Let $E_i$ be the event that the $i^{th}$ measurement is good, that is, $Y = y_k$, for some $k\in\intg_B^*$ with $\gcd(k,B)=1$. This implies that 
\begin{eqnarray}
    \Pr[E_i]=\sum_{ \substack{k\in\intg_B^* \\ \gcd(k,B=1) } } \Pr[Y=y_k] \geq 4/\pi^2-o(1).    \nonumber
\end{eqnarray}    
Let $E_{good} = \cap_{i=0}^{N_s-1}$ be the event that each of the $N_s$ measurements is a good one. Then,
\begin{eqnarray}
    \Pr[E_{good}] \geq \left( 4/\pi^2-o(1) \right)^{N_s}.
    \label{eqn:prob_good_ms}
\end{eqnarray}

For a single measurement, where $N_s=1$, we use Shor's continue fraction expansion \cite{1999_S} for classical post-processing (Algorithm \ref{alg:post_process}) and the correctness of the algorithm simply follows from \cite{2025_KRVK}. So henceforth we focus on the case when there are multiple measurements, that is, $N_s>1$.

Now we argue that given we have all good measurements $(y_0,\ldots,y_{N_s-1})$, our LLL-based simultaneous Diophantine Approximation (SDA) algorithm (Algorithm \ref{alg:post_process}) is able to recover $B$ with constant probability. Suppose $\left(\frac{k_0}{B},\ldots,\frac{k_{N_s-1}}{B}  \right)$ are fractions such that for $i=0,\ldots,N_s-1$, $k_i\in\intg_B^*$, $\gcd(k_i,B)=1$ and $\left|\frac{y_i}{M}-\frac{k_i}{B}  \right|\leq\frac{1}{2M}$. In Algorithm \ref{alg:post_process} we find integers $d, a_0,\ldots,a_{N_s-1}$ such that $\left|\frac{dy_i}{M}-a_i \right| $ is small enough. In this case if $d=B$ we have $a_i=k_i$. If $d=bB$, where $b>1$ is an integer, then we can take $a_i=bk_i$. In both these cases, we can recover $B$ as shown in step 14 of Algorithm \ref{alg:post_process}. 

In our case, $d$ is the first co-ordinate of the returned vector in step 7 of Algorithm \ref{alg:post_process}. So, the \emph{good candidate denominators} where we can recover $B$ are (i) $d=B$; and (ii) $B|d$. The cases where we cannot recover $B$ are (i) $d=0$; and (ii) $B\nmid d$ but $\frac{dy_i}{M}$ is close enough to some integer. These are \emph{bad candidate denominators}. In the following arguments we show that the probability of getting a good candidate denominator, given we have all good measurements ($E_{good}$) is very high. 

Multiplying by $MB$, we have $|By_i-Mk_i|\leq B/2$. The lattice $\mathcal{L}$ contains the vector $\vect{v_B} = (B, By_0-Mk_0,\ldots,By_{N_s-1}-Mk_{N_s-1} )$ with
\begin{eqnarray}
    \|\vect{v_B}\|_2 = \sqrt{ B^2 + \sum_{i=0}^{N_s-1} (By_i -Mk_i  )^2 }\leq \sqrt{B^2+N_s(B/2)^2 } = B\sqrt{1+N_s/4}.
    \nonumber
\end{eqnarray}
After running the LLL basis reduction algorithm with parameter 3/4, let the returned non-zero vector be $\vect{w} = (d, dy_0-Ma_0,\ldots,dy_{N_s-1}-Ma_{N_s-1} )$. Let $\lambda_1(\mathcal{L})$ be the length of the shortest vector of $\mathcal{L}$. Since $\mathcal{L}$ has dimension $N_s+1$, so we are guaranteed by the LLL algorithm \cite{1982_LLL, 2009_H, 2009_NS, 2010_NV} that,
\begin{eqnarray}
    \|\vect{w}\|_2\leq 2^{N_s/2}\lambda_1(\mathcal{L}) \leq 2^{N_s/2} \|\vect{v_B}\|_2\leq 2^{N_s/2} B\sqrt{1+N_s/4}.   \nonumber
\end{eqnarray}
Let $R = 2^{N_s/2}\sqrt{1+N_s/4}$. So, 
\begin{eqnarray}
\|\vect{w}\|_2\leq RB,  \label{eqn:w_norm_ub}
\end{eqnarray}
implying $|d|\leq RB$ and $|dy_i-Ma_i|\leq RB$, for each $i=0,\ldots,N_s-1$.

If $d=0$, then every remaining co-ordinate of $\vect{w}$ is a multiple of $M$. Since $\vect{w}\neq\vect{0}$, so
\begin{eqnarray}
    \|\vect{w}\|_2\geq M.   \nonumber
\end{eqnarray}
But, for sufficiently large $B_{max}$ we have $M/B_{max}\rightarrow\infty$ and so $M>RB_{max}>RB$, contradicting Equation \ref{eqn:w_norm_ub}. Thus we conclude $d\neq 0$. That is,
\begin{eqnarray}
    \Pr[d=0|E_{good}] = 0.   \label{eqn:prob_d_0}
\end{eqnarray}

Next, we prove that with high probability $B|d$. Since  $|dy_i-Ma_i|\leq RB\leq RB_{max}$ we have
\begin{eqnarray}
    \left\| \frac{dy_i }{M} \right\|\leq \frac{RB_{max}}{M}:=\tau,   \nonumber
\end{eqnarray}
where $\|.\|$ is the distance to the nearest integer. From Lemma \ref{lem:false_denominator}, we obtain that the probability of a particular $d$ being a bad candidate denominator for a given $y_i$ is at most $B_{max}^{-\epsilon+o(1)}$. Since all measurements are independent, so conditioned on $E_{good}$, the probability of $d$ being a bad candidate denominator for each $y_i$, for $i = 0,\ldots,N_s-1$, is at most
\begin{eqnarray}
    B_{max}^{-\epsilon N_s+o(1)}.   \nonumber
\end{eqnarray}
There are at most $RB_{max}$ values for $|d|$, and by a union bound the probability of obtaining a bad candidate denominator, conditioned on $E_{good}$, is at most
\begin{eqnarray}
    B_{max}^{1-\epsilon N_s+o(1)} \in o(1). \qquad [\because \epsilon N_s > 1\text{ by Algorithm \ref{alg:factor_jacobi}}]  
    \label{eqn:prob_bad_deno}
\end{eqnarray}
Thus with probability at least $1-o(1)$ the LLL output satisfies $d=bB$, for some non-zero integer $b$. Since $|d|\leq RB$ so $|b|\leq R $. Except the first, for each co-ordinate of the returned vector,
\begin{eqnarray}
    dy_i-Ma_i = b(By_i - Mk_i)+M(bk_i-a_i). \nonumber
\end{eqnarray}
Therefore,
\begin{eqnarray}
    M|bk_i-a_i| \leq |dy_i-Ma_i|+|b||By_i-Mk_i|\leq RB+\frac{RB}{2}=\frac{3RB}{2}.  \nonumber
\end{eqnarray}
For sufficiently large $B_{max}$, $M>\frac{3}{2}RB_{max}>\frac{3}{2}RB$. Since $bk_i-a_i$ is an integer, it must be 0. So,
\begin{eqnarray}
    a_i = bk_i\qquad \text{for every } i.   \nonumber
\end{eqnarray}
Finally, $\gcd(|d|,|pa_0|,\ldots,|a_{N_s-1}|) = |b|\gcd(B,k_0,\ldots,k_{N_s-1}) = |b|$. This implies that step 14 outputs $B$.

Combining the probability of good measurement (Equation \ref{eqn:prob_good_ms}), probability of getting a bad candidate denominator (Equation \ref{eqn:prob_bad_deno}) and the actual state error (Equation \ref{eqn:prob_state}), we obtain that the probability of success of our algorithm is at least

\begin{eqnarray}
\left( \frac{4}{\pi^2}-o(1) \right)^{N_s} - B_{max}^{1-\epsilon N_s+o(1)} - N_s \eta  \in \Omega(1) , \nonumber
\end{eqnarray}
where $\eta$ is the trace distance between the states (Equation \ref{eqn:prob_state}). For the given parameters in Algorithm \ref{alg:factor_jacobi} the probability of success is at least $\Omega(1)$. 

Finally, we give the gate and qubit complexity of Algorithm \ref{alg:factor_jacobi}. The qubit-count is evident from step 12. We require $m$ qubits for register $v$, $S(m,n)$ ancilla qubits and 1 qubit to store the approximate Jacobi symbol. So, the total qubit requirement is $1+m+S(m,n)$. We require $m-1$ H gates acting in parallel to prepare the initial superposition at step 12. Step 13 is implemented with gate-count $G(m,n)$ and depth $D(m,n)$. The QFT at step 14 is on $m-1$ qubits and requires $G_{QFT}(m-1)$ gates with depth $D_{QFT}(m-1)$. Hence we require at most $m+G(m,n)+G_{QFT}(m-1)$ gates , with depth $1+D(m,n)+D_{QFT}(m-1)$ in order to implement Algorithm \ref{alg:factor_jacobi}.

Hence, the theorem is proved.
\end{proof}

\subsection{A quantum circuit for the factoring algorithm} 

A circuit implementing one iteration of the quantum part (steps 11-16) of Algorithm \ref{alg:factor_jacobi} can be described as follows.
\begin{enumerate}
    \item Apply $\had^{\otimes (m-1) }_{(v_{m-1},\ldots,v_1)}\X_{(v_0)}$ to register $v$.

    \item Apply circuit $\widetilde{C_J}$ on registers $v$, $a$ and qubit $r$. 

    \item Apply $\Z_{(r)}$.

    \item Apply circuit $\widetilde{C_J}^{\dagger}$ on registers $v$, $a$ and qubit $r$.

    \item Apply QFT on qubits $(v_{m-1},\ldots,v_1)$ of register $v$.

    \item Measure qubits $(v_{m-1},\ldots,v_1)$ of register $v$. 
\end{enumerate}

For implementing step 5, we can use either an approximate QFT \cite{2020_NSM, 2025_PA} or the semi-classical QFT \cite{1996_GN, 2014_G}. We prefer the latter since it gives lower T-count \cite{2014_G}.  In the following paragraphs we give the resource estimates for implementing the above circuit once, that is one iteration of steps 10-17 of Algorithm \ref{alg:factor_jacobi}.

\subsubsection*{Clifford+Toffoli implementation}

In this case, we prefer those constructions that optimize Toffoli-count. A semi-classical QFT of $k$-qubits uses $k$ rotation gates that are controlled on a classical qubit-readout \cite{2014_G}. Following are some possible scenarios for having a Clifford+Toffoli implementation of the rotation gates.

First, we can use the Repeat-Until-Success (RUS) construction on \cite{2024_HL}. The expected Toffoli-count and ancilla-count of each rotation gate is at most $4\left\lceil\log\frac{1}{\epsilon}\right\rceil$ and $2\left\lceil\log\frac{1}{\epsilon}\right\rceil$, respectively. We assume that the CNOT-count of each rotation gate is $O\left(\log\frac{1}{\epsilon}\right)$. If the total error probability or desired precision of semi-classical QFT is $p_0$, then using the error analysis in \cite{2014_G}, we obtain a Toffoli-count, CNOT-count and ancilla-count of at most $2k\left\lceil\log\frac{4k}{p_0}\right\rceil$, $O\left(k\left\lceil\log\frac{4k}{p_0}\right\rceil\right)$ and $k\left\lceil\log\frac{4k}{p_0}\right\rceil$, respectively. 

Since the RUS construction uses a lot of ancilla, so as a second option, we can use Toffoli-count-optimal synthesis algorithm in \cite{2024_Mtof}. For each rotation gate, we get a Toffoli-count and CNOT-count of $O\left(\log\frac{1}{\epsilon} \right)$. We also require 2 ancilla qubits. So arguing as before, to implement the semi-classical QFT we require $O\left(k\left\lceil\log\frac{4k}{p_0}\right\rceil\right)$ Toffoli and CNOT gates, and 2 ancilla qubits.

Third, the fault-tolerant architecture allow us to use both CCZ and T states. That is, while the remaining circuit is implemented using Toffoli-factories, the QFT part is implementing using T-factories. The T-count of semi-classical QFT is $\frac{3k}{2}\log\frac{4k}{p_0}$ \cite{2014_G}.

In this paper we focus on qubit-constrained architectures, so we prefer the last two possibilities. We assume the Toffoli and CNOT-count is $O\left(k\left\lceil\log\frac{4k}{p_0}\right\rceil\right)$, and ancilla-count of QFT is 2. The ancilla from the previous steps can be re-used, so we need not allocate any extra qubit.

\underline{\emph{Toffoli-count:}} From Equation \ref{eqn:tof_CFS26_div_clodd}, the Toffoli-count is at most

\begin{eqnarray}
    &&2\tcount^{of}\left( \widetilde{\mathcal{C}_J} \right) + \tcount^{of}(QFT)   \nonumber   \\
    &\in& 4nm + 16mN_{I,m} + 6n+6m+10\left\lfloor\frac{N_{I,m} }{3}\right\rfloor+10 + O\left( m\left\lceil\log\frac{4m}{p_0}\right\rceil \right)   \label{eqn:tof_factor_div}
\end{eqnarray}

\underline{\emph{CNOT-count:}} From Equation \ref{eqn:cnot_tof_CFS26_div_clodd}, the CNOT-count is at most
\begin{eqnarray}
    && 2\n_{Tof}\left( \widetilde{\mathcal{C}_J} \right) + \n_{Tof}(QFT)  \nonumber\\
    &\in& 16nm+(32m-26)N_{I,m}+26n+2m+12\left\lfloor\frac{N_{I,m} }{3}\right\rfloor-6 +  O\left(m\left\lceil\log\frac{4m}{p_0}\right\rceil \right)   \label{eqn:cnot_tof_factor_div}
\end{eqnarray} 

\underline{\emph{Qubit-count:}} The qubit requirement is the same as in Equation \ref{eqn:qubit_tof_CFS26_div_clodd}, 
\begin{eqnarray}
     2m+1+5\left\lfloor\frac{N_{I,m} }{3}\right\rfloor+2(N_{I,m}\%3).   \label{eqn:qubit_tof_factor_mod_div}
\end{eqnarray}

\subsubsection*{Clifford+T implementation}

In this case, we prefer those constructions that optimize T-count. For the implementation of semi-classical QFT, we consider the ancilla-free construction in \cite{2014_G}, where we do not require any CNOT gates or any extra ancilla qubit.  

\underline{\emph{T-count:}} From Equation \ref{eqn:t_CFS26_div_clodd}, the T-count is at most
\begin{eqnarray}
  &&  2\tcount\left( \widetilde{\mathcal{C}_J} \right) + \tcount(QFT)  \nonumber\\
    &\leq& 8nm+N_{I,m}(46m+16)+8n+22m+40\left\lfloor\frac{N_{I,m} }{3}\right\rfloor+44 + \frac{3m}{2}\log\frac{4m}{p_0}   \label{eqn:t_factor_div}
\end{eqnarray}

\underline{\emph{CNOT-count:}} From Equation \ref{eqn:cnot_t_CFS26_div_clodd}, the CNOT-count is at most
\begin{eqnarray}
    && 2\n_{T}\left( \widetilde{\mathcal{C}_J} \right)  \nonumber\\
    &\leq& 38nm+(82m-26)N_{I,m}+50n+32m+92\left\lfloor\frac{N_{I,m} }{3}\right\rfloor+50  \label{eqn:cnot_t_factor_div}
\end{eqnarray}

\underline{\emph{Qubit-count:}} The qubit requirement is the same as in Equation \ref{eqn:qubit_t_CFS26_div_clodd}. 
\begin{eqnarray}
    3m+1+5\left\lfloor\frac{N_{I,m} }{3}\right\rfloor+2(N_{I,m}\%3)  \label{eqn:qubit_t_factor_mod_div}
\end{eqnarray}

For Algorithm \ref{alg:factor_jacobi} we require $m = \lceil(1+\epsilon)\log_2 B_{max}\rceil+1$ (step 11), for a fixed constant $\epsilon>0$. $B_{max}$ is an upper bound on the square-free factor, $B$. The quantum circuit is repeated $N_{\epsilon}$ times, and so the gate-count increases $N_{\epsilon}$ times, but the qubit-count remains the same since these can be reused.

\section{Classical and quantum resource estimates }
\label{sec:resource}

In this section we aim to compare the expected classical and quantum runtime and space requirement for factoring an integer $N=A^2B$. With this we estimate the resources required to establish a quantum advantage with respect to the state-of-the-art classical algorithm for solving this particular problem. We first analyze the complexity of the best classical algorithm till date.

\subsection{Classical runtime estimates}
\label{subsec:cl_runtime}

\begin{figure}
    \centering
    \includegraphics[width=0.8\linewidth]{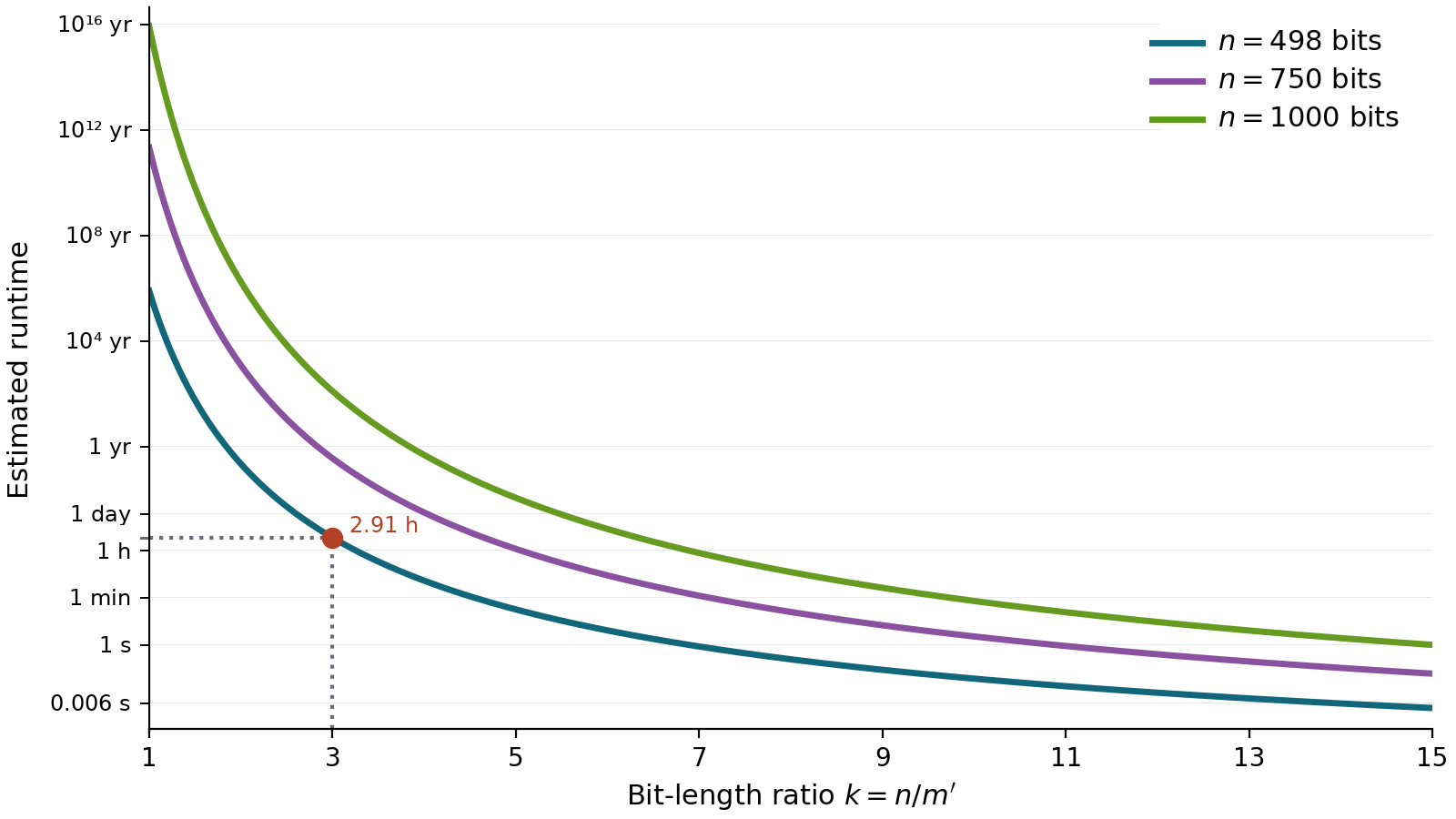}
    \caption{Estimated classical runtime of Mulder's algorithm \cite{2025_M} for varying bit-length ratio $k = n/m'$, while fixing $n$ at 498, 750 and 1000 bits. Here $n$ and $m'$ are the bit-length of $N$ and $B$, respectively, and $N=A^2B$. The dotted point shows the largest benchmark in \cite{2025_M} at $n=498$ bits and $k=3$.    }
    \label{fig:time_k}
\end{figure}

There are several classical algorithms for factoring integers of the form $N=A^2B$, where $N$ has $n$ bits and $B$ has $m'$ bits. The competing classical methods are the general number field sieve
(GNFS)~\cite{1993_LL,2005_CP}, Mulder's
class-group square-free decomposition algorithm~\cite{2025_M},
and the elliptic-curve method (ECM)~\cite{1987_L}. Up to logarithmic factors, GNFS scales as $\exp(\widetilde{\mathcal O}(n^{1/3}))$, whereas Mulder's algorithm scales as $\exp(\widetilde{\mathcal O}(m'^{1/2}))$. ECM has the same exponent as Mulder's algorithm but a larger leading constant. This has motivated the observation in \cite{2025_KRVK} that one may choose $m'=\mathcal O(n^\alpha)$ with $\alpha\in(2/3,1)$ while preserving the asymptotic hardness of GNFS. At concrete parameter sizes, however, the lower-order terms and implementation-dependent constants cannot be neglected. In Sec.~5.1 of \cite{2025_M}, the formal leading-$L$ crossover between Mulder's algorithm and GNFS is estimated as $N\approx10^{5613}$. For equally sized $A$ and $B$, this corresponds to $m'\approx 6215$ bits, where both running time estimates are already astronomically larger than the age of the universe. ECM is
asymptotically slower than Mulder's algorithm for factors of comparable size,
although it is faster for sufficiently small factors. In the experiments done in \cite{2025_M}, Mulder's algroithm  becomes faster than ECM at approximately
$B\approx10^{20}$. We therefore focus on Mulder's algorithm as the fastest known
classical method in the parameter regime of interest. 

According to \cite{2025_M}, the heuristic expected running time of Mulder's algorithm is
\begin{eqnarray}
  &&  \widetilde{\mathcal O}\left(  e^{(1+o(1)) \sqrt{\ln B\,\ln\ln B}} \ln N + e^{\left(\frac{1}{2} +o(1)\right)\sqrt{\ln B\,\ln\ln B}}(\ln N)^2\right)    \nonumber \\
  &\in& \widetilde{\mathcal{O}} \left( \left( 1+ e^{ -\frac{1}{2}\sqrt{\ln B\ln\ln B} }\ln N \right)  e^{ (1+o(1)) \sqrt{\ln B\ln\ln B} } \ln N\right)
  \label{eqn:time_Mulder}
\end{eqnarray}
For the experiments in \cite{2025_M}, the factors $A$ and $B$ have the same bit-length, implying $n\approx 3m'$. 
Table~2 in \cite{2025_M} reports mean running time for
$B\approx10^{20},10^{30},10^{40}$, and $10^{50}$ on a ``fairly standard desktop (3.35\,GHz)". These correspond to factor sizes ($m'$) of approximately $66$, $100$, $133$, and $166$ bits, with respective mean running time of $0.72$ seconds, $33.63$ seconds, $ 9.74$ minutes, and $174.47$ minutes ($\approx 2.91$ hours). In Figure \ref{fig:cl_vs_quantum_runtime} we have shown the extrapolated classical running time curve, using the largest reported data point as the anchor, $m'_0=50\log_2(10)\approx166.1$, $t_0=174.47~\mathrm{min}$. In this curve we have taken only the dominant exponential term in Equation \ref{eqn:time_Mulder}. More specifically, we define
\begin{eqnarray}
S(m') = \sqrt{m'\ln 2\,\ln(m'\ln 2)}    \qquad [\because B\approx 2^{m'}]   \nonumber
\end{eqnarray}
and approximate the classical running time by
\begin{eqnarray}
T_{cl}(m') \approx t_0e^{S(m')-S(m'_0)}.
\end{eqnarray}

If we take into consideration the other terms in Equation \ref{eqn:time_Mulder} then the running time is higher. In Figure \ref{fig:time_k} we have shown that the running time decreases exponentially as we increase the bit-length ratio $k=n/m'$, while keeping $n$ fixed. This implies that if we want to find the square-free part of integers with a certain bit-length (that is, fixed $n$), then the classically hard instances are those where the bit-length ratio, $n/m'$, is lower. This is the regime where we can expect to show a quantum advantage. Since the experiments in \cite{2025_M} have been done for $k=3$, so in this paper for the rest of our analysis we assume $k=3$.

\subsection{Toffoli and qubit count of our quantum algorithm}
\label{subsec:tof_and_qubit_count}
\begin{figure}[!htb]
  \centering
  \includegraphics[width=1\columnwidth]{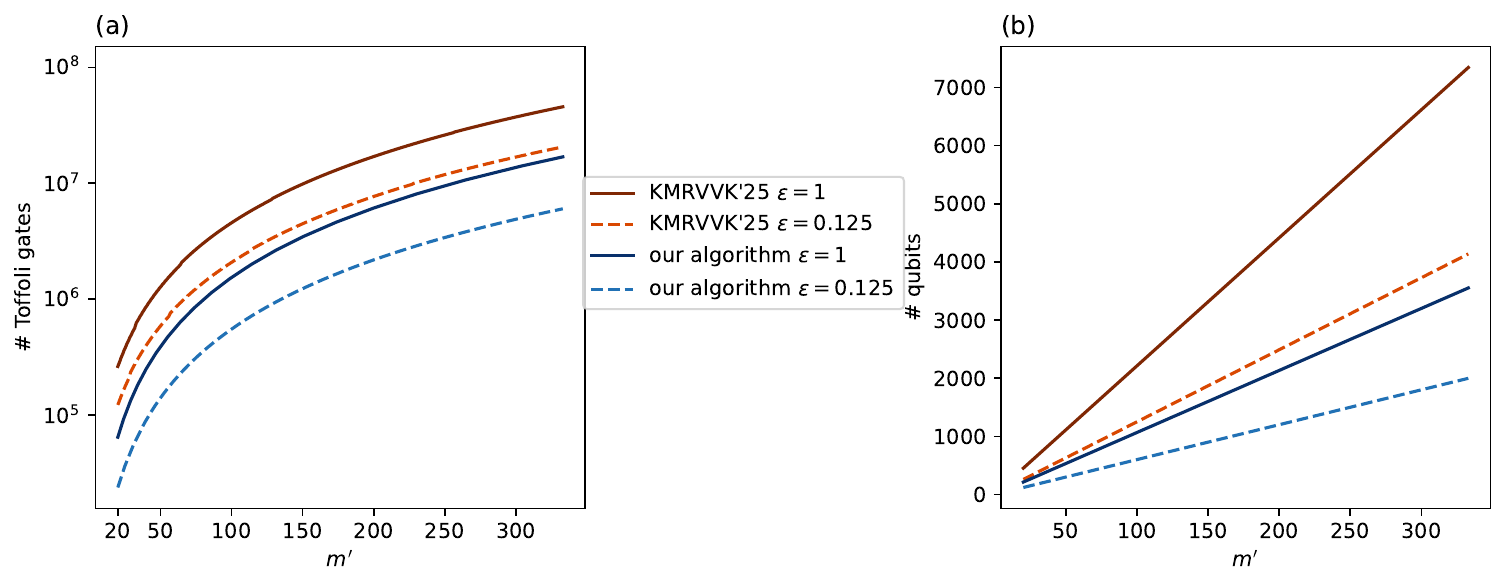}
  \caption{ (a) Per-shot Toffoli-count and (b) logical qubit-count of our factoring algorithm and \cite{2025_KRVK}, for factoring $N=A^2B$. $m'$ is the bit-length of $B$ and we assume $n/m'=3$, where $n$ is the bit-length of $N$.
  }
  \label{fig:quantum_resources}
\end{figure}

Figure \ref{fig:quantum_resources} compares the resources required by our algorithm with those of \cite{2025_KRVK} as a function of $m'$ for $\varepsilon\in\{1,1/8\}$. Panel~(a) shows the number of Toffoli gates, while panel~(b) shows the number of logical qubits. A detail estimate of the number of Toffoli gates and qubits required to implement \cite{2025_KRVK} has been calculated in Appendix \ref{app:resource_KRVK25}. Wherever possible we have made a sincere effort to incorporate suitable optimizations, as done for our own algorithms. Specifically, we highlight the following facts.
\begin{enumerate}
    \item We have used Algorithm \ref{alg:jacobi_CFS26} in step 5 of Algorithm \ref{alg:jacobi_KRVK}, because of its superior running time for instance sizes of less than 35000 bits. More explanations have been provided in Section \ref{sec:jacobi_symbol}. We have used this same algorithm for our own Algorithm \ref{alg:jacobi_div} (JACOBI-SYMBOL-B).

    \item In \cite{2025_KRVK} Shor's continued fraction expansion has been used for classical post-processing. Though the authors hinted at an SDA post-processing, using \cite{2001_S}, but no proof or construction has been given. Our LLL-based classical post-processing can be applied for this algorithm as well. So we have analyzed the performance of this algorithm with $\epsilon=1$ (single measurement and using continued fraction expansion) and $\epsilon <1$ (multiple measurement and using LLL-based SDA). This has been done to have a more thorough comparison with our algorithm.  
\end{enumerate}

From Figure~\ref{fig:quantum_resources} we observe that compared to \cite{2025_KRVK}, for the same value of $\epsilon$ our algorithm uses roughly half the number of Toffoli gates and half the number of logical qubits (Also refer to Figures \ref{fig:tof_reduction_k} and \ref{fig:qubit_reduction_k} in Appendix \ref{app:resource_KRVK25} ). Looking at Figure~\ref{fig:vs_eps} Reducing the value of $\epsilon$ significantly decreases the number of logical qubits and Toffoli gates \emph{per shot} required by the algorithm. But decreasing $\epsilon$ also increases the number of shots, in a manner that causes the overall number of Toffoli gates to grow.

\begin{figure}[!htb]
  \centering
  \includegraphics[width=1\columnwidth]{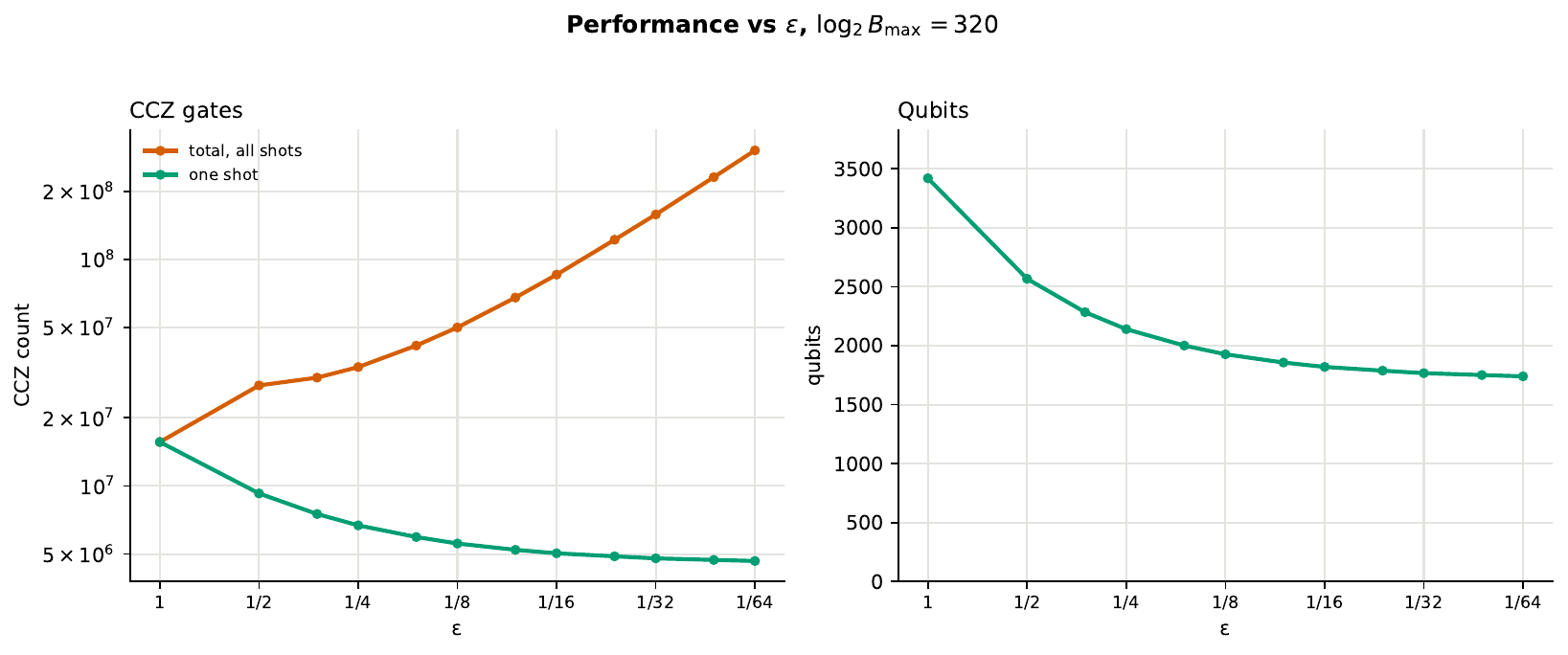}
  \caption{CCZ and qubit counts at $m' = 320$ for $k=3$ as a function of $\epsilon$.}
  \label{fig:vs_eps}
\end{figure}

\subsection{Quantum runtime estimate}
\label{subsec:q_runtime}

\begin{figure}[!htb]
  \centering
   \includegraphics[width=1\columnwidth]{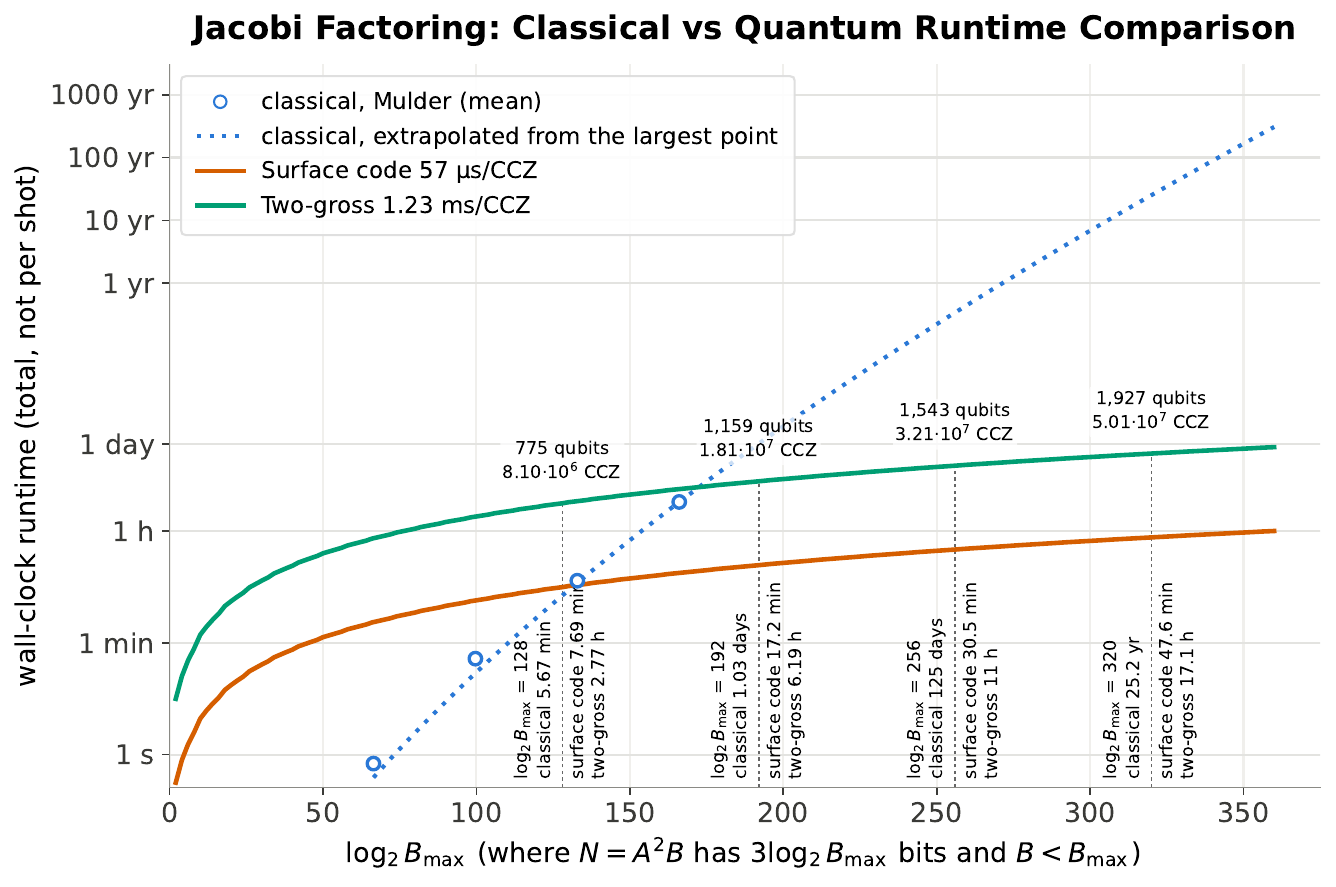}

  \caption{Runtime comparison of Mulder's algorithm \cite{2025_M} to our quantum method at $\epsilon=1/8$. The bit-lengths of $A$ and $B$ are equal.  The runtime of Mulder's method is extrapolated from the leading exponent using the largest benchmark in \cite{2025_M}. The quantum method is shown for two fault-tolerant architectures under a simple analysis with serial CCZ consumption, see the main text. }
  \label{fig:cl_vs_quantum_runtime}
\end{figure}

To determine a problem size for which quantum advantage can be attained, we perform a simple analysis of fault-tolerant superconducting quantum architectures to determine algorithm runtime as a function of the algorithm's CCZ count (equivalent to the Toffoli count). Architectural optimization is not the focus of this work, so we make several simplifying assumptions and leave careful tuning to future research. 

We consider a serial injection model where CCZ states are produced by one or several magic state factories and consumed one by one. We assume Clifford gates are propagated out of the circuit, so their contribution to the runtime cost can be neglected. A CCZ gate conjugated by a Clifford gate $C$ can be tracked in terms of the three Pauli operators $CZ_1C^\dagger, CZ_2C^\dagger, CZ_3C^\dagger$ into which a $\ket{CCZ}$ state is injected. Runtime calculations are then a matter of estimating how quickly a CCZ state can be injected into these three Pauli operators.

We consider a surface code architecture \cite{2025_G} and a bicycle architecture \cite{yoder2025tourgrossmodularquantum}. We assume a syndrome cycle takes $1\,\mu$s for both, and assume a $d=18$ two-gross code or a $d=19$ surface code produces sufficiently low logical error rates for Clifford gates. A magic state factory based on magic state cultivation of $\ket{T}$ states, chained into an [[8,3,2]] synthillation protocol \cite{Campbell_2017} for $\ket{CCZ}$ state production achieves sufficiently low error rates for the workloads of around $10^8$ CCZ gates we consider, and is realizable in both surface code and bicycle architectures \cite{2025_G, xu2026distillingmagicstatesbicycle}. We assume Clifford corrections from CCZ injections can be handled by the factory.

In a surface code architecture, each Pauli can be accessed in a single lattice surgery operation of $d$ syndrome cycles \cite{beverland2022assessingrequirementsscalepractical} for a total of $3d$ syndrome cycles. With $d=19$ this gives a magic state consumption rate of $57\,\mu$s/CCZ. A similar analysis \cite{2025_G} claims a \emph{production} rate of $150\,\mu$s/CCZ at $d=25$ with temporally encoded lattice surgery, suggesting that about three factories would be needed to match the consumption rate---a factory based on $d=19$ without temporally encoded lattice surgery will perform similarly. Each factory requires a $3\times 4$ block of surface code patches, so about 26,000 physical qubits are required for magic state distillation overall. Neglecting routing space or concatenated cold storage, each logical memory qubit is encoded into 722 physical qubits. The noise suppression from a $d=19$ surface code may not quite suffice for these workloads, but $d=21$ would give numbers within the same ballpark. 

In a bicycle architecture there is significant overhead from additional Clifford synthesis required to access Paulis in a memory block. In a pessimistic scenario where Pauli operators follow a uniformly random ensemble, 18.58 in-module measurements are required in addition to the 3 operations required for long range routing of each bit \cite{yoder2025tourgrossmodularquantum}. Each measurement operation takes $d=18$ rounds, plus about one more round to account for automorphism gates\footnote{The 14 timesteps cited in \cite{yoder2025tourgrossmodularquantum} mostly refer to the padded syndrome cycle. The actual automorphism circuit \cite{2024_BCGetal} is about half a syndrome cycle, and any automorphism can be implemented using at most two hardware-native automorphism gates \cite{yoder2025tourgrossmodularquantum}.}. Hence we require $3\cdot (18.58 + 3) \cdot 19$ syndrome cycles or 1.23 ms/CCZ.  At this speed, a dual-track magic state factory based on a single two-gross code module could keep pace \cite{xu2026distillingmagicstatesbicycle}\footnote{While the cultivation into two-gross dual-track 8T-to-CCZ is not analyzed in \cite{xu2026distillingmagicstatesbicycle}, the cultivation to 15-to-1 T factory is slower than this and is only slightly slower than the consumption rate. The two-gross dual-track case is analyzed as part of a more complex protocol, indicating feasibility without providing a performance measure for our desired factory.}. Such a factory would be supported on the 734-qubit two-gross code module plus two 42-qubit color code patches. With one qubit per memory module reserved for routing space, 66.7 physical qubits are needed for each logical qubit. 

These architectural estimates enable a runtime comparison between classical and quantum methods for Jacobi factoring, shown in Figure~\ref{fig:cl_vs_quantum_runtime}. We see that both architectures achieve tangible quantum advantage at instance sizes with $m' \approx 320$, implying $N$ of about 960 bits at $k=3$: Mulder's algorithm \cite{2025_M} is unlikely to be parallelizable and may take several years, while quantum architectures require under an hour to under a day using about 1900 logical qubits.


\section{Heuristics for additional circuit optimization }
\label{sec:heuristic}

In this section we take recourse to heuristic ideas for designing more efficient quantum circuits for Jacobi symbol computation, compared to the rigorous analyses that have been done in the previous sections. Specifically, we consider Algorithm \ref{alg:jacobi_CFS26} (JACOBI-SYMBOL-I) because an efficient quantum circuit for this procedure yields reduced qubit and gate-counts for Algorithm \ref{alg:jacobi_div} (JACOBI-SYMBOL-B) and Algorithm \ref{alg:factor_jacobi} (FACTORING WITH JACOBI SYMBOL). We use the register sharing idea and the iteration bound in \cite{2026_CFS, 2026_S}. In the following sections we numerically assess the success probability of these conjectures for specific input integers. 

\subsection{Register sharing and reduced number of iterations}
\label{subsec:register_share}

We recall (Section \ref{sec:jacobi_symbol}) that for computing $\legendre{u}{v}$ using Algorithm \ref{alg:jacobi_CFS26} we allocate two registers, that store $u$ and $v$ initially. Let the bit-length of $u$ and $v$ is at most $m$. Let us refer to these as \emph{operand registers}. In \cite{2026_CFS} it has been conjectured that for random integers it is sufficient to take 
\begin{eqnarray}
    1.413m+c_{iter}\sqrt{m}\qquad [c_{iter}\approx 2.4]
    \label{eqn:heuristic_iteration}
\end{eqnarray}
number of iterations in order to ensure a high success probability. In Appendix \ref{app:iterations}, we have shown that this does not hold in general, but in this section we are interested in heuristic bounds, that is, we leave some room for more failure probability, if that implies we have a significant reduction in resources, especially qubit and Toffoli-count.

Next, we briefly describe the concept of register sharing. In each iteration the bit-length of the integer in one of the registers reduce by 1. Depending on experimental observations in \cite{2026_S} it has been conjectured that with high probability, in the $j^{th}$ iteration the bit-length of each integer in the operand register is at most
\begin{eqnarray}
    m - 0.5\log_2(8/3)j + c_{pad}\sqrt{m},\qquad\text{where}\quad c_{pad}\approx 2.3.   
    \label{eqn:register_size_per_iter}
\end{eqnarray}
This implies that in the quantum implementation (refer to circuit $\mathcal{C}_J$ in Section \ref{subsec:CFS26}), a number of qubits in the operand registers are reset to $\ket{0}$ state. So these can be used as garbage qubits in later iterations. Hence, it has been concluded that it is sufficient to allocate
\begin{eqnarray}
    2.12m+O(\sqrt{m})
    \label{eqn:heuristic_qubit}
\end{eqnarray}
qubits, such that with high probability the algorithm succeeds. Here, we mention that the register sharing experiments in \cite{2026_S} have been done in the context of Euclid's algorithm for GCD computation. Algorithm \ref{alg:jacobi_CFS26} has many similarities with this GCD algorithm.  

\subsection{Numerical experiments on structured inputs}
\label{subsec:sharing_numerics}

For fixed constants $c_{\mathrm{iter}},c_{\mathrm{pad}}>0$, we define the following iteration and operand register-width sharing schedule.
\begin{align}
 I&=\min\{2m,\lceil1.413m+c_{\mathrm{iter}}\sqrt m\rceil\},\nonumber\\
 w_t&=\min\{m,\max\{3,\lceil m-\gamma t+c_{\mathrm{pad}}\sqrt m\rceil\}\}
 \qquad [\gamma=\tfrac12\log_2(8/3)]
 \label{eq:sharing_schedule}
\end{align}
We use $m\geq3$; smaller inputs can be handled directly. Here the numerator is $u$ and the odd denominator is $v$, following the classical update in Algorithm~\ref{alg:jacobi_CFS26}: conditionally swap and subtract when $u$ is odd, then halve $u$. The width model refers to a reversible implementation of this update with these operand roles. At iteration $t$, both operands initially occupy $w_{t-1}$ bits. Once the iteration is complete, bits above $w_t$ can be used as garbage, provided those bits are zero. The lower cutoff of three bits retains all bits needed for the Jacobi sign updates modulo $4$ and $8$. The compressed garbage occupies $g_b(t)$ bits. Before compression, an iteration needs two new garbage bits in addition to the preceding $g_b(t-1)$ bits.

Consequently, an allocation for operands and history is
\begin{eqnarray}
 \mathcal{Q}_h(m;I,w)&=&\max_{0\leq t\leq I-1} \{2w_t+g_b(t)+2\}. \label{eq:sharing_registers}    \\
 g_b(t) &=& 5\lfloor t/3\rfloor + 2(t\%3) \label{eqn:ht}
\end{eqnarray}
The complete quantum arithmetic circuit has an allocation of $\mathcal{Q}_h(m;I,w)+3$ qubits. The additional $3$ qubits are for storing the (approximate) Jacobi symbol and the two ancilla qubits required per iteration (Figure \ref{fig:jacobi_CFS26_compress}). This formula counts the old operand widths throughout each iteration and the ancilla bits before compression. The register assignments are predetermined; relabeling wires or permuting them reversibly introduces no new qubit. For the schedule~\eqref{eq:sharing_schedule}, Equation~\eqref{eq:sharing_registers} gives an allocation bounded by $[2+1.413(5/3-2\gamma)]m+O(\sqrt m)$, whose linear coefficient is approximately $2.356$.

We generate three fixed integers $N=P^2Q$ at each factor bit length $m'\in\{64,128, 192,256, 320\}$, with distinct $m'$-bit certified primes $P,Q$. For each $N$ and $\epsilon\in\{1,1/2,1/4,1/8\}$, we set $B_{\max}=2^{m'}$ and $m=\lceil(1+\epsilon)m'\rceil+1$, and sample $10\,000$ odd integers uniformly from $[1,2^m)$. The $60$ configurations therefore comprise $600\,000$ trajectories. Here "trajectory" refers to the pair of integers computed in the operand registers while running Algorithm \ref{alg:jacobi_CFS26} on $(N\mod x,x)$, where $x$ is the sampled odd integer. This is because in Algorithm \ref{alg:jacobi_div} we compute $\legendre{N\mod x}{x}$. In this range the prime factors exceed $n^2$, so these instances pass small-prime pre-processing with $c=2$ (steps 1-3 in Algorithm \ref{alg:factor_jacobi}). We test two choices of $(c_{iter},c_{pad})$ - (2.4,2.3) as given in \cite{2026_S}, and (4,4) that allows more iterations at the cost of an increased qubit-count.

\begin{table}[!htbp]
\centering\small
\setlength{\tabcolsep}{6pt}
\begin{tabular}{|ccc||c|c|c|c|c||c|c|}
\hline
$m'$ & $\epsilon$ & $m$ & $\mathcal{Q}_r$ & \multicolumn{2}{|c|}{$\mathcal{Q}_h$} & \multicolumn{2}{|c|}{\%Reduction} & \multicolumn{2}{|c|}{$k_v$}    \\
\cline{5-10}
& & & & $(2.4,2.3)$ & $(4,4)$ & $(2.4,2.3)$ & $(4,4)$ & $(2.4,2.3)$ & $(4,4)$   \\
\hline\hline
64 & $1$ & 129 & 689 & 370 & 412 & 46.30 & 40.20 & 0 & 0 \\
64 & $1/2$ & 97 & 519 & 286 & 323 & 44.89 & 37.76 & 0 & 0 \\
64 & $1/4$ & 81 & 433 & 244 & 278 & 43.65 & 35.80 & 0 & 0 \\
64 & $1/8$ & 73 & 391 & 223 & 256 & 42.97 & 34.53 & 0 & 0 \\
\hline
128 & $1$ & 257 & 1372 & 696 & 757 & 49.27 & 44.83 & 1 & 0 \\
128 & $1/2$ & 193 & 1031 & 534 & 586 & 48.21 & 43.16 & 0 & 0 \\
128 & $1/4$ & 161 & 860 & 452 & 501 & 47.44 & 41.74 & 1 & 0 \\
128 & $1/8$ & 145 & 775 & 410 & 457 & 47.10 & 41.03 & 1 & 0 \\
\hline
192 & $1$ & 385 & 2055 & 1015 & 1090 & 50.61 & 46.96 & 0 & 0 \\
192 & $1/2$ & 289 & 1543 & 776 & 841 & 49.71 & 45.50 & 0 & 0 \\
192 & $1/4$ & 241 & 1287 & 655 & 714 & 49.11 & 44.52 & 0 & 0 \\
192 & $1/8$ & 217 & 1159 & 594 & 650 & 48.75 & 43.92 & 0 & 0 \\
\hline
256 & $1$ & 513 & 2737 & 1333 & 1419 & 51.30 & 48.15 & 0 & 0 \\
256 & $1/2$ & 385 & 2055 & 1015 & 1090 & 50.61 & 46.96 & 2 & 0 \\
256 & $1/4$ & 321 & 1713 & 856 & 924 & 50.03 & 46.06 & 0 & 0 \\
256 & $1/8$ & 289 & 1543 & 776 & 841 & 49.71 & 45.50 & 1 & 0 \\
\hline
320 & $1$ & 641 & 3420 & 1648 & 1744 & 51.81 & 49.01 & 0 & 0 \\
320 & $1/2$ & 481 & 2567 & 1254 & 1338 & 51.15 & 47.88 & 1 & 0 \\
320 & $1/4$ & 401 & 2140 & 1055 & 1132 & 50.70 & 47.10 & 0 & 0 \\
320 & $1/8$ & 361 & 1927 & 956 & 1028 & 50.39 & 46.65 & 0 & 0 \\
\hline
\end{tabular}
\caption{Register-allocation estimates and observed trajectory violations when $(c_{iter},c_{pad}) = (2.4,2.3)$ and $(4,4)$. $\mathcal{Q}_r$ refers to the rigorous qubit-count in Equation \ref{eqn:qubit_tof_factor_mod_div}. $\mathcal{Q}_h$ refers to the heuristic qubit-count (Equation \ref{eq:sharing_registers} plus three) with the number of iterations in Equation \ref{eq:sharing_schedule}. $k_v$ counts the number of trajectories that do not satisfy the conjectured number of iterations or qubit-count with $(c_{iter},c_{pad}) = (2.4,2.3)$ and $(4,4)$, respectively.  }
\label{tab:space_numerics}
\end{table}

In Table \ref{tab:space_numerics} we have summarized the findings of our experiments. We observe that the qubit-count reduces by about 45-50\% when $(c_{iter},c_{pad})=(2.4,2.3)$, compared to the case where we allot $2m$ number of iterations. This reduction is about 36-48\% when $(c_{iter},c_{pad})=(4,4)$. When $(c_{iter},c_{pad})=(2.4,2.3)$, out of 600000 sampled trajectories there are 7 instances where the number of iterations do not satisfy the conjectures and 1 instance (at $(m',\epsilon)=(256,1/8)$) where in any iteration either of the operands require more than $w_t$ bits. Here we state that if both the violations occur in any trajectory we count it once. But for $(c_{iter},c_{pad})=(4,4)$, no such violations have been observed.

These results indicate that the conjectured number of iterations and qubit-count in Equations \ref{eq:sharing_schedule} and \ref{eq:sharing_registers} yield a high probability of success for computing the Jacobi symbol of two tested integers, as required for our factoring algorithm.

\subsubsection*{Heuristic resource estimates for factoring algorithm }

\begin{table}[!htbp]
\centering\small
\setlength{\tabcolsep}{6pt}
\begin{tabular}{|ccc||c|c|c|c|c||c|c|}
\hline
$m'$ & $\epsilon$ & $m$ & $\tcount^{of}_r$ & \multicolumn{2}{|c|}{$\tcount^{of}_h$} & \multicolumn{2}{|c|}{\%Reduction} & \multicolumn{2}{|c|}{total time, $(2.4,2.3)$} \\
\cline{5-10}
& & & & $(2.4,2.3)$ & $(4,4)$ & $(2.4,2.3)$ & $(4,4)$ & SC & two-gross \\
\hline\hline
64 & $1$ & 129 & $6.34\times 10^5$ & $3.78\times 10^5$ & $4.49\times 10^5$ & 40.43 & 29.23 & 22 sec & 7.7 min \\
64 & $1/2$ & 97 & $1.13\times 10^6$ & $7.25\times 10^5$ & $8.69\times 10^5$ & 36.02 & 23.36 & 41 sec & 15 min \\
64 & $1/4$ & 81 & $1.37\times 10^6$ & $9.20\times 10^5$ & $1.11\times 10^6$ & 32.95 & 19.33 & 52 sec & 19 min \\
64 & $1/8$ & 73 & $2.06\times 10^6$ & $1.42\times 10^6$ & $1.71\times 10^6$ & 31.08 & 16.91 & 1.3 min & 29 min \\
\hline
128 & $1$ & 257 & $2.51\times 10^6$ & $1.38\times 10^6$ & $1.57\times 10^6$ & 44.94 & 37.48 & 1.3 min & 28 min \\
128 & $1/2$ & 193 & $4.48\times 10^6$ & $2.64\times 10^6$ & $3.01\times 10^6$ & 41.12 & 32.76 & 2.5 min & 54 min \\
128 & $1/4$ & 161 & $5.41\times 10^6$ & $3.33\times 10^6$ & $3.81\times 10^6$ & 38.45 & 29.49 & 3.2 min & 1.1 hr \\
128 & $1/8$ & 145 & $8.10\times 10^6$ & $5.12\times 10^6$ & $5.87\times 10^6$ & 36.81 & 27.52 & 4.9 min & 1.7 hr \\
\hline
192 & $1$ & 385 & $5.64\times 10^6$ & $3.00\times 10^6$ & $3.33\times 10^6$ & 46.83 & 40.91 & 2.8 min & 1.0 hr \\
192 & $1/2$ & 289 & $1.00\times 10^7$ & $5.70\times 10^6$ & $6.36\times 10^6$ & 43.25 & 36.64 & 5.4 min & 1.9 hr \\
192 & $1/4$ & 241 & $1.21\times 10^7$ & $7.17\times 10^6$ & $8.03\times 10^6$ & 40.73 & 33.66 & 6.8 min & 2.5 hr \\
192 & $1/8$ & 217 & $1.81\times 10^7$ & $1.10\times 10^7$ & $1.23\times 10^7$ & 39.18 & 31.86 & 10 min & 3.8 hr \\
\hline
256 & $1$ & 513 & $1.00\times 10^7$ & $5.21\times 10^6$ & $5.72\times 10^6$ & 47.92 & 42.89 & 5.0 min & 1.8 hr \\
256 & $1/2$ & 385 & $1.78\times 10^7$ & $9.89\times 10^6$ & $1.09\times 10^7$ & 44.48 & 38.86 & 9.4 min & 3.4 hr \\
256 & $1/4$ & 321 & $2.15\times 10^7$ & $1.24\times 10^7$ & $1.37\times 10^7$ & 42.05 & 36.06 & 12 min & 4.2 hr \\
256 & $1/8$ & 289 & $3.21\times 10^7$ & $1.91\times 10^7$ & $2.11\times 10^7$ & 40.55 & 34.35 & 18 min & 6.5 hr \\
\hline
320 & $1$ & 641 & $1.56\times 10^7$ & $8.02\times 10^6$ & $8.72\times 10^6$ & 48.66 & 44.21 & 7.6 min & 2.7 hr \\
320 & $1/2$ & 481 & $2.78\times 10^7$ & $1.52\times 10^7$ & $1.66\times 10^7$ & 45.31 & 40.35 & 14 min & 5.2 hr \\
320 & $1/4$ & 401 & $3.35\times 10^7$ & $1.91\times 10^7$ & $2.09\times 10^7$ & 42.93 & 37.64 & 18 min & 6.5 hr \\
320 & $1/8$ & 361 & $5.01\times 10^7$ & $2.93\times 10^7$ & $3.21\times 10^7$ & 41.46 & 36.00 & 28 min & 10 hr \\
\hline
\end{tabular}
\caption{Reduction in Toffoli-count when $(c_{iter},c_{pad}) = (2.4,2.3)$ and $(4,4)$. $\tcount^{of}_r$ and $\tcount^{of}_h$ are the total rigorous and heuristic Toffoli-counts for all shots. That is, the counts in Equations \ref{eqn:tof_factor_div} and \ref{eqn:tof_factor_div_h}, respectively, are multiplied by the number of quantum iterations in Algorithm \ref{alg:factor_jacobi}. The reduction in Toffoli-count is $\frac{\tcount^{of}_r-\tcount^{of}_h}{\tcount^{of}_r}\times 100\%$. The last two columns give the runtime over all shots at $\tcount^{of}_h$ for $(c_{iter},c_{pad}) = (2.4,2.3)$, on the surface code (SC) and two-gross architectures of Section~\ref{subsec:q_runtime}.  }
\label{tab:tof_numerics}
\end{table}

Now, we derive upper bounds on the Toffoli and qubit-count of our factoring algorithm for a Clifford+Toffoli implementation, assuming the heuristics discussed so far. Using the iteration and qubit-count in Equations \ref{eq:sharing_schedule} and \ref{eq:sharing_registers}, the Toffoli-count of Algorithm-I (JACOBI-SYMBOL-I) is at most the following. Assume the input integers are at most $m$-bit long. We call this new circuit as $\mathcal{C}_{J,h}$, where the "h" stands for heuristic.
\begin{eqnarray}
    \tcount^{of}(\mathcal{C}_{J,h}) &\leq& \left(8\sum_{t=0}^{I-1} w_t \right)+5\lfloor I/3\rfloor  \nonumber   \\
    &=& 8I\left( m +\frac{\gamma}{2}+c_{pad}\sqrt{m}+1 \right)-4\gamma I^2 + 5\lfloor I/3\rfloor       \label{eqn:tof_CFS26_compress_hI}    
\end{eqnarray}
Replacing $I\leq 1.413m+c_{iter}\sqrt{m}+1$ and $\lfloor I/3\rfloor\leq I/3$, we obtain the following heuristic Toffoli-count.
\begin{eqnarray}
    \tcount^{of}(\mathcal{C}_{J,h}) &\leq& 5.654m^2+m^{3/2}(0.002 c_{iter}+11.304 c_{pad}) +m (17.66+8c_{iter}c_{pad}-2.83c_{iter}^2) \nonumber    \\
    &&+\sqrt{m} ( 6.837 c_{iter} +8 c_{pad}  ) +9.667   \label{eqn:tof_CFS26_compress_h}       \\
    &\in& 5.654m^2 + O(m^{3/2})    \nonumber
\end{eqnarray}

The heuristic qubit-count is at most the following.
\begin{eqnarray}
    \mathcal{Q}(\mathcal{C}_{J,h}) &\leq& 3+\max_{0\leq I\leq t-1} \{ 2w(t) + h(t) +2 \}    \nonumber  
\end{eqnarray}
Let $t=3q+r$, where $q>0$ and $r\in\{0,1,2\}$. From Equation \ref{eqn:ht} we have 
\begin{eqnarray}
    h(t) &=& 5q+2r = 5\left( \frac{t-r}{3} \right)+2r = \frac{5t}{3}+\frac{r}{3}\leq \frac{5t}{3}+\frac{2}{3}.  \nonumber
\end{eqnarray}
Also, from Equation \ref{eq:sharing_schedule} we have $w(t)\leq m-\gamma t+c_{pad}\sqrt{m}+1$, and so
\begin{eqnarray}
    2w_t+h(t)+2\leq 2m+2c_{pad}\sqrt{m}+\left(\frac{5}{3}-2\gamma\right)t+\frac{14}{3}. \nonumber
\end{eqnarray}
The maximum occurs at $t=I-1 \leq 1.413m+c_{iter}\sqrt{m}$ and so
\begin{eqnarray}
    \mathcal{Q}(\mathcal{C}_{J,h})&\leq& 3+2m+2c_{pad}\sqrt{m}+\left(\frac{5}{3}-2\gamma\right)(1.413m+c_{iter}\sqrt{m})+\frac{14}{3}   \nonumber   \\
    &=& 2.356m +\sqrt{m}\left( 2c_{pad} + 0.252 c_{iter} \right) + \frac{23}{3} \label{eqn:qubit_CFS26_compress_h}  \\
    &\in& 2.356m + O(\sqrt{m}).     \nonumber
\end{eqnarray}

Therefore, similar to Equation \ref{eqn:tof_CFS26_div_clodd}, the heuristic Toffoli-count of Algorithm \ref{alg:jacobi_div} (JACOBI-SYMBOL-B) is obtained by adding Equations \ref{eqn:tof_nrd_clodd_I} and \ref{eqn:tof_CFS26_compress_h}.
\begin{eqnarray}
    \tcount^{of}\left( \widetilde{C_{J,h}} \right) &\leq& \tcount^{of}\left( NRes_1^{clodd} \right)+\tcount^{of} (\mathcal{C}_{J,h})    \nonumber   \\
    &\leq& 2nm+5.654m^2+m^{3/2}(0.002 c_{iter}+11.304 c_{pad}) +3n \nonumber    \\
    &&+m (20.66+8c_{iter}c_{pad}-2.83c_{iter}^2) 
    +\sqrt{m} ( 6.837 c_{iter} +8 c_{pad}  ) +14.667   \label{eqn:tof_CFS26_div_clodd_h}       \\
    &\in& 2nm +5.654m^2+O(n+m^{3/2})    \nonumber
\end{eqnarray}
and with similar reasoning as Equation \ref{eqn:qubit_tof_CFS26_div_clodd}, the heuristic qubit-count for Algorithm \ref{alg:jacobi_div} is at most
\begin{eqnarray}
    \mathcal{Q} \left( \widetilde{C_{J,h}} \right)&\leq& 2.356m +\sqrt{m}\left( 2c_{pad} + 0.252 c_{iter} \right) + \frac{23}{3}     \label{eqn:qubit_CFS26_div_clodd_h}  \\
    &\in& 2.356m + O(\sqrt{m}).     \nonumber
\end{eqnarray}

Hence, similar to Equations \ref{eqn:tof_factor_div} and \ref{eqn:qubit_tof_factor_mod_div} , the heuristic Toffoli-count of our factoring algorithm ( Algorithm \ref{alg:factor_jacobi}) is 
\begin{eqnarray}
    && 2\tcount^{of}\left( \widetilde{C_{J,h}} \right)+\tcount^{of}(QFT)    \nonumber   \\
    &\in& 4nm+11.308m^2+m^{3/2}(0.004 c_{iter}+22.608 c_{pad}) +6n \nonumber    \\
    &&+m (41.32+16c_{iter}c_{pad}-5.66c_{iter}^2) 
    +\sqrt{m} ( 13.674 c_{iter} +16 c_{pad} )  + O\left( m\left\lceil\log \frac{4m}{p_0}\right\rceil \right)  ;
    \label{eqn:tof_factor_div_h}    \\
    &\in& 4nm+11.308m^2+O(m^{3/2}+n);   \nonumber   
\end{eqnarray}
and the heuristic qubit-count is
\begin{eqnarray}
   && 2.356m +\sqrt{m}\left( 2c_{pad} + 0.252 c_{iter} \right) + \frac{23}{3}     \label{eqn:qubit_tof_factor_div_h}  \\
    &\in& 2.356m + O(\sqrt{m}).     \nonumber
\end{eqnarray}

In Table \ref{tab:tof_numerics} we have summarized the Toffoli-count at all the tested instances. We observe that compared to rigorous estimate, the Toffoli-count reduces by about 31-49\% and 17-44\% when $(c_{iter}, c_{pad})$ is $(2.4,2.3)$ and $(4,4)$, respectively. We have also assessed the algorithm runtime on fault-tolerant superconducting quantum architectures, using similar assumptions as in Section \ref{subsec:q_runtime}. Comparing with Figure \ref{fig:cl_vs_quantum_runtime}, at $m'=320$ and $\epsilon=1/8$ the heuristic total runtime is 28 min on the surface code architecture and 10 hr on the two-gross architecture, compared to 47.6 min and 17.1 hr for the rigorous estimate.


\section*{Acknowledgement}

We thank Alexandru Gheorghiu, Gregory D. Kahanamoku-Meyer, Seyoon Ragavan, Christopher Kang and Katherine Van Kirk for helpful discussions.

\section*{Use of generative AI}
OpenAI's ChatGPT was used to assist with proof of Lemmas 6-9, numerical sampling strategies, runtime calculations, and language editing. It has also been used to generate Figure 3. All AI-assisted material was reviewed and verified by the authors, who take full responsibility for the content of this work.

\section*{Author Contribution}

P.M. designed the quantum circuits, developed and analyzed the algorithms and did the logical resource estimates. P.R. performed the quantum runtime analysis. E.B.M. helped with optimization of the circuits, and generated the plot for classical simulation,  Figure~4 and~11. 
H.K. conceived the idea of this project, shaped the overall vision, helped with optimization of the circuits and developed the heuristics. All the authors contributed in preparation of the manuscript.

\bibliographystyle{alpha}
\bibliography{jacobi_ref}

\appendix

\section{Variants of NON-RES-DIV for classical dividend}
\label{app:non_res_div_variant}

In this section we describe different modifications of the NON-RES-DIV algorithm in \cite{2026_MGK}, that yields more efficient circuits in specific scenarios. In the following cases the dividend is classical and we are required to compute only the remainder, not the quotient. Here, we note that in this paper we take the parameter $m'=1$ in Algorithm 4 (NON-RES-DIV) of \cite{2026_MGK}. 

\subsection{Modular reduction for odd divisor}
\label{app:non_res_div_odd_divisor}

Here we describe NON-RES-DIV-clodd algorithm, that enables an in-place modular reduction when the dividend is \underline{\textbf{cl}}assical and the divisor is \underline{\textbf{odd}}. First, we give a brief description about the NON-RES-DIV algorithm in \cite{2026_MGK}.

NON-RES-DIV is an iterative algorithm, consisting of $k$ iterations, where $k$ is the bit-length of the dividend. In each iteration, an $(\ell+2)$-bit residue is computed, where $\ell$ is the bit-length of the divisor. This residue is computed by adding or subtracting the divisor from a minuend. The minuend in the first iteration is the first bit of the dividend pre-pended by $(\ell+1)$ zeros. From the next iteration the minuend is the last $(\ell+1)$ bits of the residue from the previous iteration, appended by the next significant bit of the dividend, that has not been a part of the computation yet. A final correction may be applied, depending on the positivity of the residue. The final residue is the remainder. 

For our purpose, since the dividend is classical, so in each iteration it can be uploaded by applying X gates to a qubit in $\ket{0}$ state. First we describe the classical procedure (NON-RES-DIV-clodd), whose pseudocode has been given in Algorithm \ref{alg:nonResDiv_clodd}. Suppose we want to divide a $k$-bit dividend, $N = (N_{k-1},\ldots, N_0)$, by an $\ell$-bit divisor, $D = (D_{\ell-1},\ldots, D_0)$. The underlying principle is the same as NON-RES-DIV algorithm in \cite{2026_MGK}. So we are not explaining that in detail. Rather, we explain how the bits that are originally intended to store quotient, are reset in this modified algorithm. 

\begin{algorithm}[H]
    \scriptsize
    \caption{NON-RES-DIV-clodd}
    \label{alg:nonResDiv_clodd}
            
    \KwIn{(i) An $k$-bit dividend $N = (N_{k-1},\ldots,N_0)$; (ii) an $\ell$-bit divisor $D = (D_{\ell-1},\ldots,D_0)$ such that $D_0=1$.}
    \KwOut{Remainder $R$.}

    $\ell'\leftarrow 1$ \;

    $B\leftarrow \left( 0^{\ell-\ell'+2} : N_{[k-1:k-\ell']}\right)$   \;

    $A\leftarrow (0:0:D)$   \;

    $B\leftarrow B-A$ \;

    \For{$i = 0,\ldots, k-\ell'-1 $}
    {
        $x \leftarrow N_{k-\ell'-i-1} $   \tcc*[f]{Next dividend bit} \;

        $y\leftarrow N_{k-\ell'-i}$    \tcc*[f]{Preceding dividend bit}    \;

        $z\leftarrow B_{\ell+1}$   \;

        $B\leftarrow ( B_{[\ell:0]}: x )$   \tcc*[f]{Append next dividend bit}  \;

        \eIf{ $z == 0$ }
        {
            $B\leftarrow B-A $   \;
        }
        {
            $B\leftarrow B+A $   \;
        }

        $z\leftarrow z\oplus B_1\oplus A_1\oplus y\oplus x$ \;
    }
    
    $z\leftarrow z\oplus B_{\ell+1} $ \;

    \If{ $z == 1$ }
    {
        $ B\leftarrow B+A  $   \;
    }

    $z\leftarrow z\oplus B_0\oplus 1\oplus N_0$ \;

    \textbf{return} $B_{[\ell-1:0]}$ as the remainder  \;

\end{algorithm}

$B$ and $A$ are $(\ell+2)$-bit registers storing intermediate values and the divisor (pre-pended by two 0s), respectively. At the end of the algorithm the last $\ell$ bits of $B$ store the remainder. We note that throughout the algorithm, the register $B$ stores the difference or sum (steps 3,10,12,18) in 2's complement form. This implies that its most significant bit, that is $B_{\ell+1}$ is the sign bit. If $B_{\ell+1}=0$ then the stored value is positive, else it is negative. Thus $z$, in step 7, acts as the sign bit of the signed remainder in register $B$. If $s$ is the signed remainder in $B$ before an iteration, then after steps 9-13, the signed remainder $s'$ in $B$ is,
\begin{eqnarray}
    s' = 2s+x-D+2zD.    \nonumber
\end{eqnarray}
Reducing modulo 4 we obtain
\begin{eqnarray}
    s'_1 = s_0\oplus (x-D)_1\oplus z.   \nonumber
\end{eqnarray}
If $D$ is odd and $x\in\{0,1\}$ then $(x-D)_1 = 1\oplus D_1\oplus x$. $s$ is obtained in the previous iteration by adding or subtracting $D$ with or from $B$, whose least significant bit is $y$. Since $D_0=1$, so $s_0 = 1\oplus y$. Therefore,
\begin{eqnarray}
    z = s'_1\oplus (1\oplus D_1\oplus x)\oplus (1\oplus y) = s_1'\oplus D_1\oplus y\oplus x.  \nonumber
\end{eqnarray}
This implies that $z$ is reset at step 14. 

Now, consider steps 16-20. If $s''$ is the signed integer in $B$ after step 15, then the final remainder, $r$, computed at step 18 is
\begin{eqnarray}
    r = s''+zD.   \nonumber
\end{eqnarray}
Reducing modulo 2 gives,
\begin{eqnarray}
    z = r_0 \oplus s_0''.   \nonumber
\end{eqnarray}
$s''$ has been obtained by adding/subtracting $D$ with/from $B$, whose leat significant bit is $N_0$. This implies that $s_0'' = 1\oplus N_0$, since $D_0=1$. So,
\begin{eqnarray}
    z = r_0 \oplus N_0\oplus 1, \nonumber
\end{eqnarray}
implying that it is reset at step 20.

\subsubsection*{A quantum circuit implementing NON-RES-DIV-clodd }

Now we describe a quantum circuit implementing Algorithm \ref{alg:nonResDiv_clodd}, assuming $\ell'=1$.  We allocate an $(\ell+2)$-qubit register, $A$, that stores $(0:0:D)$. We allocate another $(\ell+3)$-qubit register, $\widetilde{B} = (Z:B)$, initialized to all $\ket{0}$ state. The first qubit is intended to store $z$ and the last $\ell+2$ qubits work as register $B$, as described before. A quantum circuit can be constructed as follows.
\begin{enumerate}
    \item Apply $\X_{(B_0)}^{N_{k-1}}$.

    \item Apply $\sub^{(\ell+2)}\left( B, A \right)$.

    \item For $i = 0,\ldots, k-2$ :
    \begin{enumerate}
        \item Cyclically shift left register $\widetilde{B}$ such that state of $B_{\ell+1}$ is stored in qubit $Z$ and $B_0$ is in state $\ket{0}$.

        \item Apply $\X_{(B_0)}^{N_{k-\ell'-i-1}}$.

        \item Apply $\cAddSub^{(\ell+2)} \left(  B , A \right)$, controlled on qubit $Z$. Subtract when $\ket{Z}=\ket{0}$ and add when $\ket{Z}=\ket{1}$.

        \item Apply $\CNOT_{(B_1;Z)}\cdot \CNOT_{(A_1;Z)}$.

        \item Apply $\X_{(Z)}^c$, where $c = 0$ if $N_{k-\ell'-i-1}=N_{k-\ell'-i}$; else $c=1$.
    \end{enumerate}

    \item Apply $\CNOT_{ (B_{\ell+1};Z )}$.

    \item Apply $\cAdd^{(\ell+2)}\left( B, A \right)$ controlled on  qubit $Z$.

    \item Apply $\CNOT_{(B_0;Z)}$.

    \item Apply $\X_{(Z)}$ if $N_0=0$.
\end{enumerate}
SUB is a subtractor. As discussed in \cite{2026_MGK}, ctrl-AddSub can be implemented with an adder conjugated by CNOTs, and c-ADD can be implemented with COMP-N-SUB. The register $A$, storing the divisor remains unchanged at the end of the algorithm.

\paragraph{Resource estimates :} The gate-count of NON-RES-DIV-clodd is nearly the same as NON-RES-DIV, the difference arising from the CNOT gates required to reset qubit Z and the use of an $(\ell+2)$-qubit c-ADD at step 5, instead of an $\ell$-qubit one. As in \cite{2026_MGK} we have NON-RES-DIV-clodd circuits 1, 2 and 3, depending on the type of adder and COMP-N-SUB circuit used. In the following points we summarize the qubit and gate-counts for circuits 1 and 3, that optimize Toffoli-count and T-count, respectively. We do not explicitly estimate the resources for circuit-2 since we do not focus on optimizing the depth in this paper. The resource requirements of the adders and COMP-N-SUB circuits have been given in Section \ref{sec:prelim} and \cite{2026_MGK}, respectively. 

\begin{itemize}
    \item \textbf{Toffoli-count :} Using the adder in \cite{2010_TTK} and COMP-N-SUB-circuit-1, we have the following Toffoli-count of NON-RES-DIV-clodd circuit-1.
    \begin{eqnarray}
        \tcount^{of}(NRes_1^{clodd}) \leq k[2(\ell+2)-1]+3(\ell+2)-1 = 2k\ell+3(k+\ell)+5.  
        \label{eqn:tof_nrd_clodd_I}
    \end{eqnarray}

    \item \textbf{T-count :} Using the adder in \cite{2018_G} and COMP-N-SUB circuit-III, the T-count of NON-RES-DIV-clodd circuit-3 is as follows.
    \begin{eqnarray}
        \tcount(NRes_3^{clodd}) \leq k[ 4(\ell+2)-4 ] + 11(\ell+2) = 4k\ell+4k+11\ell+22.
        \label{eqn:t_nrd_clodd_III}
    \end{eqnarray}

    \item \textbf{CNOT-count :} For a Clifford+Toffoli implementation of NON-RES-DIV-clodd circuit-1, the CNOT-count is
    \begin{eqnarray}
        \n_{Tof}(NRes_1^{clodd}) &\leq& k[5(\ell+2)-5]+4(\ell+2)-5+(k-1)[3(\ell+2)+2]+2 \nonumber   \\
        &=& 8k\ell+13k+\ell-3.
        \label{eqn:cnot_tof_nrd_clodd}
    \end{eqnarray}
    For a Clifford+T implementation of NON-RES-DIV-clodd circuit-III, the CNOT-count is
    \begin{eqnarray}
        \n_T(NRes_3^{clodd}) &\leq&  k[16(\ell+2)-15]+19(\ell+2)-7+(k-1)[3(\ell+2)+2]+2     \nonumber   \\
        &=& 19k\ell+25k+16\ell+25.
        \label{eqn:cnot_t_nrd_clodd_III}
    \end{eqnarray}
    Here we assumed that we require 3 CNOTs per SWAP operation. 

    \item \textbf{Qubit-count :} We require $\ell+2$ qubits for register $A$ and $\ell+3$ qubits for register $\widetilde{B}$. So total qubit-count for a Clifford+Toffoli implementation is $2\ell+5$. Out of these 3 qubits are reset to their initial $\ket{0}$ states and hence can be regarded as ancilla.

    For a Clifford+T implemenetation, using the adder in \cite{2018_G} and COMP-N-SUB circuit-III we require additional $\ell+2$ ancilla qubits, that are reset to their initial states after each operation.
\end{itemize}

\subsection{Modular reduction for general divisor}
\label{app:non_res_div_less_qubit}

In this section we describe NON-RES-DIV-cl algorithm, a brief discussion of which has been provided in Section \ref{sec:prelim}. This is a modification of the NON-RES-DIV algorithm in \cite{2026_MGK}, when the dividend is classical and we are required to compute only the remainder. As in previous section, we have an $k$-bit dividend, $N = (N_{k-1},\ldots, N_0)$, and an $\ell$-bit divisor,  $D = (D_{\ell-1},\ldots, D_0)$. Here, without loss of generality, we assume that $k>\ell+1$; else we prepend enough zeros to the dividend such that this condition is satisfied.

We first implement the first $r$ iterations, using $(\ell+r+1)$ qubits in $\ket{0}$ state, where $r=\left\lceil\frac{k-\ell-1}{2}\right\rceil$. We copy the residue in another $(\ell+2)$ qubits. Then, we uncompute the $(\ell+r+1)$ qubits to their initial states. Next, we implement the remaining $(k-r)$ iterations, along with the final correction. The final residue is the remainder.  

 We allocate an $(\ell+2)$-qubit register, $A$, that stores $(0:0:D)$. We allocate another $(2\ell+r+3)$-qubit register, $B$, in all-$\ket{0}$ state. 
First, we implement a unitary $U^{(r)}$ on the last $(\ell+r+1)$-qubits of $B$ and $A$, in order to implement the first $r$ iterations of NON-RES-DIV. This unitary can be described as follows.
\begin{enumerate}
    \item \begin{enumerate}
        \item Apply $\X_{(B_{r-1})}^{N_{k-1}}$. 

        \item Apply $\sub^{(\ell+2)} \left( B_{[\ell+r:r-1]}, A \right)$.
    \end{enumerate}

    \item For $i=0,\ldots, r-2$:
    \begin{enumerate}
        \item Apply $\X_{(B_{\ell+r-i})}$.

        \item Apply $\X_{(B_{r-2-i})}^{N_{k-2-i}}$.

        \item Apply $\text{ctrl-AddSub}^{(\ell+2)} \left( B_{[\ell+r-1-i:r-2-i]}, A \right) $, controlled on $B_{\ell+r-i}$.
    \end{enumerate}
\end{enumerate} 

Now, we describe the complete circuit for NON-RES-DIV-cl algorithm.

\begin{enumerate}
    \item Apply $U^{(r)}$ on $B_{[\ell+r:0]}$ and $A$.

    \item For $i=\ell+1,\ldots,0$: Apply $\CNOT_{(i;\ell+r+1+i)}$.

    \item Apply $U^{(r)^{\dagger}}$ on $B_{[\ell+r:0]}$ and $A$.

    \item For $i=0, \ldots, k-r-1:$
    \begin{enumerate}
        \item Apply $\X_{ B_{2\ell+r+2-i} }$.

        \item  Apply $\X_{(B_{\ell+r-i})}^{N_{k-r-1-i}}$.

        \item Apply $\text{ctrl-AddSub}^{(\ell+2)} \left( B_{[2\ell+r+1-i:\ell+r-i]}, A \right) $, controlled on $B_{2\ell+r+2-i}$.
    \end{enumerate}

    \item Apply $\X_{(B_{2\ell+2r-k+2})}$.

    \item Apply $\cAdd^{(\ell)} \left( B_{ [2\ell+2r-k:\ell+2r-k+1] } , A_{[\ell-1:0]} \right) $ controlled on $B_{2\ell+2r-k+1}$.
\end{enumerate}
In step 1, we implement the first $r$ iterations of NON-RES-DIV. Then we copy the residue to the first $\ell+2$ qubits of register $B$, in step 2. In step 3, we uncompute all other qubits by applying the circuit of $U^{(r)}$ in reverse order. In steps 4-6 we implement the remaining $k-r$ iterations of NON-RES-DIV. At the end of operations, the remainder is stored in qubits $B_{ [2\ell+2r-k:\ell+2r-k+1] }$. The state of register $A$ remains unchanged.

\paragraph{Resource estimates:} Each $U^{(r)}$ requires $(r-1)$ ctrl-AddSub and 1 adder. So, to implement the complete division circuit, we require $2+2(r-1)+(k-r)=k+r$ adders acting on $(\ell+2)$ bit integers, and one COMP-N-SUB acting on $\ell$-bit integers. Here we note that we require $2(\ell+2)$ CNOTs for each ctrl-AddSub.

Again, as in \cite{2026_MGK} we have NON-RES-DIV-cl circuits 1, 2 and 3, depending on the type of adder and COMP-N-SUB circuit used. In the following points we summarize the qubit and gate-counts for circuits 1 and 3, that optimize Toffoli-count and T-count, respectively. We do not explicitly estimate the resources for circuit-2 since we do not focus on optimizing the depth in this paper. 

\begin{itemize}
    \item \textbf{Toffoli-count:} For NON-RES-DIV-cl circuit 1, using the adder in \cite{2010_TTK} and COMP-N-SUB circuit I \cite{2026_MGK}, the Toffoli-count is at most
    \begin{eqnarray}
       \tcount^{of}(NRes_1^{cl}) &\leq& (k+r)(2\ell+3)+(3\ell-1) \nonumber\\
       &=& 2\ell\left( k+\left\lceil \frac{k-\ell-1}{2} \right\rceil \right)+3\left( k+\ell+\left\lceil \frac{k-\ell-1}{2} \right\rceil \right) -1    \nonumber   \\
        &\leq& \ell(3k-\ell)+\frac{ 9k+5\ell+1 }{2}.
        \label{eqn:tof_nrd_I}
    \end{eqnarray}

    \item \textbf{T-count:} The number of T gates required for the various circuits is at most the following.
    \begin{eqnarray}
        \text{Circuit 1:}\quad \tcount(NRes_1^{cl}) &\leq& 7\ell(3k-\ell)+\frac{7( 9k+5\ell+1 )}{2} \label{eqn:t_nrd_I}    \\
       \text{Circuit 3:}\quad  \tcount(NRes_3^{cl})&\leq& 4(k+r)(\ell+1)+11\ell \nonumber\\
       &=& 4(\ell+1) \left( k+\left\lceil \frac{k-\ell-1}{2} \right\rceil \right) +11\ell    \nonumber\\
        &\leq& 2\ell(3k-\ell)+6k+11\ell+2  \label{eqn:t_nrd_III}
    \end{eqnarray}
 
    \item \textbf{CNOT-count:} For a Clifford+Toffoli implementation of NON-RES-DIV-cl circuit 1, the CNOT-count is at most
    \begin{eqnarray}
      \n_{Tof}(NRes_1^{cl}) &\leq& (k+r)(5\ell+5)+2(\ell+2)(k+r-2)+4\ell-5   \nonumber \\
       &\leq& \frac{7\ell(3k-\ell)}{2} +\frac{27k-2\ell-17}{2}  .  \label{eqn:cnot_tof_nrd_I}
    \end{eqnarray}
    For a Clifford+T implementation of the various NON-RES-DIV-cl circuits, the CNOT count is at most the following.
    \begin{eqnarray}
        \text{Circuit 1:}\quad \n_T(NRes_1^{cl})&\leq& (k+r)(19\ell+26)+2(\ell+2)(k+r-2)+25\ell-12  \nonumber \\
        &\leq& \frac{21\ell(3k-\ell)}{2}+45k+\frac{33\ell}{2}-5  \label{eqn:cnot_t_nrd_I}    \\
        \text{Circuit 3:} \quad \n_T(NRes_3^{cl})&\leq& (k+r)(16\ell+17)+2(\ell+2)(k+r-2)+19\ell-7  \nonumber \\
        &\leq& 9\ell(3k-\ell)+\frac{63k+27\ell-9}{2}   \label{eqn:cnot_t_nrd_III}
    \end{eqnarray}

    \item \textbf{Qubit-count:} Registers $A$ and $B$ consist of $(\ell+2)$ and $(2\ell+r+3)$ qubits respectively. So, for NON-RES-DIV-cl circuit 1, the number of qubits required is
    \begin{eqnarray}
        (\ell+2)+(2\ell+r+3) = 3\ell+r+5 \leq \frac{k+5\ell+11}{2}.
    \end{eqnarray}
    For NON-RES-DIV-cl circuit 3, we require additional $(\ell+1)$ ancilla qubits that are restored to their initial states after the operation of each adder and COMP-N-SUB circuit III. For both circuit 1 and 3, register $A$ is restored to its initial state, that has two ancilla qubits in the $\ket{0}$ state. 
\end{itemize}

\section{Compression circuit}
\label{app:compress_ckt}

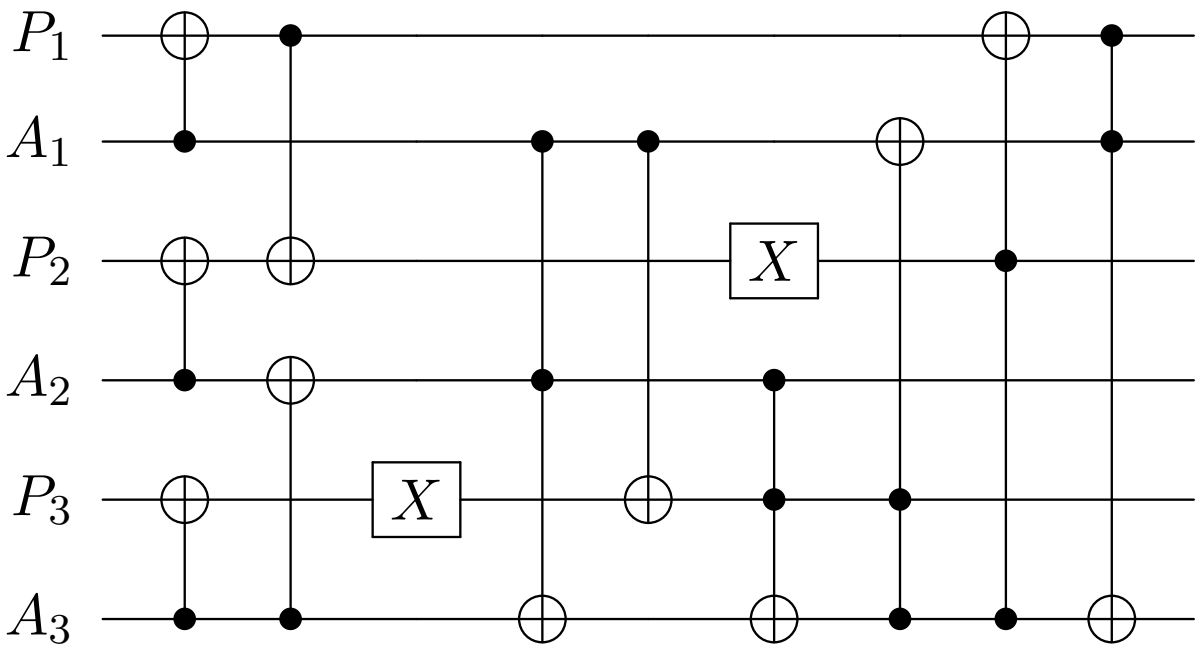
\begin{figure}[h]
    \centering
    \hspace{1mm}
    \Qcircuit @C=1em @R=1em{
     \lstick{P_1} &\targ &\ctrl{2} &\qw &\qw &\qw &\qw &\qw &\targ &\ctrl{1} &\qw   \\
     \lstick{A_1} &\ctrl{-1} &\qw &\qw &\ctrl{2} &\ctrl{3} &\qw &\targ &\qw &\ctrl{4} &\qw   \\
     \lstick{P_2} &\targ &\targ &\qw &\qw &\qw &\gate{X} &\qw &\ctrl{-2} &\qw &\qw   \\
     \lstick{A_2} &\ctrl{-1} &\targ &\qw &\ctrl{2} &\qw &\ctrl{1} &\qw &\qw &\qw &\qw   \\
     \lstick{P_3} &\targ &\qw &\gate{X} &\qw &\targ &\ctrl{1} &\ctrl{-3} &\qw &\qw &\qw   \\
     \lstick{A_3} &\ctrl{-1} &\ctrl{-2} &\qw &\targ &\qw &\targ &\ctrl{-1} &\ctrl{-3} &\targ &\qw
     }
    \caption{ "Compression circuit", as referred to in \cite{2026_S}. }
    \label{fig:compress_ckt}
\end{figure}

In this section, we give a proof of correctness of the "compression circuit", as given in Figure 1 of \cite{2026_S}. We have reproduced the circuit in Figure \ref{fig:compress_ckt}. There are 6 qubits, labeled $P_i$ and $A_i$, for $i=1,2,3$.
The circuit can be constructed using the following procedure.
\begin{enumerate}
    \item For $i=1,2,3$: Apply $\CNOT_{(A_i;P_i)}$.

    \item Apply $\CNOT_{(P_1;P_2)}\cdot\CNOT_{(A_3;A_2)}$.

    \item Apply $\X_{(P_3)}$.

    \item Apply $\tof_{(A_1,A_2;A_3)}$.

    \item Apply $\CNOT_{(A_1;P_3)}$.

    \item Apply $\X_{(P_2)}\cdot\tof_{(A_2,P_3;A_3)}$.

    \item Apply $\tof_{(P_3,A_3;A_1)}$.

    \item Apply $\tof_{(A_3,P_2;P_1)}$.

    \item Apply $\tof_{(P_1,A_1;A_3)}$.
\end{enumerate}

\paragraph{Correctness:} We denote the variables stored in qubit $Q$ as $q$. Our aim is to show that after the execution of the above circuit the state of qubit $A_3$ is $\ket{0}$. The initial state of the circuit is as follows.
\begin{eqnarray}
    \ket{p_1}_{P_1}\ket{a_1}_{A_1}\ket{p_2}_{P_2}\ket{a_2}_{A_2}\ket{p_3}_{P_3}\ket{a_3}_{A_3}  \nonumber
\end{eqnarray}
We track the changes in the state of the qubits, after each step.
\begin{enumerate}
    \item After applying the CNOT gates, the state is
    \begin{eqnarray}
        \ket{a_1\oplus p_1}_{P_1}\ket{a_1}_{A_1}\ket{a_2\oplus p_2}_{P_2}\ket{a_2}_{A_2}\ket{a_3\oplus p_3}_{P_3}\ket{a_3}_{A_3}.   \nonumber
    \end{eqnarray}

    \item After applying the CNOT gates at step 2, the state is 
    \begin{eqnarray}
        \ket{a_1\oplus p_1}_{P_1}\ket{a_1}_{A_1}\ket{a_1\oplus a_2\oplus p_1\oplus p_2}_{P_2}\ket{a_2\oplus a_3}_{A_2}\ket{a_3\oplus p_3}_{P_3}\ket{a_3}_{A_3}.   \nonumber
    \end{eqnarray}

    \item After applying the X gate at step 3, the state is
    \begin{eqnarray}
        \ket{a_1\oplus p_1}_{P_1}\ket{a_1}_{A_1}\ket{a_1\oplus a_2\oplus p_1\oplus p_2}_{P_2}\ket{a_2\oplus a_3}_{A_2}\ket{1\oplus a_3\oplus p_3}_{P_3}\ket{a_3}_{A_3}.   \nonumber
    \end{eqnarray}

    \item After applying $\tof_{(A_1,A_2;A_3)}$, the state is
    \begin{eqnarray}
        \ket{a_1\oplus p_1}_{P_1}\ket{a_1}_{A_1}\ket{a_1\oplus a_2\oplus p_1\oplus p_2}_{P_2}\ket{a_2\oplus a_3}_{A_2}\ket{1\oplus a_3\oplus p_3}_{P_3}\ket{ a_3\oplus a_1a_2\oplus a_1a_3 }_{A_3}.   \nonumber
    \end{eqnarray}

    \item After applying the CNOT gate, the state is
    \begin{eqnarray}
        \ket{a_1\oplus p_1}_{P_1}\ket{a_1}_{A_1}\ket{a_1\oplus a_2\oplus p_1\oplus p_2}_{P_2}\ket{a_2\oplus a_3}_{A_2}\ket{1\oplus a_1\oplus a_3\oplus p_3}_{P_3}\ket{ a_3\oplus a_1a_2\oplus a_1a_3 }_{A_3}.   \nonumber
    \end{eqnarray}

    \item The state of qubit $A_3$ after applying the Toffoli gate is
    \begin{eqnarray}
       && a_3\oplus a_1a_2\oplus a_1a_3 \oplus (a_2\oplus a_3)(1\oplus a_1\oplus a_3\oplus p_3) \nonumber \\
       &=& a_2\oplus a_3\oplus a_2a_3\oplus a_2p_3\oplus a_3p_3.    \nonumber
    \end{eqnarray}
    
    The state after applying the gates at step 6 is
    \begin{eqnarray}
         &&\ket{a_1\oplus p_1}_{P_1}\ket{a_1}_{A_1}\ket{1\oplus a_1\oplus a_2\oplus p_1\oplus p_2}_{P_2}\ket{a_2\oplus a_3}_{A_2}   \nonumber \\
         &&\cdot \ket{1\oplus a_1\oplus a_3\oplus p_3}_{P_3}\ket{ a_2\oplus a_3\oplus a_2a_3\oplus a_2p_3\oplus a_3p_3 }_{A_3}.   \nonumber
    \end{eqnarray}

    \item The state of qubit $A_1$ after applying the Toffoli gate is
    \begin{eqnarray}
        && a_1 \oplus (1\oplus a_1\oplus a_3\oplus p_3)( a_2\oplus a_3\oplus a_2a_3\oplus a_2p_3\oplus a_3p_3 ) \nonumber \\
        &=& a_1\oplus a_2\oplus a_1a_2\oplus a_2a_3\oplus a_1a_3\oplus a_1a_2a_3\oplus a_2p_3\oplus a_1a_2p_3\oplus a_1a_3p_3   \nonumber \\
        &=& (a_1\oplus a_2)(a_1\oplus a_3)\oplus a_2\oplus a_1a_2a_3\oplus a_2p_3 \oplus a_1a_2p_3\oplus a_1a_3p_3  \nonumber   \\
        &:=& f_7(A_1)\qquad [\text{Let}]    \nonumber 
    \end{eqnarray}
    Thus the state of the circuit after step 7 is
    \begin{eqnarray}
        &&\ket{a_1\oplus p_1}_{P_1}\ket{ f_7(A_1) }_{A_1}\ket{1\oplus a_1\oplus a_2\oplus p_1\oplus p_2}_{P_2}\ket{a_2\oplus a_3}_{A_2}   \nonumber \\
         &&\cdot \ket{1\oplus a_1\oplus a_3\oplus p_3}_{P_3}\ket{ a_2\oplus a_3\oplus a_2a_3\oplus a_2p_3\oplus a_3p_3 }_{A_3}.   \nonumber
    \end{eqnarray}

    \item The state of qubit $P_1$ after step 8 is
    \begin{eqnarray}
       && a_1\oplus p_1 \oplus ( 1\oplus a_1\oplus a_2\oplus p_1\oplus p_2 )( a_2\oplus a_3\oplus a_2a_3\oplus a_2p_3\oplus a_3p_3 )    \nonumber\\
       &=& (a_1\oplus a_2)(a_1\oplus a_3) \oplus p_3(a_1\oplus a_2)(a_1\oplus a_3)\oplus (p_1\oplus p_2)(a_2\oplus a_3)(a_2\oplus p_3)  \nonumber \\
       &&\oplus a_3(p_1\oplus p_2\oplus p_3)\oplus a_1p_3 \oplus a_1a_2a_3\oplus a_3\oplus p_1 \nonumber \\
       &:=& f_8(P_1)\qquad [\text{Let}] \nonumber
    \end{eqnarray}
So state of the circuit after step 8 is
\begin{eqnarray}
    &&\ket{ f_8(P_1) }_{P_1}\ket{ f_7(A_1) }_{A_1}\ket{1\oplus a_1\oplus a_2\oplus p_1\oplus p_2}_{P_2}\ket{a_2\oplus a_3}_{A_2}   \nonumber \\
         &&\cdot \ket{1\oplus a_1\oplus a_3\oplus p_3}_{P_3}\ket{ a_2\oplus a_3\oplus a_2a_3\oplus a_2p_3\oplus a_3p_3 }_{A_3}.   \nonumber
\end{eqnarray}

\item In the final step we apply $\tof_{(P_1,A_1;A_3)}$. We only require the state of qubit $A_3$, which becomes
\begin{eqnarray}
    f_7(A_1)f_8(P_1) \oplus a_2\oplus a_3\oplus a_2a_3\oplus a_2p_3\oplus a_3p_3:= f_7(A_1)f_8(P_1)\oplus f_7(A_3):= f_9(A_3). \nonumber
\end{eqnarray}
\end{enumerate}
At this point, we compute the state of $A_3$ in a case-by-case basis. The pairs $(p_i,a_i)$ can take the values $(0,0)$, $(1,0)$ or $(1,1)$. We note that for each of these possible values $a_i\conj{p_i}=0$.
We recall
\begin{eqnarray}
    f_7(A_3) &=& a_2\oplus a_3\oplus a_2a_3\oplus a_2p_3\oplus a_3p_3   \nonumber \\
    f_7(A_1) &=& a_1 \oplus (1\oplus a_1\oplus a_3\oplus p_3)( a_2\oplus a_3\oplus a_2a_3\oplus a_2p_3\oplus a_3p_3 )   \nonumber\\
    f_8(P_1) &=&  a_1\oplus p_1 \oplus ( 1\oplus a_1\oplus a_2\oplus p_1\oplus p_2 )( a_2\oplus a_3\oplus a_2a_3\oplus a_2p_3\oplus a_3p_3 )    \nonumber
\end{eqnarray}

\textbf{Case I:} Let $p_3=a_3=0$. Then,
\begin{eqnarray}
    f_7(A_3) &=& a_2    \nonumber \\
    f_7(A_1) &=& a_1\oplus a_2\oplus a_1a_2 \nonumber \\
    f_8(P_1) &=& a_1\oplus a_1a_2\oplus p_1\oplus a_2p_1\oplus a_2p_2   \nonumber \\
    f_9(A_3) &=& a_2\oplus ( a_1\oplus a_2\oplus a_1a_2 )( a_1\oplus a_1a_2\oplus p_1\oplus a_2p_1\oplus a_2p_2 )   \nonumber \\
    &=& a_2\oplus a_2p_2 \oplus a_1 \oplus a_1p_1 \oplus a_1a_2 \oplus a_1a_2p_1    \nonumber \\
    &=& a_2\conj{p_2} \oplus a_1\conj{p_1} \oplus a_2a_1\conj{p_1}  = 0 \nonumber
\end{eqnarray}
Hence the final state of $A_3$ is $\ket{0}$.

\textbf{Case II:} Let $p_3=a_3=1$. Then,
\begin{eqnarray}
    f_7(A_3) &=& a_2    \nonumber \\
    f_7(A_1) &=& a_1\oplus a_2\oplus a_1a_2 \nonumber \\
    f_8(P_1) &=& a_1\oplus a_1a_2\oplus p_1\oplus a_2p_1\oplus a_2p_2   \nonumber \\
    f_9(A_3) &=& 0 \qquad [\text{Similar to Case I}]    \nonumber
\end{eqnarray}
Hence the final state of $A_3$ is $\ket{0}$.

\textbf{Case III:} Let $p_3=1; a_3=0$. Then,
\begin{eqnarray}
    f_7(A_3) &=& 0    \nonumber \\
    f_7(A_1) &=& a_1 \nonumber \\
    f_8(P_1) &=& a_1\oplus p_1   \nonumber \\
    f_9(A_3) &=& a_1(a_1\oplus p_1) = a_1\oplus a_1p_1 = a_1\conj{p_1} = 0  \nonumber
\end{eqnarray}
Hence the final state of $A_3$ is $\ket{0}$.

\paragraph{Resource estimates:} We require 5 Toffoli, 6 CNOT gates.

\section{Implementation of JACOBI-SYMBOL-B for general $x$}
\label{app:jacobi_B_general}

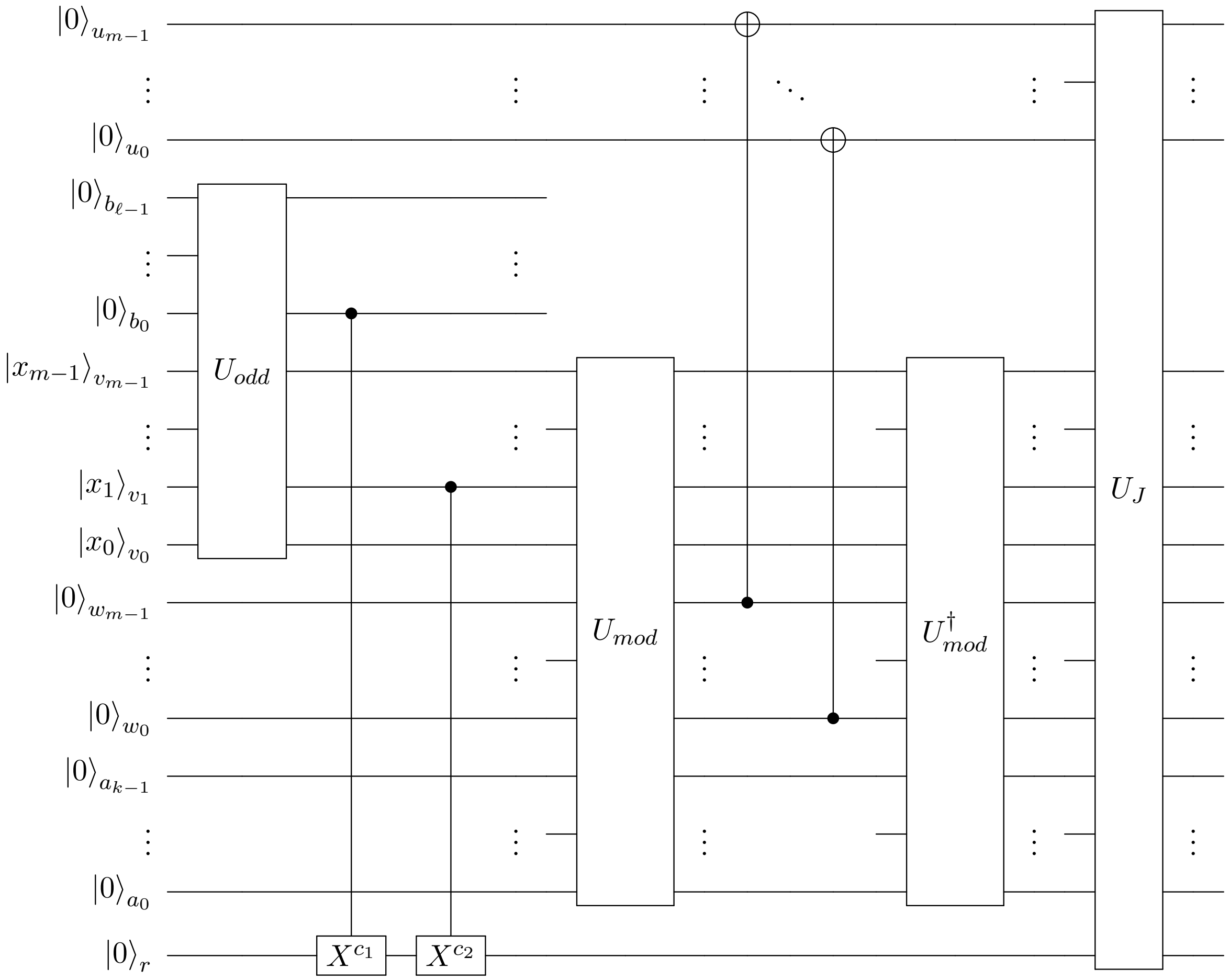
\begin{figure}[!htbp]
    \centering
    \hspace{2cm}
    \Qcircuit @C=1em @R=1em{
    \lstick{\ket{0}_{u_{m-1}}} &\qw &\qw &\qw &\qw &\qw &\qw &\qw &\targ &\qw &\qw &\qw &\qw &\qw &\qw &\multigate{16}{U_J} &\qw &\qw \\
    \lstick{\vdots} & & & &\vdots & & &\vdots & &\ddots & & & &\vdots & &\ghost{U_J} &\vdots &  \\
    \lstick{\ket{0}_{u_0}} &\qw &\qw &\qw &\qw &\qw &\qw &\qw &\qw &\qw &\targ &\qw &\qw &\qw &\qw &\ghost{U_J} &\qw &\qw  \\
    \lstick{\ket{0}_{b_{\ell-1}}} &\multigate{6}{U_{odd}} &\qw &\qw &\qw &\qw & & & & & & & & & &    \\
    \lstick{\vdots} &\ghost{U_{odd}} & & &\vdots & & & & & & & & & & &    \\
    \lstick{\ket{0}_{b_0}} &\ghost{U_{odd}} &\ctrl{11} &\qw &\qw &\qw & & & & & & & & & &  \\
    \lstick{\ket{x_{m-1}}_{v_{m-1}} } &\ghost{U_{odd}} &\qw &\qw &\qw &\qw &\multigate{9}{U_{mod}} &\qw &\qw &\qw &\qw &\qw &\multigate{9}{U_{mod}^{\dagger}} &\qw &\qw &\ghost{U_J} &\qw &\qw    \\
    \lstick{\vdots} &\ghost{U_{odd}} & & &\vdots & &\ghost{U_{mod}} &\vdots & & & & &\ghost{U_{mod}^{\dagger}} &\vdots & &\ghost{U_J} &\vdots &  \\
    \lstick{\ket{x_1 }_{v_1} } &\ghost{U_{odd}} &\qw &\ctrl{8} &\qw &\qw &\ghost{U_{mod}} &\qw &\qw &\qw &\qw &\qw &\ghost{U_{mod}^{\dagger}} &\qw &\qw &\ghost{U_J} &\qw &\qw   \\
    \lstick{\ket{x_0 }_{v_0 } } &\ghost{U_{odd}} &\qw &\qw &\qw &\qw &\ghost{U_{mod}} &\qw &\qw &\qw &\qw &\qw &\ghost{U_{mod}^{\dagger}} &\qw &\qw &\ghost{U_J} &\qw &\qw  \\
    \lstick{\ket{0}_{w_{m-1}}} &\qw &\qw &\qw &\qw &\qw &\ghost{U_{mod}} &\qw &\ctrl{-10} &\qw &\qw &\qw &\ghost{U_{mod}^{\dagger}} &\qw &\qw &\ghost{U_J} &\qw &\qw  \\
    \lstick{\vdots} & & & &\vdots & &\ghost{U_{mod}} &\vdots & & & & &\ghost{U_{mod}^{\dagger}} &\vdots & &\ghost{U_J} &\vdots &   \\
    \lstick{\ket{0}_{w_0}} &\qw &\qw &\qw &\qw &\qw &\ghost{U_{mod}} &\qw &\qw &\qw &\ctrl{-10} &\qw &\ghost{U_{mod}^{\dagger}} &\qw &\qw &\ghost{U_J} &\qw &\qw     \\
    \lstick{\ket{0}_{a_{k-1}}} &\qw &\qw &\qw &\qw &\qw &\ghost{U_{mod}} &\qw &\qw &\qw &\qw &\qw &\ghost{U_{mod}^{\dagger}} &\qw &\qw &\ghost{U_J} &\qw &\qw  \\
    \lstick{\vdots} & & & &\vdots & &\ghost{U_{mod}} &\vdots & & & & &\ghost{U_{mod}^{\dagger}} &\vdots & &\ghost{U_J} &\vdots &   \\
    \lstick{\ket{0}_{a_0}} &\qw &\qw &\qw &\qw &\qw &\ghost{U_{mod}} &\qw &\qw &\qw &\qw &\qw &\ghost{U_{mod}^{\dagger}} &\qw &\qw &\ghost{U_J} &\qw &\qw   \\
    \lstick{\ket{0}_r} &\qw &\gate{X^{c_1}} &\gate{X^{c_2}} &\qw &\qw &\qw &\qw &\qw &\qw &\qw &\qw &\qw &\qw &\qw &\ghost{U_J} &\qw &\qw
     }
    \caption{ A quantum circuit for implementing JACOBI-SYMBOL-B algorithm, for general $x$. The qubit $r$ stores approximate Jacobi symbol. Modification to compute the complete Jacobi symbol has been explained in main text. $c_1=1$ if $N\mod 8\equiv 3$ or $5$; else it is $0$. $c_2=1$ if $N\mod 4\equiv 3$; else it is $0$. Qubits $b_{\ell-1},\ldots, b_0$ do not participate in further computation after $U_{odd}$. $U_{mod}$ is implemented using NON-RES-DIV or NON-RES-DIV-cl algorithm. Additional qubits may be required to implement $U_J$. These have not been shown, for convenience.   }
    \label{fig:jacobi_symbol_B}
\end{figure}

In this section we describe a quantum circuit that implements JACOBI-SYMBOL-B ( Algorithm \ref{alg:jacobi_div} ), for general $x$. We allocate two $m$-qubit registers - $u = (u_{m-1},\ldots,u_0)$ and $v = (v_{m-1},\ldots,v_0)$. We store the $m$-bit integer $x = (x_{m-1},\ldots,x_0)$ in register $v$. Register $u$, initialized to $\ket{0}^{\otimes m}$ state, is meant to store $N\mod x$. A qubit $r$, initialized in state $\ket{0}$, is assigned to store the approximate Jacobi symbol. After applying $U_{mod}$ the remainder $N\mod x$ is stored in an $m$-qubit register $w = (w_{m-1},\ldots,w_0)$. This register is part of the extra qubits required to implement $U_{mod}$. Each of these extra qubits are initialized to $\ket{0}$ state. 
As explained in Section \ref{sec:jacobi_symbol}, for our purpose we need to compute $j_x(N)$, that is equal to $\legendre{x}{N}$ only when $\gcd(x,N)=1$. So, one qubit suffices for us. The complete circuit can be described as follows.
\begin{enumerate}
    \item Apply $U_{odd}$ on registers $v$ and $b = (b_{\lceil\log m\rceil-1  },\ldots, b_0)$, where the latter stores in binary, the number of trailing zeros in the binary representation of $x$. 

    \item If $N\mod 4\equiv 3$ then apply $\CNOT_{x_1;r}$. If $N\mod 8\equiv 3$ or 5 the apply $\CNOT_{b_0;r}$.

    \item Apply $U_{mod}$ on register $v$ and required amount of extra qubits, including register $w$. 

    \item For $i=m-1,\ldots,0$: Apply $\CNOT_{w_i;u_i}$.

    \item Apply $U_{mod}^{\dagger}$ on the same qubits as in step 2.

    \item Apply $U_J$ on registers $u$, $v$, qubit $r$, and required amount of additional qubits (including the ancilla from the previous steps).
\end{enumerate}
The unitary $U_{odd}$ in step 1 counts $s$, the number of trailing zeros of $x$ and then computes $x/2^s$ in-place. An implementing circuit for it has been described in Appendix \ref{app:Uodd}. $N\mod 4$ and $N\mod 8$ are known classically. So the two CNOTs at step 2, are applied to flip the state of qubit $r$, conditioned on these values. Then $U_{mod}$ is applied on register $v$, storing $x$, and few other qubits, initialized to $\ket{0}$ state. $U_{mod}$ can be implemented with NON-RES-DIV or NON-RES-DIV-cl algorithm. So at step 3, $N\mod x$ gets computed on the $m$-qubit register $w$. It is copied to the $u$ register at step 4. State of register $v$ remains unchanged. Then at step 5, $U_{mod}^{\dagger}$ is applied to reset all qubits, except register $v$, to their initial $\ket{0}$ state. These ancilla qubits can be used in step 6 to compute $j_x(N\mod x)$, by applying the unitary $U_J$ on the $m$-qubit registers $u$, $v$, and qubit $r$. An illustration of the complete circuit has been given in Figure \ref{fig:jacobi_symbol_B}.

For convenience, when the circuit described above implements $U_{mod}$ with the NON-RES-DIV algorithm, it is referred to by $\widetilde{\mathcal{C}_J'}$. If NON-RES-DIV-cl algorithm is used, then it is referred to by $\widetilde{\mathcal{C}_J''}$. 
Hence, the resource estimates for either of these circuits is approximately the sum of the estimates for $\mathcal{C}_J$ (from Section \ref{subsec:CFS26}, but applied for $m$-bit integers), any circuit implementing $U_{odd}$ (Appendix \ref{app:Uodd}, for $m$-bit integers), and twice the estimates for any circuit implementing $U_{mod}$ (Section \ref{prelim:modNonResDiv} and Appendix \ref{app:non_res_div_less_qubit}, for $n$-bit dividend and $m$-bit divisor ). 

\subsubsection*{Clifford+Toffoli implementation}

In this case, we prefer those constructions that optimize Toffoli-count. Specifically, for NON-RES-DIV and NON-RES-DIV-c algorithms we consider circuit-1. $N_{I,m}$ is the number of iterations of steps 2-17 of Algorithm \ref{alg:jacobi_CFS26}, when working with $m$-bit integers. As discussed in Section \ref{subsec:CFS26}, we have $N_{I,m}\leq 2m$.

\underline{\emph{Toffoli-count:}} From Equations \ref{eqn:tof_Uodd}, \ref{eqn:NRes_1_tof} and \ref{eqn:tof_CFS26_compress}, we obtain the following Toffoli-count.
\begin{eqnarray}
    \tcount^{of}\left( \widetilde{\mathcal{C}_J'} \right) &\leq& \tcount^{of}(U_{odd}) + 2\tcount^{of}(NRes_1)+\tcount^{of}(\mathcal{C}_J)   \nonumber   \\
    &\leq&  4nm + 8mN_{I,m} + \left( m+2^{\lceil\log m\rceil} \right)\lceil\log m\rceil + 6n+4m+5\left\lfloor\frac{N_{I,m} }{3}\right\rfloor    \label{eqn:tof_CFS26_div}   \nonumber
\end{eqnarray}

From Equations \ref{eqn:tof_Uodd}, \ref{eqn:tof_nrd_I} and \ref{eqn:tof_CFS26_compress}, we obtain the following Toffoli-count.
\begin{eqnarray}
    \tcount^{of}\left( \widetilde{\mathcal{C}_{J}'' } \right) &\leq& \tcount^{of}(U_{odd}) + 2\tcount^{of}(NRes_1^{cl})+\tcount^{of}(\mathcal{C}_J) \nonumber\\
    &\leq& 6nm-2m^2+8mN_{I,m} + \left( m+2^{\lceil\log m\rceil} \right)\lceil\log m\rceil +9n+3m+5\left\lfloor\frac{N_{I,m} }{3}\right\rfloor+3   \label{eqn:tof_CFS26_mod_div} \nonumber
\end{eqnarray}

\underline{\emph{CNOT-count:}} From Equations \ref{eqn:cnot_tof_Uodd}, \ref{eqn:NRes_1_cnot_tof} and \ref{eqn:cnot_tof_CFS26_compress}, the CNOT-count is as follows.
\begin{eqnarray}
    \n_{Tof}\left( \widetilde{\mathcal{C}_J'} \right) &\leq& \n_{Tof}(U_{odd}) + 2\n_{Tof}(NRes_1)+\n_{Tof}(\mathcal{C}_J)   \nonumber\\
    &\leq& 10nm+(16m-13)N_{I,m}+ \left( 2m+2^{\lceil\log m\rceil} \right)\lceil\log m\rceil + 10n+4m+6\left\lfloor\frac{N_{I,m} }{3}\right\rfloor   \label{eqn:cnot_tof_CFS26_div}  \nonumber
\end{eqnarray}

From Equations \ref{eqn:cnot_t_Uodd}, \ref{eqn:cnot_tof_nrd_I} and \ref{eqn:cnot_tof_CFS26_compress}, the CNOT-count is as follows.
\begin{eqnarray}
    \n_{Tof}\left( \widetilde{\mathcal{C}_{J}'' } \right) &\leq& \n_T(U_{odd}) + 2\n_{Tof}(NRes_1^{cl})+\n_{Tof}(\mathcal{C}_J) \nonumber   \\
    &\leq& 7m(3n-m)+(16m-13)N_{I,m} + \left( 2m+2^{\lceil\log m\rceil} \right)\lceil\log m\rceil +27n-6m+6\left\lfloor\frac{N_{I,m} }{3}\right\rfloor   \label{eqn:cnot_tof_CFS26_mod_div}  \nonumber
\end{eqnarray} 

\underline{\emph{Qubit-count:}} We require $\lceil\log m\rceil$ garbage qubits to implement $U_{odd}$. To implement NON-RES-DIV we require $(n+m+3)$ qubits (including register $w$), in addition to register $v$, that stores the divisor. After division, the remainder is copied to register $u$. After uncomputing (applying $U_{mod}^{\dagger}$), we have $(n+m+3)$ ancilla qubits that can be re-used in later steps. Next, $U_J$ is applied to compute $j_x(N\mod x)$, where $x$ and $N\mod x$ are the values stored in registers $v$ and $u$, respectively. We require $5\left\lfloor\frac{N_{I,m} }{3}\right\rfloor+2(N_{I,m} \%3)$ garbage qubits, and for this we can re-use the ancilla from the previous steps. Additionally, we require 2 ancilla qubits for $U_J$. So, including the $m$-qubit registers $u$, $v$ and qubit $r$, total number of qubits required is
\begin{eqnarray}
  \q_{Tof}(\widetilde{\mathcal{C}_J'}) &=&  2m+1+5\left\lfloor\frac{N_{I,m} }{3}\right\rfloor+2(N_{I,m}\%3) +\lceil\log m\rceil  \nonumber\\
  &&+\max\left\{ 2, (n+m+3)-5\left\lfloor\frac{N_{I,m} }{3}\right\rfloor-2(N_{I,m}\%3) \right\}.   \label{eqn:qubit_tof_CFS26_div}
  \nonumber
\end{eqnarray}

Apart from register $v$, to implement NON-RES-DIV-cl, we require $\frac{n+3m+11}{2}$ qubits, all of which are reset after the un-computation. So these can be used to meet the garbage and ancilla qubit requirements for implementing $U_J$, as explained in the previous paragraph. Hence, total number of qubits required to implement $\widetilde{\mathcal{C}_{J}''}$ is
\begin{eqnarray}
    \q_{Tof}(\widetilde{\mathcal{C}_{J}''}) &=&  2m+1+5\left\lfloor\frac{N_{I,m} }{3}\right\rfloor+2(N_{I,m}\%3) +\lceil\log m\rceil \nonumber\\
    &&+\max\left\{ 2, \frac{n+3m+11}{2}-5\left\lfloor\frac{N_{I,m} }{3}\right\rfloor-2(N_{I,m}\%3) \right\}.   \label{eqn:qubit_tof_CFS26_mod_div}
    \nonumber
\end{eqnarray}

\subsubsection*{Clifford+T implementation}

In this case, we prefer those constructions that optimize T-count. Specifically, for NON-RES-DIV and NON-RES-DIV-cl algorithms we consider circuit-3.

\underline{\emph{T-count:}} From Equations \ref{eqn:t_Uodd}, \ref{eqn:NRes_3_t} and \ref{eqn:t_CFS26_compress}, we obtain the following T-count.
\begin{eqnarray}
    \tcount\left( \widetilde{\mathcal{C}_J'} \right) &\leq& \tcount(U_{odd}) + 2\tcount(NRes_3)+\tcount(\mathcal{C}_J)  \nonumber\\
    &\leq& 8nm+N_{I,m}(23m+8) + 2\left( 2m+2^{\lceil\log m\rceil} \right)\lceil\log m\rceil + +8n+18m+20\left\lfloor\frac{N_{I,m} }{3}\right\rfloor + 4  \label{eqn:t_CFS26_div}   \nonumber
\end{eqnarray}

From Equations \ref{eqn:t_Uodd}, \ref{eqn:t_nrd_III} and \ref{eqn:t_CFS26_compress}, we obtain the following T-count.
\begin{eqnarray}
    \tcount\left( \widetilde{\mathcal{C}_J'' } \right) &\leq& \tcount(U_{odd}) + 2\tcount(NRes_3^{cl})+\tcount(\mathcal{C}_J)    \nonumber\\
    &\leq& 4m(3n-m)+N_{I,m}(23m+8) + \left( m+2^{\lceil\log m\rceil} \right)\lceil\log m\rceil + 12n+18m+20\left\lfloor\frac{N_{I,m} }{3}\right\rfloor+8   \label{eqn:t_CFS26_mod_div}  \nonumber
\end{eqnarray}

\underline{\emph{CNOT-count:}} From Equations \ref{eqn:cnot_t_Uodd}, \ref{eqn:NRes_3_cnot_t} and Equation \ref{eqn:cnot_t_CFS26_compress}, the CNOT-count is as follows.
\begin{eqnarray}
    \n_{T}\left( \widetilde{\mathcal{C}_J'} \right) &\leq& \n_T(U_{odd}) + 2\n_{T}(NRes_3)+\n_{T}(\mathcal{C}_J) \nonumber\\
    &\leq& 32nm+(41m-13)N_{I,m} + 2\left( 5m+3\cdot 2^{\lceil\log m\rceil} +10\right)\lceil\log m\rceil \nonumber\\
    &&+34n+16m+46\left\lfloor\frac{N_{I,m} }{3}\right\rfloor \label{eqn:cnot_t_CFS26_div}    \nonumber
\end{eqnarray}

From Equations \ref{eqn:cnot_t_Uodd}, \ref{eqn:cnot_t_nrd_III} and \ref{eqn:cnot_t_CFS26_compress}, the CNOT-count is as follows.
\begin{eqnarray}
    \n_T\left( \widetilde{\mathcal{C}_J'' } \right) &\leq& \n_T(U_{odd}) + 2\n_T(NRes_3^c)+\n_T(\mathcal{C}_J) \nonumber \\
    &\leq& 18m(3n-m)+(41m-13)N_{I,m}+ 2\left( 5m+3\cdot 2^{\lceil\log m\rceil} +10\right)\lceil\log m\rceil \nonumber   \\
    &&+ 63n+5m+46\left\lfloor\frac{N_{I,m} }{3}\right\rfloor \label{eqn:cnot_t_CFS26_mod_div} \nonumber
\end{eqnarray} 

\underline{\emph{Qubit-count:}} We require $\lceil\log m\rceil$ garbage qubits to implement $U_{odd}$. NON-RES-DIV circuit requires $n+3m+4$ qubits, out of which $m$ qubits store divisor throughout the computation, and $m+3$ are ancilla, that are reset to their initial states. We can use register $u$ as ancilla at this step. So for NON-RES-DIV, apart from registers $u$ and $v$, we require $(n+m+4)$ qubits. The latter qubits can be re-used for later steps after the copy and un-computation steps. For a Clifford+T implementation of $\mathcal{C}_J$, in addition to the $5\left\lfloor\frac{N_{I,m} }{3}\right\rfloor-2(N_{I,m}\%3)$ garbage qubits, we require $m+2$ ancilla qubits. the total number of qubits required is
\begin{eqnarray}
    \q_T(\widetilde{\mathcal{C}_J'}) &=& 2m+1+5\left\lfloor\frac{N_{I,m} }{3}\right\rfloor+2(N_{I,m}\%3) +\lceil\log m\rceil\nonumber    \\
    &&+\max\left\{ m+2, (n+m+4)-5\left\lfloor\frac{N_{I,m} }{3}\right\rfloor-2(N_{I,m}\%3) \right\}.   \label{eqn:qubit_t_CFS26_div}
    \nonumber
\end{eqnarray}

Again, as stated in the previous paragraph, we can use register $u$ as ancilla for NON-RES-DIV-cl algorithm. So, apart $u$ and $v$, NON-RES-DIV-cl requires $\frac{n+3m+13}{2}$ qubits, all of which are reset after the un-computation. So these can be used to meet the garbage and ancilla qubit requirements for implementing $\mathcal{C}_J$, as explained in the previous paragraph. Hence, total number of qubits required to implement $\widetilde{\mathcal{C}_J'' }$ is
\begin{eqnarray}
    \q_{T}(\widetilde{\mathcal{C}_J'' }) &=&  2m+1+5\left\lfloor\frac{N_{I,m} }{3}\right\rfloor+2(N_{I,m}\%3) +\lceil\log m\rceil \nonumber  \\
    &&+\max\left\{ m+2, \frac{n+3m+13}{2}-5\left\lfloor\frac{N_{I,m} }{3}\right\rfloor-2(N_{I,m}\%3) \right\}.   \label{eqn:qubit_t_CFS26_mod_div}
    \nonumber
\end{eqnarray}

\section{A quantum circuit to implement the unitary $U_{odd}$}
\label{app:Uodd}

In this section we discuss the design of a quantum circuit that implements the unitary $U_{odd}$. Suppose an $n$-bit integer $x$ has $s$ trailing zeros. The binary representation of this integer is encoded as the state of an $n$-qubit register. After $U_{odd}$ acts on this register and some additional qubits, the state of this register is the binary representation of $x'=x/2^s$. In short, $U_{odd}$ removes the number of trailing zeros of $x$, cyclically shifts it by $s$ bit-positions and returns the odd integer $x'$. 

A quantum circuit to implement $U_{odd}$ has been given in \cite{2018_HSRS} and a detail resource estimate of it can be found in Appendix D of \cite{2026_MGK}. This circuit consists of two parts. The first part, $\mathcal{C}_t$, counts the number of trailing zeros of $x$. The next part, $\mathcal{C}_{shift}$, performs a cyclical shift of the bits of $x$ to return $x'$. Apart from the $n$ qubits, $(q_{n-1},\ldots,q_0)$, that initially store the binary representation of $x$, there are $\lceil\log n\rceil$ additional qubits - $(s_{\lceil\log n\rceil-1},\ldots, s_0)$, initialized to $\ket{0}$, that store the binary representation of $s$ after the first part of the circuit, that is, $\mathcal{C}_t$ acts. There is an additional "flag" qubit $a$ initialized to $\ket{1}$. After $\mathcal{C}_t$ acts, qubits $(q_{n-1},\ldots, q_0)$ store the binary representation of $x'$. 

Detail description of $\mathcal{C}_t$, along with an illustration (unboxed part of Figure 13) can be found in Appendix D of \cite{2026_MGK}. So, here we are summarizing the resource estimates of $\mathcal{C}_t$.
\begin{itemize}
    \item \emph{Toffoli-count:}  $\tcount^{of}\left(\mathcal{C}_t\right) \leq \lceil\log n\rceil 2^{\lceil\log n\rceil}+n-2^{\lceil\log n\rceil+1}+1 $

    \item \emph{T-count:} $\tcount\left(\mathcal{C}_t\right)\leq 2\lceil\log n\rceil 2^{\lceil\log n\rceil}+4n-4\cdot 2^{\lceil\log n\rceil} $

    \item \emph{CNOT-count:} $\n_{Tof}\left(\mathcal{C}_t\right) \leq \left( \lceil\log n\rceil-2 \right) 2^{\lceil\log n\rceil} +\lceil\log n\rceil+2  $

    $\n_{T}\left(\mathcal{C}_t\right) \leq 6\lceil\log n\rceil 2^{\lceil\log n\rceil} +10\lceil\log n\rceil + 7n -19\cdot 2^{\lceil\log n\rceil} +3  $
\end{itemize}

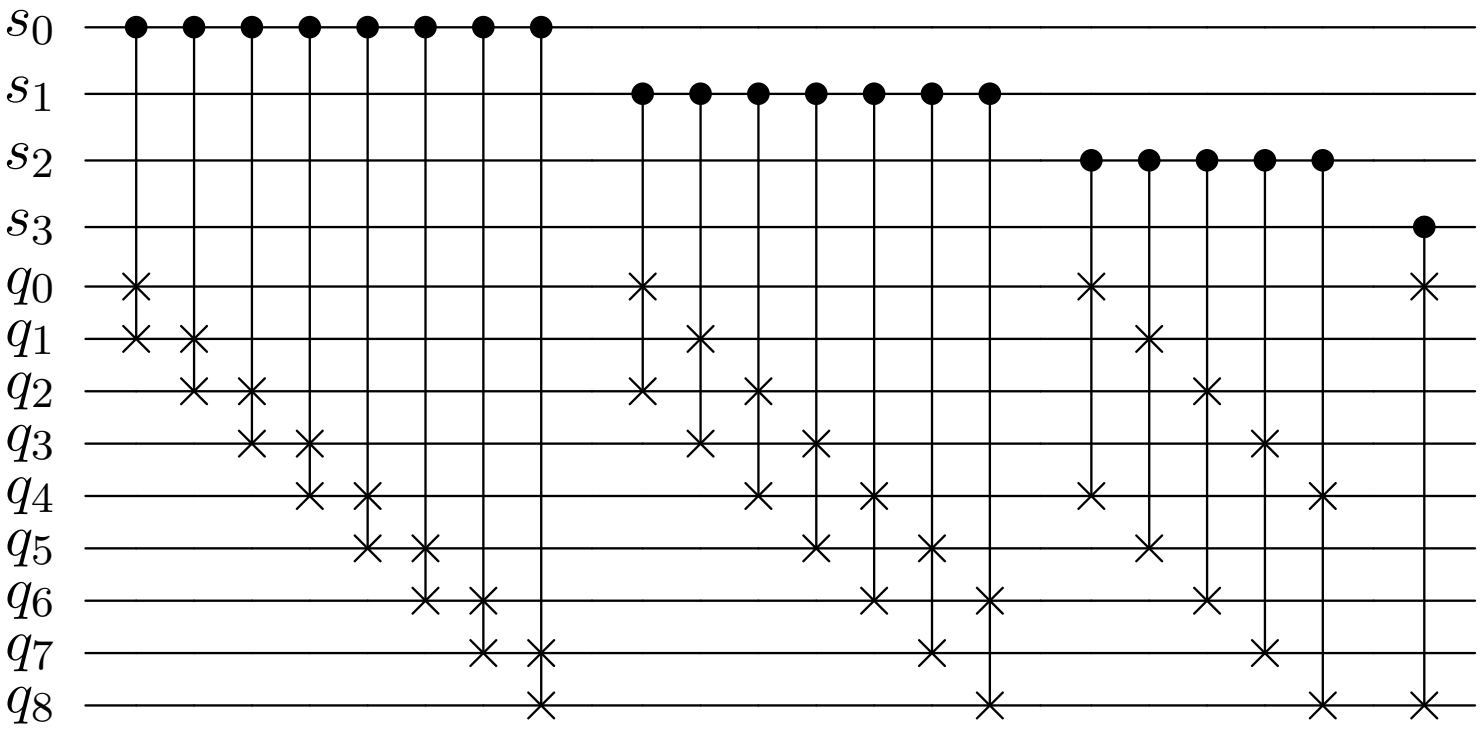
\begin{figure}[h]
    \centering
    \hspace{1mm}
    \Qcircuit @C=0.75em @R=0.9em{
    \lstick{s_0} &\ctrl{4} &\ctrl{5} &\ctrl{6} &\ctrl{7} &\ctrl{8} &\ctrl{9} &\ctrl{10} &\ctrl{11} &\qw &\qw &\qw &\qw &\qw &\qw &\qw &\qw &\qw &\qw &\qw &\qw &\qw &\qw &\qw &\qw &\qw     \\
    \lstick{s_1} &\qw &\qw &\qw &\qw &\qw &\qw &\qw &\qw &\qw &\ctrl{4} &\ctrl{5} &\ctrl{6} &\ctrl{7} &\ctrl{8} &\ctrl{9} &\ctrl{10} &\qw &\qw &\qw &\qw &\qw &\qw &\qw &\qw &\qw    \\
    \lstick{s_2} &\qw &\qw &\qw &\qw &\qw &\qw &\qw &\qw &\qw &\qw &\qw &\qw &\qw &\qw &\qw &\qw &\qw &\ctrl{5} &\ctrl{6} &\ctrl{7} &\ctrl{8} &\ctrl{9} &\qw &\qw &\qw    \\
    \lstick{s_3} &\qw &\qw &\qw &\qw &\qw &\qw &\qw &\qw &\qw &\qw &\qw &\qw &\qw &\qw &\qw &\qw &\qw &\qw &\qw &\qw &\qw &\qw &\qw &\ctrl{8} &\qw    \\
    \lstick{q_0} &\qswap &\qw &\qw &\qw &\qw &\qw &\qw &\qw &\qw &\qswap &\qw &\qw &\qw &\qw &\qw &\qw &\qw &\qswap &\qw &\qw &\qw &\qw &\qw &\qswap &\qw    \\
    \lstick{q_1} &\qswap\qwx &\qswap &\qw &\qw &\qw &\qw &\qw &\qw &\qw &\qw &\qswap &\qw &\qw &\qw &\qw &\qw &\qw &\qw &\qswap &\qw &\qw &\qw &\qw &\qw &\qw    \\
    \lstick{q_2} &\qw &\qswap\qwx &\qswap &\qw &\qw &\qw &\qw &\qw &\qw &\qswap\qwx &\qw &\qswap &\qw &\qw &\qw &\qw &\qw &\qw &\qw &\qswap &\qw &\qw &\qw &\qw &\qw    \\
    \lstick{q_3} &\qw &\qw &\qswap\qwx &\qswap &\qw &\qw &\qw &\qw &\qw &\qw &\qswap\qwx &\qw &\qswap &\qw &\qw &\qw &\qw &\qw &\qw &\qw &\qswap &\qw &\qw &\qw &\qw    \\
    \lstick{q_4} &\qw &\qw &\qw &\qswap\qwx &\qswap &\qw &\qw &\qw &\qw &\qw &\qw &\qswap\qwx &\qw &\qswap &\qw &\qw &\qw &\qswap\qwx &\qw &\qw &\qw &\qswap &\qw &\qw &\qw   \\
    \lstick{q_5} &\qw &\qw &\qw &\qw &\qswap\qwx &\qswap &\qw &\qw &\qw &\qw &\qw &\qw &\qswap\qwx &\qw &\qswap &\qw &\qw &\qw &\qswap\qwx &\qw &\qw &\qw &\qw &\qw &\qw    \\
    \lstick{q_6} &\qw &\qw &\qw &\qw &\qw &\qswap\qwx &\qswap &\qw &\qw &\qw &\qw &\qw &\qw &\qswap\qwx &\qw &\qswap &\qw &\qw &\qw &\qswap\qwx &\qw &\qw &\qw &\qw &\qw    \\
    \lstick{q_7} &\qw &\qw &\qw &\qw &\qw &\qw &\qswap\qwx &\qswap &\qw &\qw &\qw &\qw &\qw &\qw &\qswap\qwx &\qw &\qw &\qw &\qw &\qw &\qswap\qwx &\qw &\qw &\qw &\qw    \\
    \lstick{q_8} &\qw &\qw &\qw &\qw &\qw &\qw &\qw &\qswap\qwx &\qw &\qw &\qw &\qw &\qw &\qw &\qw &\qswap\qwx &\qw &\qw &\qw &\qw &\qw &\qswap\qwx &\qw &\qswap\qwx &\qw
    }
    \caption{Controlled-cyclic-shift of a $n=9$-bit integer, $x$, by $s$ places. The binary representation of $x$ and $s$ are encoded in the qubits $(q_8,\ldots,q_0)$ and $(s_3,\ldots,s_0)$, respectively. }
    \label{fig:C_shift}
\end{figure}

The second part, $\mathcal{C}_{shift}$, can be constructed by applying groups of CSWAPs \cite{2018_HSRS}. It can be described as follows.
\begin{enumerate}
    \item For $j = 0,\ldots, \lceil\log n\rceil-1$:
    \begin{enumerate}
        \item For $i = 0,\ldots,n-2^j-1$: Apply $\cswap_{(s_j;q_i,q_{i+2^j})}$.
    \end{enumerate}
\end{enumerate}
In Figure \ref{fig:C_shift} we have illustrated this circuit for the controlled cyclic shift of a 9-bit integer. $\mathcal{C}_{shift}$ consists of $\lceil\log n\rceil$ groups of CSWAP gates. The $j^{th}$ group of CSWAP gates, is controlled on qubit $s_j$; and it shifts the qubits to the right by $2^j$ places. That is, controlled on $s_j$, qubits $q_i$ and $q_{i+2^j}$ are swapped. Except for the last $2^j$ qubits, $(q_{n-1},\ldots,q_{n-2^j})$,
the cyclic permutation achieved by the $j^{th}$ group of CSWAP gates is as follows.
\begin{eqnarray}
    && \ket{q_i}\mapsto \ket{q_{i+2^j\mod n}}  \nonumber 
\end{eqnarray}
Now, we explain why this gives the desired result, that is all the trailing zeros are pushed forward such that we obtain $x'=x/2^s$. At the beginning of $\mathcal{C}_{shift}$, state of qubit $q_j$ is $\ket{q_j}=\ket{x_j}$. Assume $s_k=1$ and for each $j<k$, we have $s_j=0$. This implies $x$ has at least $2^k$ trailing zeros, that is $x_0=\cdots=x_{2^{k-1}} = 0$. After application of the $k^{th}$ group of CSWAPs there is a cyclic shift of the bits by $2^k$ places. That is, qubit $q_0$ stores $\ket{x_{2^k}}$ and so on. But the state of the last $2^k$ qubits, that is, $(q_{n-1}\ldots,q_{n-2^k})$ is some permutation of $(\ket{x_0},\ldots, \ket{x_{2^k-1}})$. But these are all 0. So we can as well relabel and assume that after the application of the $k^{th}$ group of CSWAP, the bits of $x$ have been cyclically shifted right by $2^k$ places. This argument holds for each group of CSWAP, where their control is $\ket{1}$. Thus, we obtain the desired result.

The $j^{th}$ group of CSWAP has $n-2^j$ gates. Each CSWAP can be implemented with a Toffoli conjugated by a pair of CNOTs. Each Toffoli can in turn be implemented with 4 T gates, 1 extra ancilla \cite{2013_J}. So, Toffoli-count is determined by the number of CSWAP gates. The T-count is almost 4 times the Toffoli-count. The CNOT-count for a Clifford+Toffoli implementation is almost twice the Toffoli-count. Each CSWAP can be implemented with at most 10 CNOT gates, using the Toffoli construction of \cite{2013_J}. So the CNOT-count for a Clifford+T implementation is almost 10 times the Toffoli-count. A summary of the resource estimates of $\mathcal{C}_{shift}$ is as follows.
\begin{itemize}
    \item \emph{Toffoli-count:}  $\tcount^{of}\left(\mathcal{C}_{shift}\right) \leq \sum_{j=0}^{\lceil\log n\rceil-1}(n-2^j) = n\lceil\log n\rceil - 2^{\lceil\log n\rceil}+1 $

    \item \emph{T-count:} $\tcount\left(\mathcal{C}_{shift}\right) \leq 4(n\lceil\log n\rceil - 2^{\lceil\log n\rceil}+1) $

    \item \emph{CNOT-count:} $\n_{Tof}\left(\mathcal{C}_{shift}\right) \leq 2(n\lceil\log n\rceil - 2^{\lceil\log n\rceil}+1)  $

    $\n_T\left(\mathcal{C}_{shift}\right) \leq 10(n\lceil\log n\rceil - 2^{\lceil\log n\rceil}+1)  $
\end{itemize}

The resource estimates for $U_{odd}$ can be obtained by adding the estimates for $\mathcal{C}_t$ and $\mathcal{C}_{shift}$. We summarize them in the following points.
\begin{itemize}
    \item \emph{Toffoli-count:}  
    \begin{eqnarray}
    \tcount^{of}\left(U_{odd}\right) \leq \left( n+2^{\lceil\log n\rceil} \right)\lceil\log n\rceil + n-3\cdot 2^{\lceil\log n\rceil} +2 \label{eqn:tof_Uodd}
    \end{eqnarray}

    \item \emph{T-count:} 
    \begin{eqnarray}
    \tcount\left(U_{odd}\right) \leq 2\left( 2n+2^{\lceil\log n\rceil} \right)\lceil\log n\rceil +4n-8\cdot 2^{\lceil\log n\rceil} +4 
    \label{eqn:t_Uodd}
    \end{eqnarray}

    \item \emph{CNOT-count:} 
    \begin{eqnarray}
    \n_{Tof}\left(U_{odd}\right) &\leq& \left( 2n+2^{\lceil\log n\rceil} \right)\lceil\log n\rceil -4\cdot 2^{\lceil\log n\rceil} +\lceil\log n\rceil +4 
    \label{eqn:cnot_tof_Uodd}   \\
    \n_T\left(U_{odd}\right) &\leq& 2\left( 5n+3\cdot 2^{\lceil\log n\rceil} \right)\lceil\log n\rceil +7n-29\cdot 2^{\lceil\log n\rceil} +10\lceil\log n\rceil +13 
    \label{eqn:cnot_t_Uodd}
    \end{eqnarray}

    \item \emph{Qubit-count: } Apart from the $n$ input qubits to store the $n$-bit integer, we require $\lceil\log n\rceil$ qubits that store the value of the number of trailing zeros. These can be regarded as garbage qubits. So, including the flag qubit, we have $1+\lceil\log n\rceil$ garbage qubits. We require $\lceil\log n\rceil-1$ ancilla qubits to implement the multi-controlled-X gates \cite{2026_MGK}. These are reset to their initial states, so can be re-used to store intermediate values for implementing Toffoli gates with the construction in \cite{2013_J}.
\end{itemize}

\section{A quantum circuit to implement the unitary $U^{abs}_{min}$}
\label{app:Uabs}

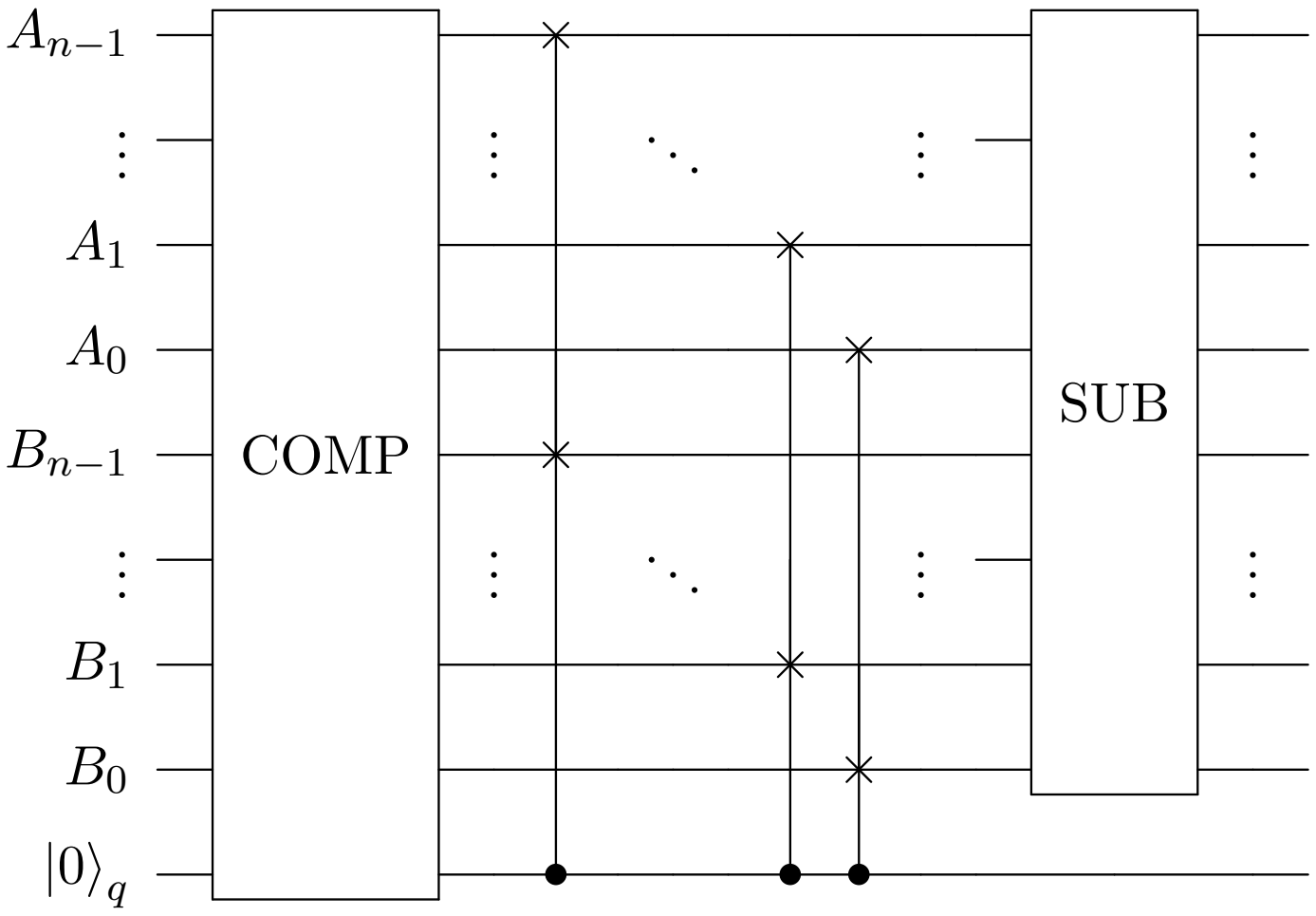
\begin{figure}[h]
    \centering
    \hspace{1mm}
    \Qcircuit @C=1em @R=1em{
    \lstick{A_{n-1}} &\multigate{8}{\text{COMP}} &\qw &\qswap &\qw &\qw &\qw &\qw &\qw &\qw &\qw &\multigate{7}{\text{SUB}} &\qw &\qw    \\
    \lstick{\vdots} &\ghost{\text{COMP}} &\vdots & & &\ddots & & & &\vdots & &\ghost{\text{SUB}} &\vdots &   \\
    \lstick{A_1} &\ghost{\text{COMP}} &\qw &\qw &\qw &\qw &\qw &\qswap &\qw &\qw &\qw &\ghost{\text{SUB}} &\qw &\qw   \\
    \lstick{A_0} &\ghost{\text{COMP}} &\qw &\qw &\qw &\qw &\qw &\qw &\qswap &\qw &\qw &\ghost{\text{SUB}} &\qw &\qw    \\
    \lstick{B_{n-1}} &\ghost{\text{COMP}} &\qw &\qswap\qwx &\qw &\qw &\qw &\qw &\qw &\qw &\qw &\ghost{\text{SUB}} &\qw &\qw    \\
    \lstick{\vdots} &\ghost{\text{COMP}} &\vdots & & &\ddots & & & &\vdots & &\ghost{\text{SUB}} &\vdots &     \\
    \lstick{B_1} &\ghost{\text{COMP}} &\qw &\qw &\qw &\qw &\qw &\qswap\qwx &\qw &\qw &\qw &\ghost{\text{SUB}} &\qw &\qw    \\
    \lstick{B_0} &\ghost{\text{COMP}} &\qw &\qw &\qw &\qw &\qw &\qw &\qswap\qwx &\qw &\qw &\ghost{\text{SUB}} &\qw &\qw    \\
    \lstick{\ket{0}_q} &\ghost{\text{COMP}} &\qw &\ctrl{-8} &\qw &\qw &\qw &\ctrl{-6} &\ctrl{-5} &\qw &\qw &\qw &\qw &\qw     
    }
    \caption{ $U_{min}^{abs}$: Unitary for computing $|a-b|$ (upper register) and $\min(a,b)$ (lower register). }
    \label{fig:abs_min}
\end{figure}

Suppose we are given two integers - $a = (a_{n-1},\ldots, a_0)$ and $b = (b_{n-1},\ldots, b_0)$. We want to compute $|a-b|$ and $\min(a,b)$. Let these two integers be stored in two $n$-qubit quantum registers, $A$ and $B$, respectively. In this section, we design a quantum circuit acting on these registers such that after its operation one register stores $|a-b|$ and the other stores $\min(a,b)$. We refer to the resulting unitary as $U_{min}^{abs}$. 

 In the following points we describe the circuit implementing $U_{min}^{abs}$. In addition to the two $n$-qubit registers, we use another qubit $q$, that is initialized to $\ket{0}$.  
\begin{enumerate}
    \item Apply $\comp_n(A,B,q)$.

    \item For $i = 0,\ldots, k-1$:  Apply $\cswap_{(q;A_i,B_i)}$.

    \item Apply $\sub_n(A,B)$
\end{enumerate}
The circuit has been shown in Figure \ref{fig:abs_min}. $\comp_n$ and $\sub_n$ denote a comparator and subtractor acting on a pair of $n$-bit integers, respectively. In step 1 the comparator compares the two integers and stores the result in qubit $q$. This qubit becomes $\ket{1}$ if $A<B$; else it remains in its initial state of $\ket{0}$. Next, the CSWAPs in step 2 ensure that the larger integer is stored in the upper register. Finally, after the subtraction in step 3 the absolute difference in stored in the upper register and $\min(a,b)$ is stored in the lower register. 

\paragraph{Resource estimate:} Both the comparator and subtractor can be implemented with adder, whose resource estimates have been provided in Section \ref{prelim:arith}. Here we observe that we do not need to compute the high-bit for the subtractor, since we ensure the difference will be always positive. Thus we do not need to allocate any extra qubit for computing the high-bit and the Toffoli or CNOT gate acting on this qubit in any adder construction, can be removed. 

\begin{itemize}
    \item \emph{Toffoli-count:}  Since each CSWAP can be implemented with 1 Toffoli, so using the adder in \cite{2010_TTK},
    \begin{eqnarray}
        \tcount^{of} \left( U^{abs}_{min} \right) \leq 2(2n-1)+n=5n-2.  \nonumber
    \end{eqnarray}

    \item \emph{T-count:} Using the construction in \cite{2013_J}, each CSWAP can be implemented with 4 T gates. So with the adder in \cite{2018_G},
    \begin{eqnarray}
            \tcount \left( U^{abs}_{min} \right) \leq 2\cdot 4n +4n=12n.    \nonumber
    \end{eqnarray}

    \item \emph{CNOT-count:} For a Clifford+Toffoli implementation, the CNOT-count is
    \begin{eqnarray}
        \n_{Tof} \left( U^{abs}_{min} \right) &\leq& 2(5n-5)+2n = 12n-10.    \nonumber
    \end{eqnarray}
    For a Clifford+T implementation, the CNOT-count is
    \begin{eqnarray}
        \n_T \left( U^{abs}_{min} \right) \leq 2\cdot 6n+10n = 22n.  \nonumber
    \end{eqnarray}

    \item \emph{Qubit-count:} There are two $n$-qubit registers and 1 extra qubit that is not restored to its initial state, neither is it a part of the output. So, qubit $q$ is garbage. Thus, for a Clifford+Toffoli implementation we require $2n+1$ qubits. For a Clifford+T implementation using the adder in \cite{2018_G}, we require $n$ additional ancilla qubits that are reset to their initial states after the adder operation. These can be reused to implement the CSWAPs as well.
\end{itemize}

\section{Another classical algorithm for computing the Jacobi symbol }
\label{app:LPDS12}

\begin{algorithm}
    \scriptsize
    \caption{JACOBI-SYMBOL-II }
    \label{alg:jacobi_LPDS12}

    \KwIn{$u$ and $v$, $v$ is odd. }

    \KwOut{ Jacobi symbol $\legendre{u}{v}$ }

    $t\leftarrow 1$ \;
    \While{$u\neq 0$}
    {
        \While{$u$ is even}
        {
            $u \leftarrow u/2$   \;
            \If{($v\mod 8 =3$) or ($v\mod 8 = 5$)}
            {
                $t\leftarrow -t$    \;
            }
        }
        \If{$u<v$}
        {
            SWAP$(u,v)$ \;
            \If{($u\mod 4 = 3$) and ($v\mod 4 = 3$)}
            {
                $t\leftarrow -t$    \;
            }
        }
        $u\leftarrow (u-v)/2$   \;
    }

    \If{$v\neq 1$}
    {
        \textbf{return} $0$  \;
    }
    \textbf{return} $t$ \; 
    
\end{algorithm}

In this section we consider a classical algorithm that computes the Jacobi symbol of two integers. This algorithm is similar to Algorithm \ref{alg:jacobi_CFS26} (JACOBI-SYMBOL-I). But unlike the latter, whenever there is an even integer in any iteration, this procedure removes all its trailing zeros and converts it to an odd integer. The pseudocode is a modified version of the one found in \cite{2012_LPDS}.

\begin{figure}[h]
    \centering
    \hspace{1mm}
    \Qcircuit @C=1em @R=1em{
    \lstick{\ket{0}} &\multigate{9}{U_{odd}} &\qw &\qw &\qw &\qw &\qw &\qw &\qw   \\
    \lstick{s_{\log n-1}} &\ghost{U_{odd}} &\qw &\qw &\qw &\qw &\qw &\qw &\qw   \\
    \lstick{\vdots} &\ghost{U_{odd}} &\qw &\qw &\qw &\qw &\qw &\qw &\qw   \\
    \lstick{.} &\ghost{U_{odd}} &\qw &\qw &\qw &\qw &\qw &\qw &\qw    \\
    \lstick{s_0} &\ghost{U_{odd}} &\ctrl{11} &\qw &\qw &\qw &\qw &\qw &\qw   \\
    \lstick{u_{n-1}} &\ghost{U_{odd}} &\qw &\qw &\qw &\qw &\multigate{11}{U_{min}^{abs}} &\qw &\qw   \\
    \lstick{\vdots} & \ghost{U_{odd}} & &\vdots &\vdots & &\ghost{U_{min}^{abs}} &\vdots &  \\
    \lstick{.} & \ghost{U_{odd}} & & & & &\ghost{U_{min}^{abs}} & &   \\
    \lstick{u_1} &\ghost{U_{odd}} &\qw &\qw &\ctrl{7} &\qw &\ghost{U_{min}^{abs}} &\qw &\qw  \\
    \lstick{u_0} &\ghost{U_{odd}} &\qw &\qw &\qw &\qw &\ghost{U_{min}^{abs}} &\qw &\qw   \\
    \lstick{\ket{0}_c} &\qw &\qw &\qw &\qw &\qw &\ghost{U_{min}^{abs}} &\ctrl{7} &\qw   \\
    \lstick{v_{n-1}} &\qw &\qw &\qw &\qw &\qw &\ghost{U_{min}^{abs}} &\qw &\qw   \\
    \lstick{\vdots} &\vdots & &\vdots & & &\ghost{U_{min}^{abs}} & &\vdots    \\
    \lstick{.} & & & & & &\ghost{U_{min}^{abs}} & &    \\
    \lstick{v_2} &\ctrl{1} &\qw &\ctrl{1} &\qw &\qw &\ghost{U_{min}^{abs}} &\qw &\qw   \\
    \lstick{v_1} &\targ &\ctrl{3} &\targ &\ctrl{2} &\qw &\ghost{U_{min}^{abs}} &\qw &\qw   \\
    \lstick{v_0} &\qw &\qw &\qw &\qw &\qw &\ghost{U_{min}^{abs}} &\qw &\qw   \\
    \lstick{\ket{0}_a} &\qw &\qw &\qw &\targ &\qw &\qw &\ctrl{1} &\qw   \\
    \lstick{\ket{0}_r} &\qw &\targ &\qw &\qw &\qw &\qw &\targ &\qw
    }
    \caption{ $\mathcal{C}_1'$: A quantum circuit for one iteration (steps 2-16) of Algorithm \ref{alg:jacobi_LPDS12},  on $n$-bit integers.  }
    \label{fig:jacobi_LPDS12}
\end{figure}
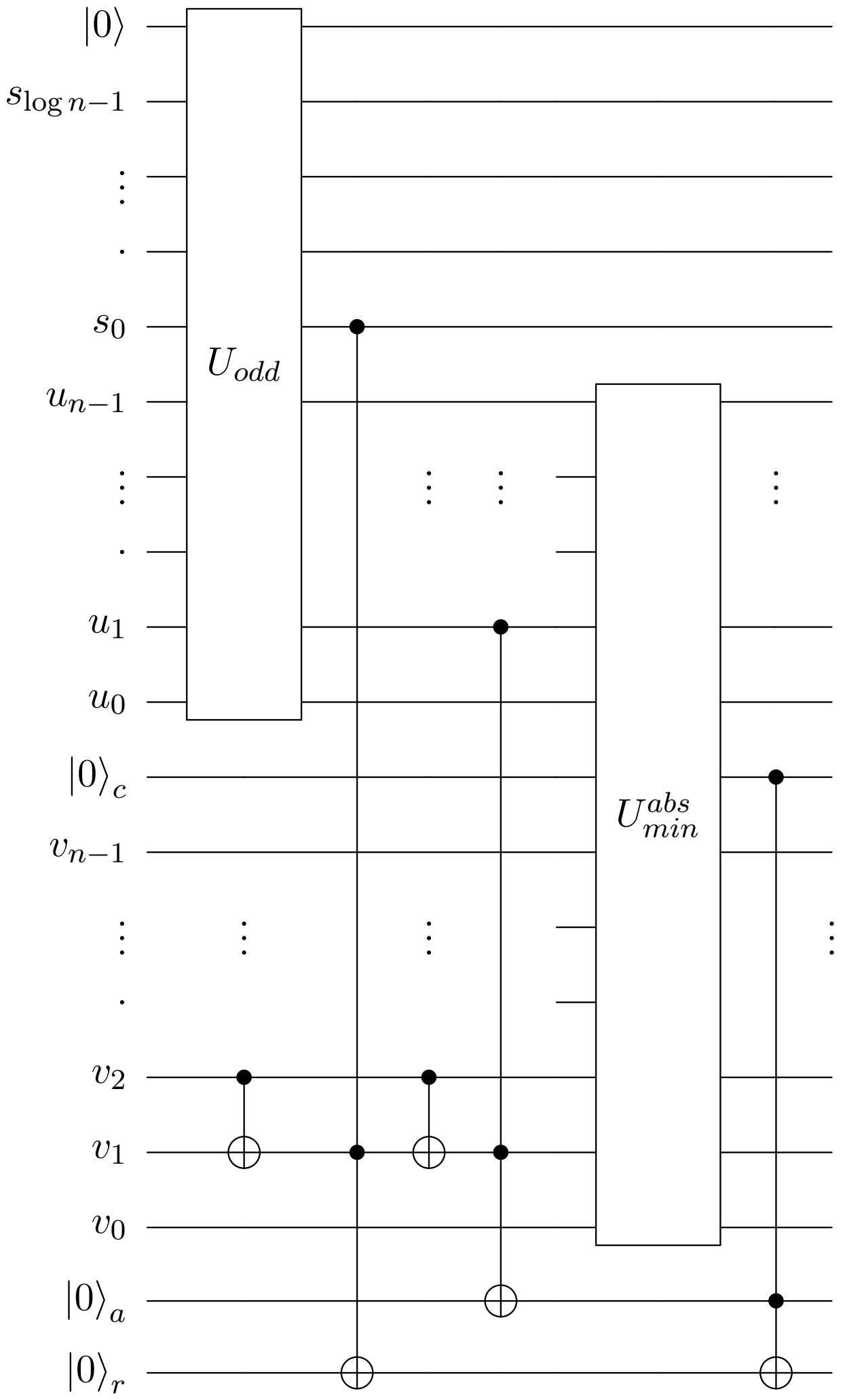

In Figure \ref{fig:jacobi_LPDS12} we have drawn a quantum circuit that implements one iteration (steps 2-16) of Algorithm \ref{alg:jacobi_LPDS12}. This circuit is referred to as $\mathcal{C}_1'$. There are two $n$-qubit registers -$(u_{n-1},\ldots,u_0)$ and $(v_{n-1},\ldots,v_0)$, storing the two $n$-bit input integers - $u$ and $v$, respectively. There is an additional qubit $r$, initialized to $\ket{0}$, that stores $j_v(u)$. Specifically, $r$ flips if $j_v(u) = \legendre{u}{v} =-1$; and remains unchanged if $j_v(u) = \legendre{u}{v} = 1$. As explained in Section \ref{sec:jacobi_symbol}, this circuit can be modified to compute the complete Jacobi symbol by adding another qubit $r'$, initialized to $\ket{0}$ and a MCX gate at the end. The gate tests if $\ket{v} = \ket{0,\ldots,1}$. If not, then it flips $r'$. Thus if $r'=\ket{1}$, then $\legendre{u}{v} =0$.

The unitaries $U_{odd}$ and $U^{abs}_{min}$ and quantum circuits that implement them, have been described in Appendix \ref{app:Uodd} and \ref{app:Uabs}, respectively. $U_{odd}$ removes all trailing zeros from an even integer. The Toffoli and the conjugating CNOTs following it, implement steps 5-7. So, together they implement steps 3-8. $U_{min}^{abs}$ computes the absolute difference and minimum of two integers. This along with the last two Toffolis implement steps 9-15. 

Suppose Algorithm \ref{alg:jacobi_LPDS12} (JACOBI-SYMBOL-II) requires $N_{II,n}$ iterations of steps 2-16, where the subscript $n$ denotes the bit-length of the inout integers. Then the complete circuit, $\mathcal{C}_J'$, can be obtained by concatenating the circuit $\mathcal{C}_1'$, $N_{II,n}$ times. Following are the resource estimates for a Clifford+Toffoli and Clifford+T implementation of $\mathcal{C}_J'$. Since for our purpose, we require to compute $j_v(u)$, and not $\legendre{u}{v}$, so we do not count qubit $r'$ and the last MCX gate. 

\subsubsection*{Clifford+Toffoli implementation }

Here we prefer constructions that optimize Toffoli-count. Estimates for a Clifford+Toffoli implementation of $U_{odd}$ and $U_{min}^{abs}$ can be obtained from Appendix \ref{app:Uodd} and \ref{app:Uabs}, respectively. 

\underline{\emph{Toffoli-count: }} The Toffoli-count of $\mathcal{C}_J'$ is at most
\begin{eqnarray}
    \tcount^{of}\left( \mathcal{C}_J' \right) &\leq& N_{II,n}\left( \tcount^{of}\left( U_{odd} \right) + \tcount^{of}\left( U_{min}^{abs} \right) + 3 \right)    \nonumber   \\
    &\leq& N_{II,n}\left( \left( n+2^{\lceil\log n\rceil} \right)\lceil\log n\rceil +n -3\cdot 2^{\lceil\log n\rceil}+2+5n-2+3 \right)   \nonumber   \\
    &\leq& N_{II,n}\left( \left( n+2^{\lceil\log n\rceil} \right)\lceil\log n\rceil +3n+3 \right) .  \nonumber  
\end{eqnarray}

\underline{\emph{CNOT-count: }} The CNOT-count is at most the following.
\begin{eqnarray}
    \n_{Tof}\left( \mathcal{C}_J' \right) &\leq& N_{II,n}\left( \n_{Tof}\left( U_{odd} \right) + \n_{Tof}\left( U_{min}^{abs} \right) + 2 \right)    \nonumber   \\
    &\leq& N_{II,n}\left( \left( 2n+2^{\lceil\log n\rceil} \right)\lceil\log n\rceil + \lceil\log n\rceil -4\cdot 2^{\lceil\log n\rceil}+4+12n-10+2 \right)   \nonumber   \\
    &\leq& N_{II,n}\left( \left( 2n+2^{\lceil\log n\rceil} \right)\lceil\log n\rceil +8n+ \lceil\log n\rceil - 4 \right)   \nonumber  
\end{eqnarray}

\underline{\emph{Qubit-count:}} There are $2n$ input qubits and 1 qubit for storing $j_v(u)$. In each iteration there are $1+\lceil\log n\rceil$ garbage qubits from $U_{odd}$. Qubits $a$ and $c$ are also garbage. So total number of garbage qubits is $N_{II,n}(3+\lceil\log n\rceil)$. Additionally, we require $\lceil\log n\rceil-1$ ancilla qubits for $U_{odd}$, and hence $\mathcal{C}_J'$, since these can be re-used.

\subsubsection*{Clifford+T implementation }

In this case we prefer constructions that optimize T-count. Estimates for a Clifford+T implementation of $U_{odd}$ and $U_{min}^{abs}$ can be obtained from Appendix \ref{app:Uodd} and \ref{app:Uabs}, respectively.

\underline{\emph{T-count:}} The T-count of $\mathcal{C}_J'$ is at most
\begin{eqnarray}
    \tcount\left( \mathcal{C}_J' \right) &\leq& N_{II,n}\left( \tcount\left( U_{odd} \right) + \tcount\left( U_{min}^{abs} \right) + 4\cdot 3 \right)    \nonumber   \\
    &\leq& N_{II,n}\left( 2\left( 2n+2^{\lceil\log n\rceil} \right)\lceil\log n\rceil +4n -8\cdot 2^{\lceil\log n\rceil}+4+12n+12\right)   \nonumber   \\
    &\leq& N_{II,n}\left( 2\left( 2n+2^{\lceil\log n\rceil} \right)\lceil\log n\rceil +8n+16 \right) .  \nonumber  
\end{eqnarray}

\underline{\emph{CNOT-count:}} The CNOT-count is at most the following.
\begin{eqnarray}
    \n_{T}\left( \mathcal{C}_J' \right) &\leq& N_{II,n}\left( \n_{T}\left( U_{odd} \right) + \n_{T}\left( U_{min}^{abs} \right) + 2 \right)    \nonumber   \\
    &\leq& N_{II,n}\left( 2\left( 5n+3\cdot 2^{\lceil\log n\rceil} \right)\lceil\log n\rceil +7n+ 10\lceil\log n\rceil -29\cdot 2^{\lceil\log n\rceil}+13+22n + 8\cdot 3+2 \right)   \nonumber   \\
    &\leq& N_{II,n}\left( 2\left( 5n+3\cdot 2^{\lceil\log n\rceil} \right)\lceil\log n\rceil +10\lceil\log n\rceil +39 \right)   \nonumber  
\end{eqnarray}

\underline{\emph{Qubit-count:}} There are $2n$ input qubits and 1 qubit for storing $j_v(u)$. As discussed before, total number of garbage qubits is $N_{II,n}(3+\lceil\log n\rceil)$. $U_{odd}$ and $U_{min}^{abs}$ require $\lceil\log n\rceil-1$ and $n$ ancilla qubits, respectively. Each Toffoli can be implemented with 1 ancilla. So, $n$ number of ancilla is sufficient to implement $\mathcal{C}_J'$.


\section{Number of iterations}
\label{app:iterations}


\begin{figure}[!htb]
  \centering
  \includegraphics[width=.8\columnwidth]{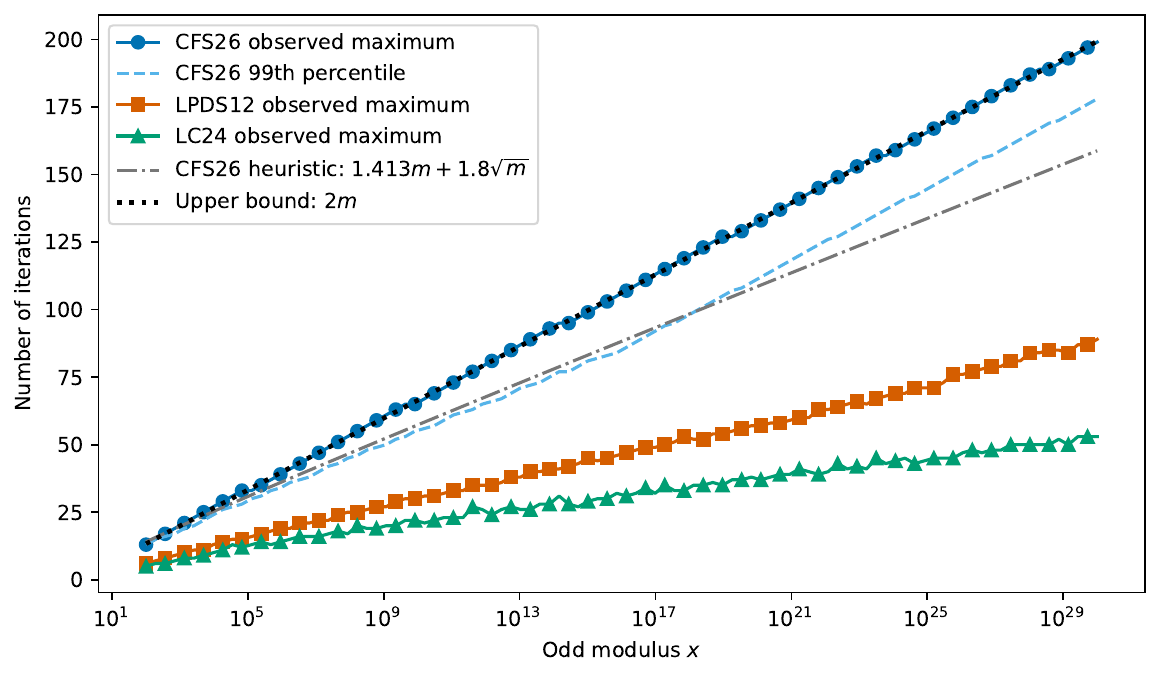}
  \caption{Iteration counts as a function of the odd modulus $x$, evaluated for 100 logarithmically spaced values between $10^2$ and $10^{30}$. The marked solid curves show the largest observed counts for CFS26, LPDS12, and LC24.  For CFS26, the dashed curve shows the empirical 99th percentile, the dash-dotted curve shows the heuristic $1.413m+1.8\sqrt{m}$, and the dotted curve shows the upper bound $2m$, where $m=\lceil\log_2 x\rceil$. $x\mapsto v$, $m\mapsto n$.} 
  \label{fig:iterations}
\end{figure}
Let $C(u,v)$ denote the number of iterations required by a given Jacobi-symbol algorithm to compute $\left(\frac{u}{v}\right)$, where $v$ is odd. We define the worst-case iteration count as
\begin{align}
N_C(v)=\max_{0\leq u<v} C(u,v).
\end{align}
For small $v$, we evaluate $C(u,v)$ exhaustively for every $u$. For larger $v$, exhaustive evaluation becomes infeasible, so we instead evaluate a finite stress set $S_v$ and report
\begin{align}
\tilde{N}_C(v)=\max_{u\in S_v}C(u,v).
\end{align}
Since $S_v$ is only a subset of the possible numerators, $\tilde{N}_C(v)\leq N_C(v)$, and the resulting value is therefore an empirical lower bound on the true worst-case iteration count.

The stress set $S_v$ contains several complementary classes of numerators. First, we include values close to the boundaries, namely $u=d$ and $u=v-d$ for small $d$. These values probe highly unbalanced operand sizes and the boundary behavior of the reduction steps. Both sides are included because the iteration count need not be symmetric under $u\mapsto v-u$.

Second, we include powers of two, their immediate neighbors, and their complements, i.e. $u=2^j+\delta$ and $u=v-(2^j+\delta),\qquad \delta\in\{-1,0,1\}$. Exact powers of two have a large $2$-adic valuation and therefore stress the steps that remove factors of two. The neighboring values test the abrupt change in behavior between even and odd inputs.

Third, we include neighborhoods of the scaled Fibonacci ratios $u\simeq v\frac{F_j}{F_{j+1}}$, as well as their complements. Consecutive Fibonacci numbers generate continued fractions whose partial quotients are all equal to one and are the classical slow cases for Euclidean-type algorithms. The ratios $F_j/F_{j+1}$ converge to $\frac{1}{\varphi}$, $\varphi=\frac{1+\sqrt{5}}{2}$.

Although this does not prove that the same inputs are worst cases for every Jacobi-symbol algorithm, they form a natural family of adversarial test cases.

We additionally stratify the samples according to their $2$-adic valuation. For each admissible $t$, we generate inputs of the form $u=2^tq$, where $q$ is sampled uniformly from the valid odd integers. This ensures that every possible number of initial trailing zero bits is represented. Finally, the unused sampling budget is filled by partitioning $\{1,\ldots,v-1\}$ into equal-sized intervals and drawing one uniformly random value from each interval. All candidates outside the valid range are discarded, and duplicate candidates are removed.

We have considered three Jacobi symbol computation algorithms, that can be found in (i) \cite{2026_CFS}, (ii) \cite{2012_LPDS}, (iii) \cite{2024_LC}. The pseudocodes of the first two algorithms can be found in Algorithm \ref{alg:jacobi_CFS26} and \ref{alg:jacobi_LPDS12}, respectively. We evaluate 100 odd moduli with logarithmically spaced magnitudes between $10^2$ and $10^{30}$. ~\cref{fig:iterations} shows the largest observed iteration counts $\tilde{N}_C(v_i)$ in these three algorithms.  We can see that the largest observed iteration count of Algorithm \ref{alg:jacobi_CFS26} closely approaches the worst-case upper bound $N_C(v)\leq 2n$, where $n=\lceil\log_2 v\rceil$ is the bit length of $v$. 

In~\cite{2026_CFS}, Heuristic~3 suggests that Algorithm~1 terminates on random $n$-bit inputs with probability at least $0.99$ after $1.413n+1.8\sqrt{m}$ iterations.~\cref{fig:iterations} also shows our empirical estimate of the corresponding 99th-percentile iteration count, obtained by sampling $u$ uniformly from $\{0,\ldots,2^m-1\}$. Around $x\approx 10^{17}$, our empirical 99th percentile begins to exceed the heuristic prediction. Since this prediction is heuristic rather than a rigorous upper bound, we conservatively use
\begin{align}
N_C=2m
\end{align}
iterations in our resource estimates. This choice guarantees sufficient iterations for all inputs while remaining close to the largest iteration counts observed in our stress tests.

Although Algorithms \ref{alg:jacobi_LPDS12} (\cite{2012_LPDS}) and \cite{2024_LC} require fewer iterations, the reduction is only by a small constant factor. Their additional garbage-qubit and gate-count requirements more than offset this saving, so neither provides an overall resource improvement over Algorithm \ref{alg:jacobi_CFS26} (\cite{2026_CFS}).

\section{Proof of lemmas}
\label{app:proof}

In this section we prove the lemmas in Section \ref{sec:prelim} and \ref{sec:factor_alg} that help to establish Theorem \ref{thm:correct}, thus proving the correctness of Algorithm \ref{alg:factor_jacobi} (FACTORING WITH JACOBI SYMBOL).

First we prove Lemma \ref{lem:odd_jacobi_fourier} (Section \ref{sec:prelim}) that bounds the absolute value of coefficients in the Fourier expansion of the function computing the Jacobi symbol of an odd integer with respect to an odd modulus.

\begin{lemma}
Let $B>1$ be an odd square-free integer. For any integer $z$, 
\begin{eqnarray}
    \legendre{2z+1}{B} = \sum_{k=0}^{B-1} c_k e^{i\frac{2\pi kz}{B}}, \qquad |c_k|=\begin{cases}
        \frac{1}{\sqrt{B}}; & \quad\text{if }\quad\gcd(k,B)=1 \\
        0 ;& \quad\text{if }\quad\gcd(k,B)>1
    \end{cases} \nonumber
\end{eqnarray}

    \label{app:lem:odd_jacobi_fourier}
\end{lemma}

\begin{proof}
Let $f(z) = \legendre{2z+1}{B}$ and $a$ be the multiplicative inverse of $2$ modulo $B$. That is, $2a\equiv 1 \mod B$. Since $f$ is $B$-periodic, finite Fourier inversion gives
    \begin{eqnarray}
        c_k &=& \frac{1}{B}\sum_{z=0}^{B-1} \legendre{2z+1}{B} e^{-i\frac{2\pi kz}{B}}  \label{eqn:ck}\\
        &=& \legendre{2}{B}\frac{1}{B} \sum_{z=0}^{B-1} \legendre{z+a}{B} e^{-i\frac{2\pi kz}{B}}\quad [\text{Using Lemma }\ref{lem:odd_jacobi}]    \\
        &=& \legendre{2}{B}\frac{e^{i2\pi ka/B} }{B} \sum_{x=0}^{B-1} \legendre{x}{B} e^{-i\frac{2\pi kx}{B}}.  \nonumber
    \end{eqnarray}
Let $G(k) = \sum_{x=0}^{B-1} \legendre{x}{B} e^{-i\frac{2\pi kx}{B}} $. Since $\left|\legendre{2}{B}\right|=1$, we have
\begin{eqnarray}
    |c_k| = \frac{|G_k|}{B}.    \nonumber
\end{eqnarray}

\textbf{Case I:} Let $\gcd(k,B)>1$. Suppose $B = \prod_{p|B}p$, $B_p = B/p$ and choose $t_p$ such that $B_pt_p\equiv 1\mod p$. By the Chinese Remainder Theorem, each $x\mod B$ has a unique representation
\begin{eqnarray}
    x = \sum_{p|B} x_pB_pt_p \mod B.    \nonumber
\end{eqnarray}
Consequently, 
\begin{eqnarray}
    \legendre{x}{B} = \prod_{p|B}\legendre{x_p}{p},\quad e^{-i\frac{2\pi kx}{B}} = \prod_{p|B} e^{-i \frac{2\pi k x_pt_p}{p} }, \nonumber
\end{eqnarray}
and
\begin{eqnarray}
    G_k = \prod_{p|B} \sum_{x_p=0}^{p-1} \legendre{x_p}{p} e^{-i \frac{2\pi k x_pt_p}{p} }
\end{eqnarray}
If $p|k$ the corresponding exponential is $1$ and that factor equals $\sum_{x_p=0}^{p-1} \legendre{x_p}{p} = 0$, because the non-zero quadratic resudies and non-residues are equally likely. Since $\gcd(k,B) > 1$, so there is at least one common prime factor. Therefore, $G_k$ and hence $|c_k| = 0$.

\textbf{Case II:} Let $\gcd(k,B)=1$. Substitute $u = kx\mod B$ and applying the multiplicity property (2) of the Jacobi symbol gives
\begin{eqnarray}
    G(k) = \legendre{k^{-1}}{B} \sum_{u = 0}^{B-1} \legendre{u}{B} e^{-i2\pi u/B} = \legendre{k^{-1}}{B}G(1).   \nonumber
\end{eqnarray}
Since $\gcd(k,B)=1$, so $k$ has a multiplicative inverse modulo $B$. That is $kk^{-1}\equiv 1\mod B$. So,
\begin{eqnarray}
    \legendre{kk^{-1}}{B} = \legendre{k}{B}\legendre{k^{-1}}{B} = \legendre{1}{B} = 1\implies \legendre{k^{-1}}{B} =\frac{1}{\legendre{k}{B}} =\legendre{k}{B}, \nonumber
\end{eqnarray}
since $\legendre{k}{B}\in\{-1,1\}$. Thus, $G(k) = \legendre{k}{B}G(1)$, implying all $\varphi(B)$ unit frequencies have the same magnitude. That is, 
\begin{eqnarray}
    |G(k)| = |G(1)|\quad\text{when}\quad\gcd(k,B)=1.    \label{eqn:temp_0}
\end{eqnarray}

Using orthogonality of additive characters we have,
\begin{eqnarray}
  \sum_{k=0}^{B-1}  |G(k)|^2 &=& \sum_{x,t=0}^{B-1} \legendre{x}{B}\conj{\legendre{t}{B} }\sum_{k=0}^{B-1} e^{-i2\pi k(x-t)/B} = B \sum_{x=0}^{B-1}\left|\legendre{x}{B}\right|^2 = B\varphi(B).    \nonumber   \\
\end{eqnarray}
Using Equation \ref{eqn:temp_0} we have
\begin{eqnarray}
    \varphi(B)|G(1)|^2 = B\varphi(B)\implies |G(1)| = \sqrt{B}. \nonumber
\end{eqnarray}
So, $|G(k)|=\sqrt{B}$, implying $|c_k| = \frac{\sqrt{B}}{B}=\frac{1}{\sqrt{B}}$. This proves the lemma.
     
\end{proof}

Now, we prove the following lemmas that appear in Section \ref{sec:factor_alg} and help to establish Theorem \ref{thm:correct}, thus proving the correctness of Algorithm \ref{alg:factor_jacobi} (FACTORING WITH JACOBI SYMBOL). First we re-state and prove Lemma \ref{lem:replace_phase}, by which we bound the trace distance between two unnormalized states, and hence the error incurred due to computing $j_N(2x+1)$ in superposition (step 13), instead of $\legendre{2x+1}{B}$.

\begin{lemma}
Define the following unnormalized states,  assuming $M\geq B^{1+\epsilon}>n^{c(1+\epsilon)}$, for $c>1$ .
\begin{eqnarray}
    \ket{\psi_1} = \sum_{x=0}^{M-1}\legendre{2x+1}{B}\ket{x};\qquad \ket{\psi_2} = \sum_{x=0}^{M-1}j_N(2x+1)\ket{x}
    \nonumber
\end{eqnarray}
Let each prime divisor of $N$ is greater than $n^c$.
Then the trace distance between the corresponding normalized states is $o(1)$. Moreover, we have $\|\ket{\psi_1}\|_2^2 $ is in $\frac{M\varphi(B)}{B}\left( 1+O(B/M) \right)$.
    \label{app:lem:replace_phase}
\end{lemma}

\begin{proof}
    Let $Z = \sum_{x=0}^{M-1} \left| \legendre{2x+1}{B} \right|^2  $ be the square of the normalization factor of the state $\ket{\psi_1}$. We first bound $Z$.

    We kow $\left|\legendre{2x+1}{B}\right|^2=1$ if $\gcd(2x+1,B)=1$; else it is equal to 0. So, $Z$ counts the number of integers in $[0,M-1]$ that are co-prime to $B$. Since $B$ is odd, so 2 is invertible modulo $B$. In every block of $B$ consecutive indices $x$, $2x+1\mod B$ is equal to every residue in $[0,\ldots,B-1]$ exactly once. Exactly $\varphi(B)$ of these residues are co-prime to $B$.

    Let $M = qB+r$, where $0\leq r<B$. The $q$ complete blocks contribute $q\varphi(B)$ to the sum. If the remaining block contributes $E$, then $Z = q\varphi(B)+E$, where $0\leq E<\varphi(B)$. Again,
    \begin{eqnarray}
        \frac{M\varphi(B)}{B} &=& q\varphi(B) + \frac{r}{B}\varphi(B)   \nonumber\\
        \implies \left| Z-\frac{M\varphi(B)}{B} \right| &=& \left| E-\frac{r}{B}\varphi(B) \right|\leq\varphi(B)    \nonumber   \\
        \implies \left| \frac{Z}{ M\varphi(B)/B } -1 \right|&\leq& \frac{B}{M}.   \nonumber
    \end{eqnarray}
    Therefore we have the following bound.
    \begin{eqnarray}
        Z = \frac{M\varphi(B)}{B}\left(1+O\left(\frac{B}{M}\right) \right)  \label{eqn:Z}
    \end{eqnarray}
    Also,
    \begin{eqnarray}
        \frac{\varphi(B)}{B} = \prod_{p|B} \left(1-\frac{1}{p}\right)\geq 1-\sum_{p|B} \frac{1}{p}\geq 1-n^{1-c}   \qquad [\because p>n^c]. \label{eqn:varphi_B}
    \end{eqnarray}

    Now, we count the number of distinct prime divisors of $N$. Suppose there are $r$ of them - $p_1,\ldots,p_r$. By our assumption $p_i>n^c$, for each $i$, and $N<2^n$. So,
    \begin{eqnarray}
        n^{cr} < \prod_ip_i\leq N < 2^n\quad \implies\quad r<\frac{n}{c\log n}. \nonumber
    \end{eqnarray}
For every odd prime $p$, number of $x\in [0,M-1]$ such that $p|2x+1$ is at most $\frac{M}{p}+1$. So, number of integers, $x$, such that $\gcd(2x+1,N)>1$ is
\begin{eqnarray}
    &\leq& r\left(\frac{M}{p}+1\right) \leq \frac{nM}{ cp\log n }+\frac{n}{c\log n}.    \nonumber
\end{eqnarray}
The fraction of integers, $x$ in the interval $[0,M-1]$ such that $\gcd(2x+1,N)>1$ is
\begin{eqnarray}
    \rho_n &\leq& \frac{n}{ cp\log n }+\frac{n}{cM\log n}   \nonumber \\
    &\leq& \frac{n^{1-c}}{c\log n}+\frac{n}{cM\log n}   \qquad [\because p > n^c]    \nonumber   \\
    &\in& o(1). \nonumber
\end{eqnarray}

Since the basis states in the definition of the unnormalized states, $\ket{\psi_1}$ and $\ket{\psi_2}$, are orthonormal, so
\begin{eqnarray}
    \|\ket{\psi_1}-\ket{\psi_2}\|_2^2 = \sum_{x=0}^{M-1} \left| \legendre{2x+1}{B}-j_N(2x+1) \right|^2. \nonumber
\end{eqnarray}
Now, $ \left| \legendre{2x+1}{B}-j_N(2x+1) \right| = 0$ whenever $\gcd(2x+1,N)=1$; else it is at most 2. We have seen that there are $M\rho_n$ integers in $[0,M-1]$ such that $\gcd(2x+1,N)>1$. So,
\begin{eqnarray}
    \|\ket{\psi_1}-\ket{\psi_2}\|_2^2 \leq 4M\rho_n \leq \frac{4Mn^{1-c}}{c\log n}+\frac{4n}{c\log n}.  \nonumber
\end{eqnarray}
Normalizing by $\|\ket{\psi_1}\|^2$ gives the trace distance between the two states as
\begin{eqnarray}
    \frac{ \| \ket{\psi_1}-\ket{\psi_2}  \|_2 }{ \| \ket{\psi_1} \|_2 } \in O(\sqrt{\rho_n})\in o(1).
\end{eqnarray}

This proves the lemma.

\end{proof}

Now, we prove Lemma \ref{lem:odd_fourier} (Section \ref{sec:factor_alg}) that helps us bound the probability of obtaining a nearest co-prime peak after the measurement step in step 15 of Algorithm \ref{alg:factor_jacobi}.
Let $c_j$ be the coefficients in the Fourier expansion of $\legendre{2z+1}{B}$, as defined in the statement of Lemma \ref{lem:odd_jacobi_fourier} and Equation \ref{eqn:ck}.

\begin{lemma}

Let $B$ be a square-free odd integer, integer $y\in [0,M-1]$ and integer $M>B$. Define:
\begin{eqnarray}
    S(y) = \sum_{x=0}^{M-1} \sum_{j=0}^{B-1} c_j e^{i2\pi x(j/B-y/M)}.  \nonumber
\end{eqnarray}
For every $k\in [0,B-1]$, let $y_k = \text{round}\left(\frac{Mk}{B} \right)$ such that $\left| \frac{y_k}{M}-\frac{k}{B} \right|\leq\frac{1}{2M}$. Then if $\gcd(k,B)=1$ we have,
\begin{eqnarray}
    \frac{2M}{\pi\sqrt{B}} - C\sqrt{B}\log(2B)\leq |S(y_k)| \leq\frac{M}{\sqrt{B}} + C\sqrt{B}\log(2B),   \nonumber
\end{eqnarray}
where $C$ is a constant and is equal to 2 for $B\geq 3$.

    \label{app:lem:odd_fourier}
\end{lemma}

\begin{proof}
Let $D_M(z) =\sum_{x=0}^{M-1} e^{i2\pi xz} $. So,
\begin{eqnarray}
S(y_k) &=& \sum_{j=0}^{B-1} c_j D_M\left(\frac{j}{B} -\frac{y_k}{M}  \right)   \nonumber    \\
    &=&  c_k D_M\left(\frac{k}{B} -\frac{y_k}{M}  \right) + \sum_{j\neq k} c_j D_M\left(\frac{j}{B} -\frac{y_k}{M}  \right).  \nonumber
\end{eqnarray}
Hence, applying triangle inequality we get the following.
\begin{eqnarray}
  \left| c_k D_M\left(\frac{k}{B} -\frac{y_k}{M}  \right) \right| - \left|  \sum_{j\neq k} c_j D_M\left(\frac{j}{B} -\frac{y_k}{M}  \right) \right| \leq  |S(y_k)|\leq \left| c_k D_M\left(\frac{k}{B} -\frac{y_k}{M}  \right) \right| + \left|  \sum_{j\neq k} c_j D_M\left(\frac{j}{B} -\frac{y_k}{M}  \right) \right|
  \label{eqn:Sk_triangle}
\end{eqnarray}

First, we bound $\left| c_k D_M\left(\frac{k}{B} -\frac{y_k}{M}  \right) \right|$. Using Lemma \ref{lem:odd_jacobi_fourier} we get
\begin{eqnarray}
    \left| c_k D_M\left(\frac{k}{B} -\frac{y_k}{M}  \right) \right| \leq \sum_{x=0}^{M-1}|c_k|\left| e^{i2\pi \left(\frac{k}{B} -\frac{y_k}{M}  \right)   } \right| \leq \frac{M}{\sqrt{B}}.
    \label{eqn:k_ub}
\end{eqnarray}
Let $u = \frac{y_k}{M}-\frac{k}{B}$ and by our assumption $|u|\leq \frac{1}{2M}$. If $u=0$ then $D_M(0) = M$. If $u\neq 0$ then using the geometric sum formula,
\begin{eqnarray}
   \left| D_M(u) \right| &=& \left| e^{i\pi (M-1)u} \frac{ \sin (\pi Mu) }{ \sin (\pi u) } \right| = \frac{ |\sin (\pi Mu)| }{ |\sin (\pi u)| } \nonumber   \\
   &\geq& \frac{2M|u|}{\pi |u|}\qquad [\because \text{For } 0\leq v\leq\pi/2,\quad \frac{2v}{\pi}\leq \sin (v)\leq v ]   \nonumber   \\
   &=& \frac{2M}{\pi}.  \nonumber
\end{eqnarray}
Also, since $\gcd(k,B)=1$ so $|c_k|=\frac{1}{\sqrt{B}}$ by Lemma \ref{lem:odd_jacobi_fourier}. Thus,
\begin{eqnarray}
     \left| c_k D_M\left(\frac{k}{B} -\frac{y_k}{M}  \right) \right| \geq \frac{2M}{\pi\sqrt{B}}.
     \label{eqn:k_lb}
\end{eqnarray}

Next, we bound $\left|  \sum_{j\neq k} c_j D_M\left(\frac{j}{B} -\frac{y_k}{M}  \right) \right| $. For any real number $w$, we write $\|w\| = \min_{n\in\intg}|u-n|\in [0,1/2]$. For $w\neq \intg$, the geometric series formula gives
\begin{eqnarray}
    |D_M(u)| &=& \frac{ | \sin (\pi Mu) | }{ |\sin (\pi u)| } \leq \frac{1}{ | \sin (\pi u) | } \nonumber   \\
    &\leq & \frac{1}{2\|u\|}\qquad [\because |\sin (\pi u)| = \sin ( \pi \|u\| ) \geq 2\|u\| ].     
    \label{eqn:DM}
\end{eqnarray}
Let $\delta = \frac{y_k}{M}-\frac{k}{B} $, and so $|\delta|\leq\frac{1}{2M}\leq \frac{1}{2B}$, since $M>B$. Let $r$ be the circular distance between $j$ and $k$ modulo $B$. That is,
\begin{eqnarray}
    r = \min \{ |j-k|, B-|j-k| \},  \nonumber
\end{eqnarray}
where $j,k\in [0,B-1]$. So $r$ is an integer such that $1\leq r\leq \frac{B-1}{2}$ and $\left\| \frac{j-k}{B} \right\| = \frac{r}{B}$. The triangle inequality for distance modulo 1 gives the following.
\begin{eqnarray}
    \left\| \frac{j}{B}-\frac{y_k}{M} \right\| &=& \left\| \frac{j-k}{B}-\delta \right\|\geq \frac{r}{B}-|\delta|\geq \frac{r}{B}-\frac{1}{2B} =\frac{r-1/2}{B}\geq \frac{r}{2B}.   \nonumber
\end{eqnarray}
Plugging into Equation \ref{eqn:DM} we get,
\begin{eqnarray}
    \left| D_M \left( \frac{j}{B}-\frac{y_k}{M} \right) \right|\leq\frac{B}{r}. \nonumber
\end{eqnarray}
For each $r\in \left[1 ,\frac{B-1}{2}\right]$, exactly two residues (modulo $B$) have circular distance $r$ from $k$, and these are $j\equiv k+r\mod B$ and $j\equiv k-r\mod B$. So,
\begin{eqnarray}
    \sum_{j\neq k}\left|c_j D_M \left( \frac{j}{B}-\frac{y_k}{M} \right)\right| &\leq& \frac{1}{\sqrt{B}} \sum_{r=1}^{(B-1)/2} 2\cdot\frac{B}{r} = 2\sqrt{B} \sum_{r=1}^{(B-1)/2} \frac{1}{r}   \nonumber \\
    &\leq& 2\sqrt{B}\left( 1+\log\frac{B-1}{2} \right) \leq C\sqrt{B}\log (2B),
    \label{eqn:j_ub}
\end{eqnarray}
where $C$ is a constant and is equal to $2$ for $B\geq 3$. 

Combining Equations \ref{eqn:Sk_triangle}, \ref{eqn:k_ub}, \ref{eqn:k_lb} and \ref{eqn:j_ub} we get
\begin{eqnarray}
    \frac{2M}{\pi\sqrt{B}} - C\sqrt{B}\log(2B)\leq |S(y_k)| \leq\frac{M}{\sqrt{B}} + C\sqrt{B}\log(2B), \nonumber
\end{eqnarray}
thus proving the lemma.

\end{proof}

Finally we prove Lemma \ref{lem:false_denominator} (Section \ref{alg:factor_jacobi}) that bounds the probability of obtaining a nearest co-prime peak as a measurement outcome. It also helps us bound the probability of obtaining a bad candidate denominator. 

\begin{lemma}
Let $M$, $B$, $B_{max}, N_s$ and $\epsilon$ be as described in Algorithm \ref{alg:factor_jacobi}. Assume any prime divisor of $B$ is greater than $n^c$, where $c$ is a constant. For each $k\in\intg_B^*$ such that $\gcd(k,B)=1$, suppose $y_k$ is an integer with $\left| \frac{y_k}{M}-\frac{k}{B} \right|\leq\frac{1}{2M}$. Let $E'$ be an event where we sample some integer, denoted by variable $Y$, such that,
\begin{eqnarray}
   \frac{4/\pi^2-o(1)}{\varphi(B)} \leq \Pr[Y=y_k] \leq \frac{1+o(1)}{\varphi(B)}.
   \nonumber
\end{eqnarray}
Let $E$ be the event that $Y = y_k$ for some $k\in\intg_B^*$ with $\gcd(k,B)=1$.

Let $|d| \leq RB_{max}$ be an integer such that $B\nmid d$, $\tau = RB_{max}/M$, where $R = 2^{N_s/2}\sqrt{1+N_s/4}$. Then,
\begin{eqnarray}
    \Pr\left[ \left\|\frac{dy_k}{M}\leq\tau\right\| | E \right] \leq B_{max}^{-\epsilon+o(1) },
    \nonumber
\end{eqnarray}
where $\|.\|$ means the distance from the nearest integer.

    \label{app:lem:false_denominator}
\end{lemma}

\begin{proof}
First we bound the probability of $E$.
\begin{eqnarray}
    \Pr[E]= \sum_{\substack{k\in\intg_B^*\\ \gcd(k,B)=1}}\Pr[Y=y_k] \geq 4/\pi^2-o(1).   \nonumber
\end{eqnarray}

Conditioned on $E$, define the variable $K$ such that $K=k$ when $Y=y_k$. So,
\begin{eqnarray}
    \Pr[K=k|E] = \frac{ \Pr[(K=k)\cap E ] }{\Pr[E] } = \frac{\Pr[Y=y_k]}{\Pr[E]}\leq \frac{1+o(1)}{(4/\pi^2-o(1))\varphi(B) }.   \label{eqn:false_prob_1}
\end{eqnarray}

Let $T_d$ be the event that $\left\|\frac{dY}{M}\right\|\leq\tau$. This implies
\begin{eqnarray}
    \left\|\frac{dK}{B}\right\|\leq \left\|\frac{dY}{M}\right\|+d\left| \frac{K}{B}-\frac{Y}{M} \right|\leq\tau+\frac{|d|}{2M}:=\delta_d \in O(B_{max}^{-\epsilon+o(1)}).   \label{eqn:false_delta_d}
\end{eqnarray}

Define the following set.
\begin{eqnarray}
    A_d = \left\{ k\in\intg_B^*: \left\| \frac{dk}{B} \right\|\leq\delta_d \right\}   \nonumber
\end{eqnarray}
Then, using Equation \ref{eqn:false_prob_1} we have the following probability.
\begin{eqnarray}
    \Pr[T_d|E]   \leq \sum_{k\in A_d}  \Pr[K=k|E]  \leq \frac{(1+o(1))|A_d| }{(4/\pi^2-o(1))\varphi(B) }    \label{eqn:false_prob_3}
\end{eqnarray}

Let $g=\gcd(d,B)$, $d=gd'$ and $B=qg$. Then $\gcd(d',q)=1$ and $\frac{dk}{B}=\frac{d'k}{q}$. Reduction modulo $q$ maps $\intg_B^*$ onto $\intg_q^*$ with equal-sized fibers. Multiplication by $d'$ permutes $\intg_q^*$. So,
\begin{eqnarray}
    \frac{|A_d|}{\varphi(B)} = \frac{ |\{ j\in\intg_q^*: \|j/q\|\leq\delta_d  \}  | }{ \varphi(q) }.
    \label{eqn:false_prob_4}
\end{eqnarray}
For $\delta_d<1/2$, the residues $j$ satisfying the above criteria lie in two disjoint intervals near 0 and q. More specifically, $\|\frac{j}{q}\|\leq \delta_d$ when $j\leq\delta_dq$ or $q-j\leq\delta_dq$. So,
\begin{eqnarray}
    \frac{|A_d|}{\varphi(B)} \leq \frac{2\delta_d q}{\varphi(q)}.
\label{eqn:false_prob_5}
\end{eqnarray}
Combining Equations \ref{eqn:false_prob_3}-\ref{eqn:false_prob_5} we obtain the following
\begin{eqnarray}
    \Pr[T_d|E]\leq \frac{2(1+o(1))}{4/\pi^2-o(1)}\cdot \frac{\delta_d q}{\varphi(q)}
    \label{eqn:false_prob_6}
\end{eqnarray}
Now, 
\begin{eqnarray}
    \frac{q}{\varphi(q)} = \prod_{p|q} (1-1/p)^{-1}\leq \prod_{p|B} (1-1/p)^{-1} = \frac{B}{\varphi(B)},    \nonumber
\end{eqnarray}
and so,
\begin{eqnarray}
    \Pr[T_d|E]\leq \frac{2(1+o(1))\delta_d B}{(4/\pi^2-o(1))\varphi(B)}.   \nonumber
\end{eqnarray}
Also,
\begin{eqnarray}
    \frac{\varphi(B)}{B} =\prod_{p|B}(1-1/p) \geq 1-\sum_{p|B}\frac{1}{p} \geq 1-n^{1-c}. \quad[\because p>n^c]   \nonumber
\end{eqnarray}
Plugging in the bounds for $B/\varphi(B)$ and $\delta_d$ (Equation \ref{eqn:false_delta_d}) we obtain 
\begin{eqnarray}
    \Pr[T_d|E] \leq \frac{2(1+o(1)) \delta_d}{ (4/\pi^2-o(1))(1-n^{1-c})} \in O(B_{max}^{-\epsilon+o(1)}),
\end{eqnarray}
the desired probability in the lemma statement.
    
\end{proof}

\section{Resource estimates for Jacobi factoring algorithm in \cite{2025_KRVK} }
\label{app:resource_KRVK25}

\begin{algorithm}
    \scriptsize
    \caption{REVERSIBLE ALGO FOR JACOBI-SYMBOL \cite{2025_KRVK} }
    \label{alg:jacobi_KRVK}
    
    \KwIn{(i) $x\in\intg_{>0}$ such that $x< 2^m$; (ii) $N\in 2\intg_{>0}+1$ such that $N<2^n$ and $m|n$}

    \KwOut{Jacobi symbol $\legendre{x}{N}$}

    Compute the integers $x'$ and $t$ such that $x' = x/2^t$ is an odd integer  \;
    $out = \left((-1)^{\frac{N^2-1}{8}} \right)^t\cdot (-1)^{\frac{(x'-1)(N-1)}{4}} \cdot\left((-1)^{\frac{x'^2-1}{8}} \right)^{n-m} $   /*Register that stores the Jacobi symbol \label{j_q:out}\;
    $z\leftarrow$ $\mathcal{A}_{4.2}$($N,x'$)  \label{j_q:algo4.2} \;
    $s\leftarrow \lfloor \frac{N}{2^{n-m}} \rfloor -z$ /* $s = (N-kx')/2^{n-m}$ \;
    $out\leftarrow out\cdot \legendre{s}{x'}$   /* The Jacobi symbol is computed by some other algorithm \;
    Uncompute $s,z,x'$ and $t$ by running steps 3 and 1 in reverse  \label{j_q:callJacobi} \;
    \textbf{return} $out$   \;
    
\end{algorithm}

\begin{algorithm}
    \scriptsize
    \caption{ $\mathcal{A}_{4.2}$ \cite{2025_KRVK} }
    \label{alg:4.2_KRVK}
    
    \KwIn{ Efficiency parameters $m, n$ such that $m|n$, and positive integers $N<2^n$ and $x<2^m$ with $x$ odd.  }

    \KwOut{ The highest order $m$ bits of $y=kx$ for some $k$, such that $kx<2^n$ and $N-kx$ is divisible.  }

    Set a $2m$ bit register $z=0$. The low-order half of this register will ultimately store the leading $m$ bits of $y$. (All other, lower-order bits of $y$ match the corresponding bits of $N$, and thus do not need to be stored explicitly. )  \;

    $x_{minv}\leftarrow $ Inverse of $x\mod 2^m$; $\qquad x_{inv} \leftarrow \frac{1}{x} $ with $2m$ bits of precision  \;

    \For{ $j\in \{0,1,2,\ldots,\frac{n-2m}{m}  \}$ }
    {
        Compute an $m$-bit register $ctrl = [x_{minv}\cdot (N_j-z)]\mod 2^m $, where $N_j = \lfloor N/2^{jm}\rfloor \mod 2^m $  \;

        Compute $z\leftarrow z+ctrl\cdot x$. Now, $z\mod 2^m = N_j$ \;

        Using $z$ and $x_{inv}$, uncompute $ctrl\leftarrow ctrl\oplus \lfloor\frac{z}{x}\rfloor$    \;

        Zero the $m$ lowest-order bits of $z$ using $N_j$, then swap them with the highest-order $m$ bits: $z\leftarrow \lfloor\frac{z}{2^m}\rfloor$   \;
    }

    Uncompute the values of $x_{minv}$ and $x_{inv}$    \;

    \textbf{Return} $z$ \;

\end{algorithm}

\begin{algorithm}
    \scriptsize
    \caption{JACOBI FACTORING CIRCUIT FOR SQUAREFULL INTEGERS \cite{2025_KRVK} }
    \label{alg:factor_KRVK5}

    \KwIn{ Positive integer $N = A^2B$ and a bound $B_{\max}\leq N$ such that $B\in [2,B_{max}]$ is square-free. $2^{n-1}\leq N<2^n$.   }

    \KwOut{ $B$ or a prime divisor $p$ of $N$, with probability $\Omega(1)$ .  }

    \If{$N$ has any prime divisor $\leq n^c$}
    {\textbf{return} that prime\;   
    }

    $m\leftarrow \lfloor 2\log B_{max}\rfloor+1$; $S\leftarrow S(m,n)$    \;

    Initialize: $\frac{1}{2^{m/2}} \sum_{x=0}^{2^m -1} \ket{x}\ket{0}^S  $    \;

    Compute $j_N(x)$ in superposition: $\frac{1}{2^{m/2} } \sum_{x=1}^{2^m } j_N(x) \ket{x}\ket{0}^S  $  \;

    Apply QFT $\mod 2^m$ to $x$ register, and measure to obtain an integer $x^*\in [0,2^m -1]$ \;

    \textbf{Classical post-processing:} Use the continued fraction expansion of $\frac{x^*}{2^m }$ to find positive integers $X_1$ and $X_2$ such that $X_2\leq B_{max}$ and $\left| \frac{x^*}{2^m } -\frac{X_1}{X_2}  \right|$ is minimal. \textbf{Output} $X_2$ and terminate. 
    
\end{algorithm}

In this section we briefly describe the Jacobi factoring algorithm in \cite{2025_KRVK}. In Section \ref{sec:factor_alg} we have mentioned the differences between our approach and \cite{2025_KRVK}. 

The first main difference is in the procedures for computing the Jacobi symbol, or its approximation. In Algorithms \ref{alg:jacobi_KRVK} and \ref{alg:4.2_KRVK} we have reproduced the pseudocode for the procedures computing the Jacobi symbol in \cite{2025_KRVK}. Suppose we want to compute $\legendre{x}{N}$ (or $j_N(x)$), where $x<2^m$ and $N<2^n$. As mentioned in Section \ref{subsec:CFS26_div}, a pre-processing (Algorithm \ref{alg:4.2_KRVK}) is done such that $\legendre{x}{N} = (-1)^t\legendre{s}{x'}$, where $t\in\{-1,1\}$ can be easily computed classically and $s, x' < 2^m$. Then we call a standard Jacobi symbol computation algorithm (step 5 of Algorithm \ref{alg:jacobi_KRVK}).  

The other major differences are in the factoring method. The pseudocode for the Jacobi factoring algorithm of \cite{2025_KRVK} has been given in Algorithm \ref{alg:factor_KRVK5}. The initial superposition in step 5 and the classical post-processing at step 8, are different from our approach, as explained in Section \ref{sec:factor_alg}.

\subsection{Resource estimates for Algorithm \ref{alg:4.2_KRVK} }

We first analyse Algorithm \ref{alg:4.2_KRVK}. Apart from the $m$-qubit register to store $x$ in superposition, we require the following registers to store the different variables.
\begin{enumerate}
    \item A $2m$-qubit register to store $z$.

    \item An $m$-qubit register to store $x_{minv}$. To compute the inverse we require another $m$-qubit register initialized to 1.

    \item An $m$-qubit register to store $N_j$ in each iteration of loop 3-8. Since $N$ is known classically, so $N_j$ can be stored in this register by using X gates. 

    \item An $m$-qubit register to store $ctrl$.
\end{enumerate}
Now, we analyse the resourse estimates of every step. We try to save qubits, so we will uncompute wherever possible. This will increase the gate-count.

\paragraph{Step 2:} To compute $x_{minv}$ we use the GCD based inverter in \cite{2020_BBHL}. From Equation \ref{eqn:bbhl_tof} the number of Toffoli gates required is at most
\begin{eqnarray}
    12m^2+(88m-44)\lfloor\log m\rfloor+116m-62. \nonumber
\end{eqnarray}
We require $4m+\lfloor\log m\rfloor+8$ additional ancilla qubits. We do not require to compute $x_{inv}$ at this stage. We can do a division at step 6.

\paragraph{Step 4 of loop 3-8:} We compute $N_j-z$ using an out-of-place adder, the result is stored in another $m$-qubit register. Then we use a multiplier to multiply the difference with $x_{minv}$. The last $m$-qubits of the product is stored in $ctrl$ register. This can be done simply by not computing the more significant $m$-bits of the product. Next, we uncompute the $m$-qubit register storing the difference. We do not need to allocate any extra qubit for storing the difference, since we can re-use the ancilla from the previous step. So, we require 2 adders and 1 multiplier. There are no garbage qubits, since we do not compute the high-bit of the adder. Thus, number of Toffoli gates required is at most
\begin{eqnarray}
    2(2m-1)+3m^2-2 = 3m^2+4m-4. \nonumber
\end{eqnarray}

\paragraph{Step 5 on loop 3-8:} Using $2m+1$ ancilla qubits from the previous steps, we compute the product $ctrl\cdot x$ in a separate $2m+1$-qubit register, using a multiplier. Then, we use an in-place adder to compute the sum in register $z$. The $2m+1$-qubit register storing the product remains unchanged after the sum. We uncompute it using another multiplier. Here, again no extra ancilla qubits are required. We require 2 multipliers and 1 adder. The number of Toffoli gates is at most
\begin{eqnarray}
    2(3m^2-2)+2m-1 = 6m^2+2m-5. \nonumber
\end{eqnarray}

\paragraph{Step 6 of loop 3-8:} We use the NON-RES-DIV divider in \cite{2026_MGK}. Since we do not want $z$, the dividend to change, so we copy it into another $2m$-qubit register. Using NON-RES-DIV circuit-1, we require another $m+3$ qubits to compute the quotient. These qubits can be re-used from the previous steps. Now, the most significant $m+1$ qubits store the quotient. Next, using CNOTs we compute $ctrl\oplus \lfloor\frac{z}{x}\rfloor$ into $ctrl$ register. The number of Toffoli gates required is at most
\begin{eqnarray}
    2(4m^2 + 3(2m+m)-1) = 8m^2+18m-2.   \nonumber
\end{eqnarray}

\paragraph{Step 7 of loop 3-8:} This can be performed with $m$ CNOTs and SWAPs. At this step we also uncompute the $N_j$ by using X gates.

\paragraph{Step 9:} To uncompute $x_{minv}$ we use the GCD based inverter again. The Toffoli-count is at most
\begin{eqnarray}
     12m^2+(88m-44)\lfloor\log m\rfloor+116m-62. \nonumber
\end{eqnarray}

Now, we summarize the resource requirements of the overall algorithm.

\subsubsection*{Qubit-count of Algorithm \ref{alg:4.2_KRVK} }

The input of this algorithm is the $m$-qubit register storing $x$.

The output of this algorithm is the $2m$-qubit register storing $z$. The lower $m$ qubits store useful information, while the higher $m$-qubits are in all-$\ket{0}$ state. So can be regarded as ancilla. 

The registers storing $x_{minv}, N_j, ctrl$ are all uncomputed. Additionally, throughout the algorithm we require $4m+\lfloor\log m\rfloor+8$ extra ancilla qubits. So, along with the upper half of $z$-register, the number of ancilla qubits required is
\begin{eqnarray}
    m+2m+m+m+4m+\lfloor\log m\rfloor+8 = 9m+\lfloor\log m\rfloor+8. \nonumber
\end{eqnarray}

\subsubsection*{Toffoli-count of Algorithm \ref{alg:4.2_KRVK} }

Total number of Toffoli gates required is at most
\begin{eqnarray}
  \tcount^{of}(\mathcal{A}_{4.2})&\leq&  24m^2+88(2m-1)\lfloor\log m\rfloor+232m-124+\left( \frac{n}{m} -1\right)\left( 17m^2+24m-11 \right)   \nonumber\\
  &=& 17nm+7m^2+88(2m-1)\lfloor\log m\rfloor+24n+208m-\frac{11n}{m}-113.    \label{eqn:tof_4.2}
\end{eqnarray}

\subsection{Resource estimates for Algorithm \ref{alg:jacobi_KRVK} }

In this section we analyze the resources required for implementing Algorithm \ref{alg:jacobi_KRVK}. The input is $x$, stored in an $m$-qubit register. The output is a single qubit storing the approximate Jacobi symbol. 

\paragraph{Step 1:} In this step we remove the trailing zeros of $x$. This can be done by applying unitary $U_{odd}$, described in Appendix \ref{app:Uodd} . To implement this unitary we require $\lceil\log n\rceil+1$ garbage qubits and $\lceil\log n\rceil-1$ ancilla qubits. The Toffoli-count is at most
\begin{eqnarray}
    \tcount^{of}(U_{odd})\leq \left( m+2^{\lceil\log m\rceil} \right)\lceil\log m\rceil + m-3\cdot 2^{\lceil\log m\rceil}+2.  \nonumber
\end{eqnarray}

\paragraph{Step 2:} We use at most 3 Toffolis to change the state of the qubit storing the approximate Jacobi symbol. 

\paragraph{Step 3:} We implement Algorithm \ref{alg:4.2_KRVK}, as described in the previous section.

\paragraph{Step 4:}  The $m$-bits of $N$ can be stored into an $m$-qubit register by using X gates. $m$ of the ancilla qubits from step 3 can be used to store $N$. The difference is computed into this register using an in-place adder. 

\paragraph{Step 5:} We implement Algorithm \ref{alg:jacobi_CFS26}, as described in Section \ref{sec:jacobi_symbol}. From Equation \ref{eqn:tof_CFS26_compress} we require at most
\begin{eqnarray}
    \tcount^{of}\left(\mathcal{C}_J\right) \leq 8mN_{I,m}+5\left\lfloor\frac{N_{I,m} }{3}\right\rfloor   \nonumber
\end{eqnarray}
Toffoli gates. Total number of garbage qubits required is $5\left\lfloor\frac{N_{I,m} }{3}\right\rfloor+2(N_{I,m}\%3) \approx 1.667N_{I,m}$. The ancilla qubits restored in Algorithm \ref{alg:4.2_KRVK} can be used as these garbage qubits. 

\paragraph{Step 6:} In this step we uncompute some values. But here we do not implement this uncomputation step. The reason will be clear in the next section when we do a resource analysis of the complete factoring Algorithm \ref{alg:factor_KRVK5}.

\subsubsection*{Qubit-count of Algorithm \ref{alg:jacobi_KRVK} }

We require $m$ qubits to store $x$ and 1 qubit to store the approximate Jacobi symbol. After  implementing Algorithm \ref{alg:4.2_KRVK} in step 3, $z$ is stored in another $m$-qubit register. We also require $9m+\lfloor\log m\rfloor+8$ ancilla qubits at this stage. These can be used to store $m$ qubits of $N$ at step 4 and as garbage qubits in step 5.

\subsubsection*{Toffoli-count of Algorithm \ref{alg:jacobi_KRVK} }

Thus, the Toffoli-count of Algorithm \ref{alg:jacobi_KRVK} is at most the following. We take $N_{I,m} \leq 2m$.
\begin{eqnarray}
 \tcount^{of}(\mathcal{C}_K) &\leq&  \tcount^{of}(U_{odd}) + 3 + \tcount^{of}(\mathcal{A}_{4.2}) + (2m-1) + \tcount^{of}\left(\mathcal{C}_J\right) \nonumber   \\
  &\leq& \left(\left( m+2^{\lceil\log m\rceil} \right)\lceil\log m\rceil + m-3\cdot 2^{\lceil\log m\rceil}+2\right)+3   \nonumber   \\
  &&+\left(  17nm+7m^2+88(2m-1)\lfloor\log m\rfloor+24n+208m-\frac{11n}{m}-113 \right) + (2m-1)     \nonumber   \\
  &&+ \left( 8mN_{I,m}+5\left\lfloor\frac{N_{I,m} }{3}\right\rfloor \right)  \nonumber   \\
  &\leq& 17nm+23m^2+\left( 179m -88\right)\lceil\log m\rceil+24n+212m-\frac{11n}{m}-109
  \label{eqn:tof_jacobi_KRVK}
\end{eqnarray}

\subsection{Resource estimates for Algorithm \ref{alg:factor_KRVK5} }

Finally we estimate the resource requirements of Algorithm \ref{alg:factor_KRVK5} in this section. 

\paragraph{Step 5:} The initial superposition can be obtained by applying $H$ gates.

\paragraph{Step 6:} Here we compute the approximate Jacobi symbol into a qubit using Algorithm \ref{alg:jacobi_KRVK}. We apply Z gate on this qubit to compute the phase. Then we uncompute all the ancilla by implementing the circuit implementing Algorithm \ref{alg:jacobi_KRVK} in reverse order. 

\paragraph{Step 7:} We implement a semi-classical QFT \cite{1996_GN, 2014_G} as mentioned in Section \ref{sec:factor_alg}, 
  
\subsubsection*{Qubit-count of Algorithm \ref{alg:factor_KRVK5} }

We do not require any additional qubit, apart from those required to implement Algorithm \ref{alg:jacobi_KRVK}. So the total qubit requirement is at most
\begin{eqnarray}
    11m+\lfloor\log m\rfloor+9
    \label{eqn:qubit_factor_KRVK5}
\end{eqnarray}

\subsubsection*{Toffoli-count of Algorithm \ref{alg:factor_KRVK5} }

The number of Toffoli required to implement Algorithm \ref{alg:factor_KRVK5} is at most
\begin{eqnarray}
   && 2\tcount^{of}(\mathcal{C}_K) + \tcount^{of}(QFT)  \nonumber   \\
   &\leq& 34nm+46m^2+\left( 358m -176\right)\lceil\log m\rceil+48n+424m-\frac{22n}{m}-218 \nonumber  \\
   &&+  O\left( m\left\lceil\log\frac{4m}{p_0}\right\rceil \right)   
   \label{eqn:tof_factor_KRVK5}
\end{eqnarray}

For Algorithm \ref{alg:factor_KRVK5} we require $m = \lceil2\log_2 B_{max}\rceil+1$ (step 4), for a fixed constant $\epsilon>0$. $B_{max}$ is an upper bound on the square-free factor, $B$.
We observe that we can apply our LLL-based SDA for classical post-processing at step 8 of Algorithm \ref{alg:factor_KRVK5}. In this case we require $m=\lceil (1+\epsilon)\log_2 B_{max}\rceil+1$ and the quantum part has to be repeated $N_{\epsilon}=\lceil1/\epsilon\rceil+1$ times. This implies that the gate-count increases $N_{\epsilon}$ times, but the qubit-count remains the same.

\begin{figure}
    \centering
     \includegraphics[width=0.8\linewidth]{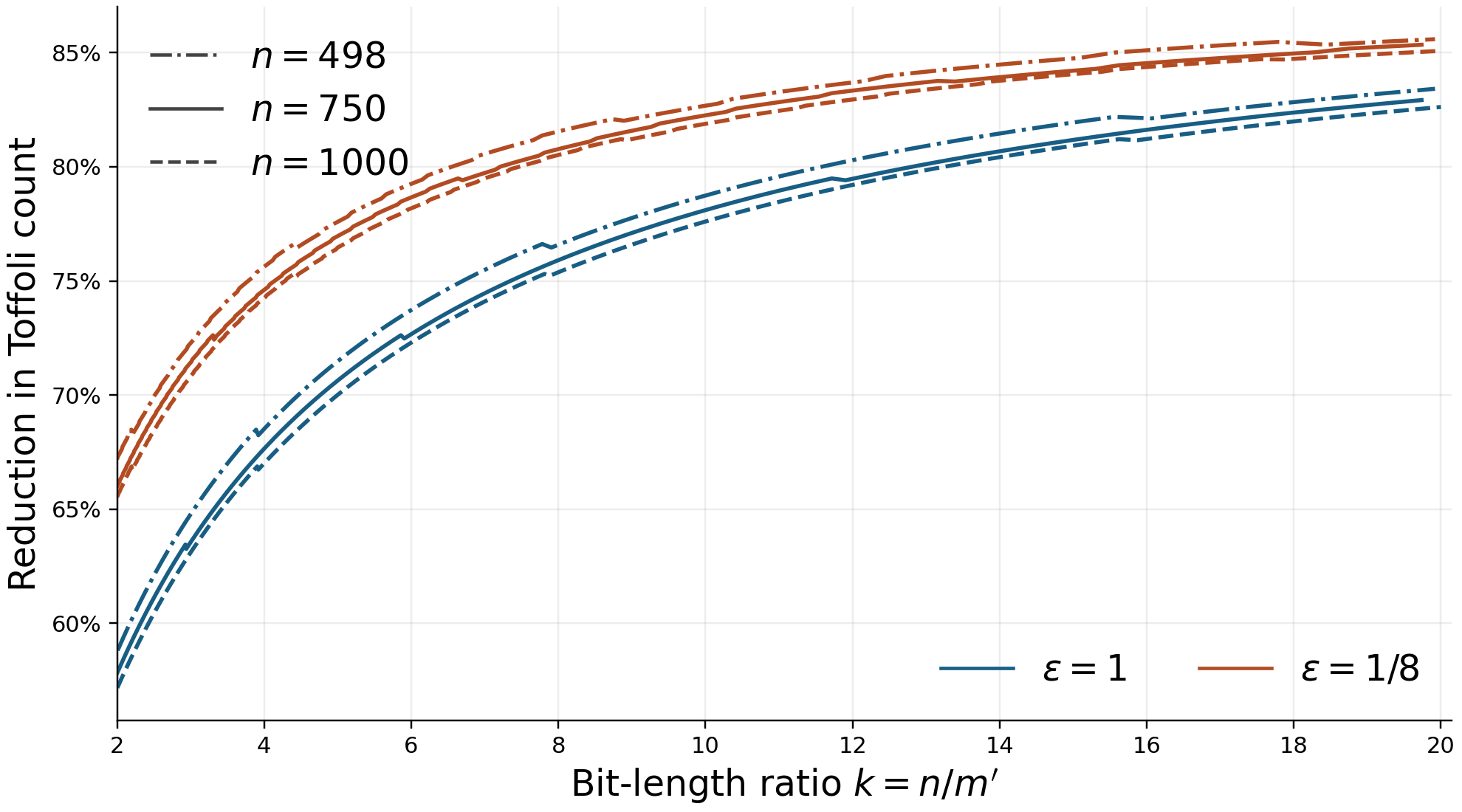}
    \caption{Reduction in Toffoli-count of our algorithm with respect to \cite{2025_KRVK}. The X-axis is labeled by the bit-length ratio $k=n/m'$, while the Y-axis is labeled by the percentage reduction. $n$ and $m'$ are the bit-length of $N$ and $B_{max}$, respectively, where $N=A^2B$ is the integer to be factored and $B\leq B_{max}$.   }
    \label{fig:tof_reduction_k}
\end{figure}

\begin{figure}
    \centering
    \includegraphics[width=0.8\linewidth]{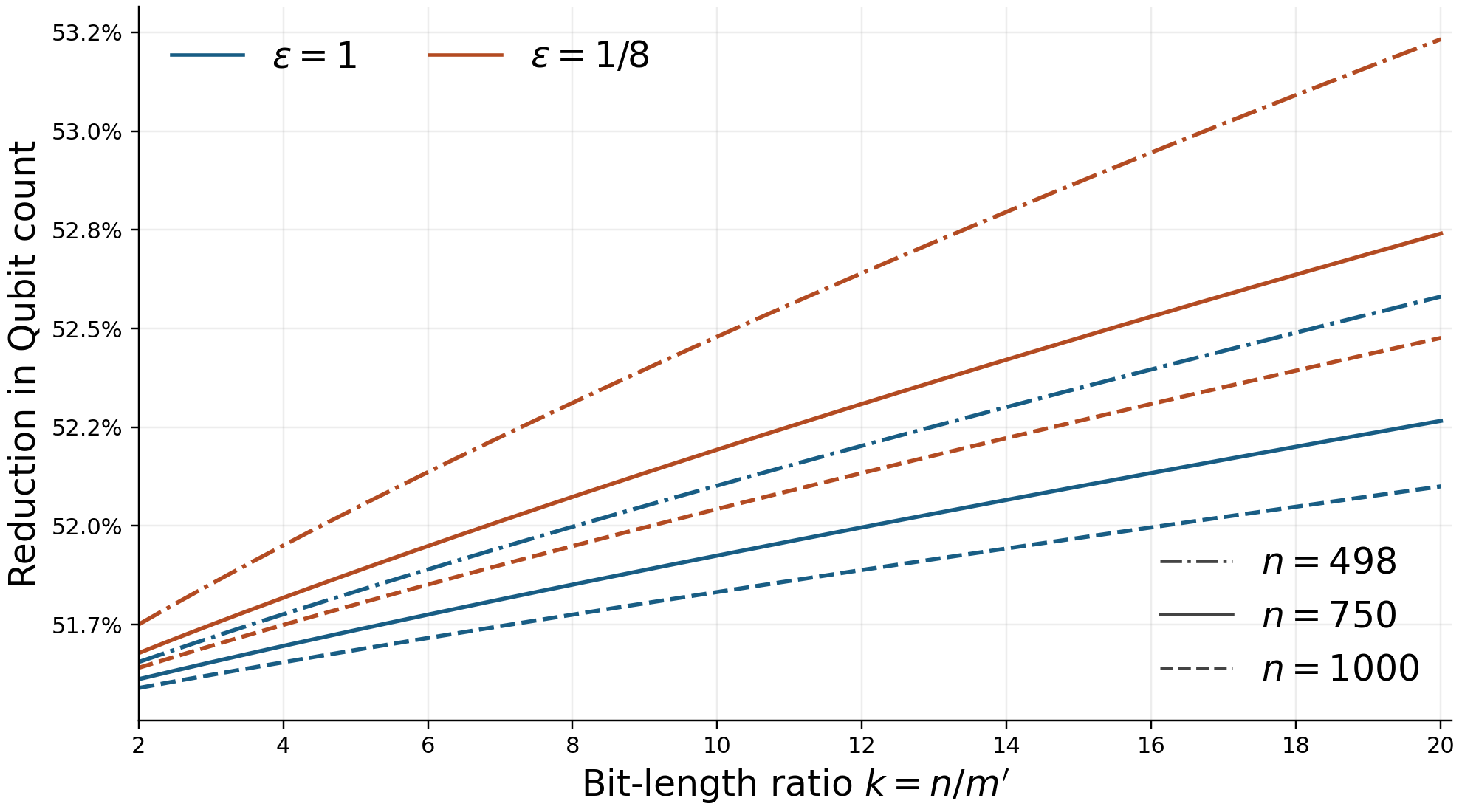}
    \caption{Reduction in qubit-count of our algorithm with respect to \cite{2025_KRVK}. The X-axis is labeled by the bit-length ratio $k=n/m'$, while the Y-axis is labeled by the percentage reduction. $n$ and $m'$ are the bit-length of $N$ and $B_{max}$, respectively, where $N=A^2B$ is the integer to be factored and $B\leq B_{max}$.    }
    \label{fig:qubit_reduction_k}
\end{figure}

In Figures \ref{fig:tof_reduction_k} and \ref{fig:qubit_reduction_k} we have plotted the reduction (in \%) in Toffoli-count and qubit-count of our algorithm with respect to \cite{2025_KRVK} at $\epsilon\in\{1,1/8\}$. The percentage reduction in Toffoli-count is defined as
\begin{eqnarray}
    \frac{ \tcount^{of}(KRVK25) - \tcount^{of}(Our) }{ \tcount^{of} (KRVK25) } \times 100\%;    \nonumber
\end{eqnarray}
while the percentage reduction in qubit-count is defined as
\begin{eqnarray}
    \frac{ \mathcal{Q}(KRVK25) - \mathcal{Q}(Our) }{ \mathcal{Q} (KRVK25) } \times 100\%.    \nonumber
\end{eqnarray}
Here $\tcount^{of}(KRVK25)$, $\mathcal{Q}(KRVK25)$ refer to the Toffoli and qubit-count of \cite{2025_KRVK}, respectively. $\tcount^{of}(Our)$ and $\mathcal{Q}(Our)$ refer to the Toffoli and qubit count of our Algorithm \ref{alg:factor_jacobi} (FACTORING WITH JACOBI SYMBOL), respectively. We observe that both our Toffoli and qubit-count reduction is more than 50\% and increasing $k$ only increases this  reduction.

\end{document}